\RequirePackage{fix-cm}
\documentclass[pdflatex,sn-basic]{sn-jnl}
\usepackage{amssymb}
\usepackage{amsmath}
\usepackage{hyperref}
\usepackage{xurl}

\usepackage{multirow}
\usepackage{hhline}

\usepackage{graphicx}%
\usepackage{amsfonts}%
\usepackage{amsthm}%
\usepackage{mathrsfs}%
\usepackage[title]{appendix}%
\usepackage{xcolor}%
\usepackage{textcomp}%
\usepackage{manyfoot}%
\usepackage{booktabs}%
\usepackage{algorithm}%
\usepackage{algorithmicx}%
\usepackage{listings}%
\usepackage{rotating}%
\usepackage{adjustbox}%
\makeatletter\let\orcidlogo\@undefined\makeatother
\usepackage{orcidlink}%
\renewcommand{\orcid}[1]{\orcidlink{#1}}%
\begin{document}

\title[Evaluating attribution models and tools for software energy consumption]{Evaluating attribution models and tools for software energy consumption at virtual machine, container, process, and transaction levels}



\author*[1]{\fnm{Andreas} \sur{Brunnert}\orcid{0000-0003-1857-0186}}\email{brunnert@hm.edu}
\affil*[1]{\orgdiv{Department of Computer Science and Mathematics}, \orgname{Munich University of Applied Sciences HM}, \orgaddress{\street{Lothstr. 64}, \city{Munich}, \postcode{80335}, \state{Bavaria}, \country{Germany}}}


\abstract{Attributing energy consumption to software systems is challenging as multiple systems are co-located on the same hardware.
Isolating a system's energy footprint requires disaggregating consumption from hardware to virtual machines, containers, processes, and transactions.
Various tools exist for this purpose, differing in attribution models and energy data sources, but existing evaluations are limited to individual tools or levels, leaving researchers and practitioners without a comprehensive basis for evaluation.
This study assesses 24 open-source tools to identify suitable candidates for software energy attribution across these levels.
Based on adoption, attribution level, and energy data source, Kepler, PowerAPI, and Scaphandre were selected for infrastructure- and process-level attribution, and JoularJX and the OpenTelemetry Java Agent Extension (OTJAE) for process- and transaction-level attribution.
The tools are compared across these levels in 237 experiment runs.
Without virtualization, the evaluated tools achieved 18--67\% accuracy at the container and process levels and 46--64\% at the transaction level against external measurements, with accuracy declining at low processor utilization.
In virtual machine environments and under co-located, CPU-pinned containers, accuracy degraded substantially for some of the tools relying on hardware measurements due to implementation-level limitations such as hardcoded polling frequencies, missing multi-socket support, and CPU utilization sources unaware of per-container CPU restrictions, demonstrating that a sound attribution model does not guarantee accurate results across deployments.
In contrast, the model-based OTJAE achieved comparable accuracy in containerized environments and was most accurate in virtual machine environments.
This is significant for cloud infrastructure, where hardware-level measurements are often unavailable and virtualization is common.
}


\maketitle






\section{Introduction}
\label{sec:introduction}
Modern data centers, especially those in the cloud, maximize resource utilization by co-locating multiple software systems on shared hardware.
While this approach enhances operational efficiency, it makes it difficult to accurately attribute energy consumption to individual software systems~\citep{10.1145/3698365.3698369}.
The energy drawn by shared hardware no longer reflects the consumption of a single system, so energy consumption models are needed to disaggregate total server energy use among co-located software components (see Fig.~\ref{fig:SOFTWARE_ENERGY_ATTRIBUTION}).

Furthermore, even capturing the total energy consumption as a starting point for such a disaggregation poses several challenges as access to the hardware is often restricted in externally hosted environments, such as public clouds~\citep{GULDNER2024402}.
The most precise method of measuring total energy consumption uses external energy meters to capture the full power drawn from the electrical grid~\citep{6557170, cruz2021tools}.
When such measurements are not possible, alternative means of measurement are provided by hardware interfaces such as the Intelligent Platform Management Interface (IPMI)~\citep{6557170}, the Intel Running Average Power Limit (RAPL) interface~\citep{10.1145/3177754}, or the Nvidia Management Library (NVML)~\citep{10171575}.
These interfaces typically capture only partial power data (e.g., for individual processors or power supply units), but this can be combined to approximate total consumption.
When neither external nor hardware measurements are available, energy consumption can be estimated using models based on resource utilization and external information, such as specifications published by hardware vendors (e.g., using Thermal Design Power (TDP) of a processor as a proxy for its power draw), or regression models that have been trained for specific hardware environments~\citep{amaralKeplerFrameworkCalculate2023, 9499557}.

Once total energy consumption has been determined through direct measurement or calculation, the next challenge is to attribute this consumption to specific components of a software system.
The definition of a component can vary widely, ranging from virtual machines (VMs) and containers to individual processes or even specific transactions within an application, as shown in Fig.~\ref{fig:SOFTWARE_ENERGY_ATTRIBUTION}.
There is already a wide variety of tools available for this purpose, each implementing its own attribution model with varying levels of granularity.
Good overviews of existing tools and models can be found in \citet{bozzelliSystematicLiteratureReview2013a, 10.1145/3337773, MANCEBO2021106560, GULDNER2024402} or online\footnote{see landscape of the German Green Software Association \url{https://landscape.bundesverband-green-software.de/} and Github's Green Software Directory \url{https://github.com/github/GreenSoftwareDirectory}}.
Many models and tools have been proposed to support energy attribution at the virtual machine, container or process levels~\citep{bozzelliSystematicLiteratureReview2013a, 10.1145/3337773, MANCEBO2021106560, GULDNER2024402}.
However, only a few extend this granularity to individual software transactions~\citep{WANG201123, 10.1145/2168836.2168841, 6471014, noureddine-ie-2022, brunnert-gutzy-ssp-2024}.
Existing evaluations of these tools and models are typically limited to individual tools or levels, leaving researchers and practitioners without a comprehensive basis for evaluation.

To close this gap, this study evaluates the accuracy of attribution models and tools designed for energy consumption attribution in virtualized and containerized environments, which are the dominant modern server-side runtime architectures.
It also examines process- and transaction-level attribution for Java-based applications, a prevalent programming language in enterprise software.
Accuracy is assessed at four levels: virtual machine, container, process, and transaction.
To establish a robust baseline, total energy consumption is measured using external energy meters (Rittal power distribution units, or PDUs) and hardware-level measurements (Intel RAPL).
This full-stack evaluation enables researchers and practitioners to critically assess the accuracy of attribution models across various layers of containerized software stacks (see Fig.~\ref{fig:SOFTWARE_ENERGY_ATTRIBUTION}).
It is guided by the following overarching research question (RQ), which is further broken down into three sub-questions, each examining a different facet of attribution accuracy:

\begin{figure}
    \centering
    \includegraphics[width=1.0\textwidth]{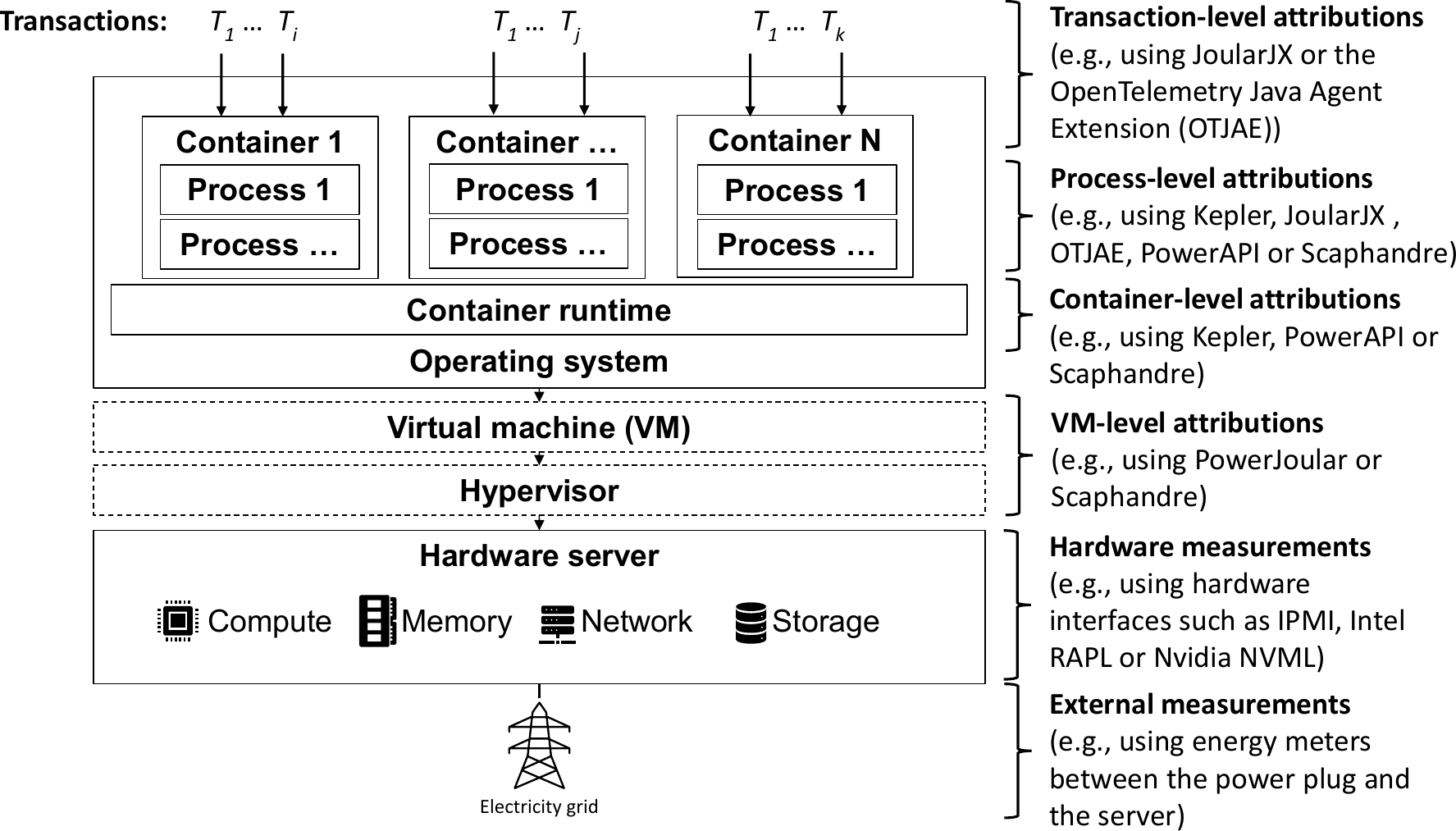}\hfill
    \caption{Software energy attribution overview. The diagram shows the layers of a containerized software stack, from the electricity grid and the hardware server at the bottom, through the hypervisor and virtual machine layers that are present only in virtualized deployments, up to the operating system, the container runtime, the individual containers, their processes, and the transactions they serve. Energy consumption can be measured directly only at the two lowest layers, externally at the power plug or through hardware interfaces such as IPMI, Intel RAPL or Nvidia NVML. Every layer above requires an attribution model to disaggregate this total among the co-located software components, and the right-hand side names tools that provide such attributions at the virtual machine, container, process, and transaction levels}
    \label{fig:SOFTWARE_ENERGY_ATTRIBUTION}
\end{figure}

\begin{quote}
\textbf{RQ}: How accurately do current energy attribution tools attribute energy to containers, processes, and transactions, and to what extent can observed inaccuracies be traced to the underlying attribution model versus the tool's implementation?
\end{quote}

\begin{itemize}
    \item \textbf{RQ1 (Granularity)}: How does attribution accuracy vary across system, container, process, and transaction levels when a single application instance has isolated, uncontended access to the server's resources?
    \item \textbf{RQ2 (Virtualization)}: How does attribution accuracy change when the same workload and tools run inside a virtual machine rather than directly in a container on bare metal?
    \item \textbf{RQ3 (Multi-tenancy)}: How does attribution accuracy, and specifically the correctness of energy distribution across co-located workloads, change when two application instances contend for dedicated or shared resources?
\end{itemize}

Answering these questions requires tools capable of supporting the relevant levels and environments; Section~\ref{sec:toolselection} details the full selection process.
The attribution models and tools used in this evaluation were selected based on their support for these environments, their ease of use and their adoption in research and practice.
The focus is on open-source tools that are actively maintained and can support as many of the investigated levels as possible.
Additionally, the evaluation prioritizes tools for which attribution models are supported by published research, providing a robust basis for this analysis.
Based on these criteria, five tools were selected for evaluation: (1) Kepler~\citep{amaralKeplerFrameworkCalculate2023} and (2) PowerAPI~\citep{Fieni2024} for container- and process-level attribution, (3) Scaphandre\footnote{\url{https://github.com/hubblo-org/scaphandre}} for VM-, container- and process-level attribution, and (4) JoularJX~\citep{noureddine-ie-2022} and the (5) OpenTelemetry Java Agent Extension (OTJAE)~\citep{brunnert-gutzy-ssp-2024} for process- and transaction-level analysis.
Additional tools and reasons for their in- or exclusion are discussed in Sections~\ref{sec:relatedwork} and \ref{sec:toolselection}.

Since answering the overarching RQ requires relating observed inaccuracies to the underlying attribution model rather than the tool's implementation, Section~\ref{sec:attributionmodels} first details the calculation approach each selected tool uses.
Section~\ref{sec:experimentsetup} then describes the experiment setup used to evaluate these tools, including the bare-metal server, the runtime setups (isolated, dedicated, and shared resource contention) and test setups (baseline and per-tool instrumentation) needed to answer the three sub-questions.
Based on the experimental runs collected with this setup, Section~\ref{sec:experimentalresults} reports results structured around the three sub-questions: Sections~\ref{subsec:system-level-results}--\ref{subsec:transaction-level-results} address RQ1 in the isolated Container environment and RQ2 by contrasting the same levels between the Container and VM environments (Section~\ref{subsec:virtual-machine-level-results} details the VM setup), while Section~\ref{subsec:load-distribution-evaluation} addresses RQ3.
Section~\ref{sec:discussion} returns to the overarching RQ, discussing to what extent each tool's observed deviations stem from its attribution model rather than its implementation.

This work extends the previous investigation of JoularJX and OTJAE on a bare-metal server \citep{10.1145/3696630.3728709} by expanding the evaluation to virtualized environments and comparing multiple tools and abstraction levels: in addition to the process- and transaction-level measurements with JoularJX and OTJAE, Kepler and PowerAPI are used for container- and process-level attribution, Scaphandre covers VM-, container- and process-level attribution, and attribution is evaluated across four levels (VM, container, process, transaction) against total consumption (measured with external PDUs and Intel RAPL).
The previous investigation compared only these two tools at the process and transaction levels using a single application instance with full, uncontended resource access, and therefore could not address RQ2 (virtualization) or RQ3 (multi-tenancy).
This work closes that gap: it adds three additional tools at the container and process levels, introduces the VM environment to address RQ2, and introduces co-located, resource-contending runtime setups to address RQ3, examining how different load levels and load distribution among co-located software components affect attribution accuracy.
This is particularly relevant for real-world applications, which often share server environments~\citep{LBNL2024DataCenter}.




\section{Related work}
\label{sec:relatedwork}

The related work section is structured according to the measurement levels outlined in Fig.~\ref{fig:SOFTWARE_ENERGY_ATTRIBUTION}.
This section starts from the bottom with existing work leveraging external measurements to assess software energy consumption and continues with hardware measurements, followed by attributions at the virtual machine, container, process, and transaction levels.
It explicitly focuses on studies that attribute energy consumption to software systems.

\subsection{External measurements}

\citet{capraMeasuringApplicationSoftware2012} investigated the energy efficiency of application software using external power meters.
By correlating energy consumption with software design characteristics, they showed that direct measurements provide reliable and reproducible system-level data.
However, their study also highlighted the limitation that such measurements cannot distinguish the contributions of individual software components.

\citet{schubertProfilingSoftwareEnergy2012} similarly profiled the energy demand of software systems with external power meters.
Their work reinforced the precision of external measurements and demonstrated how different applications and workloads exhibit distinct consumption profiles.
At the same time, they emphasized the lack of granularity that renders external measurements unsuitable for attributing energy use to specific processes or features of software.

To facilitate experimental studies, \citet{manceboEETDeviceSupport2018a} introduced the EET device, a dedicated hardware tool for external software energy measurement.
The device aims to lower the entry barrier for empirical research by offering a reproducible setup for capturing overall system demand.
Nevertheless, as with other external meters, it remained constrained to whole-system observations and was unable to isolate co-located workloads or map consumption to software abstractions.

\Citet{10.1145/3185768.3185775} present the SPEC Server Efficiency Rating Tool (SERT) as a means of measuring the energy consumption of various software workloads via external power meters.
They introduce an external controller that manages workload execution on the system under test (SUT) while simultaneously capturing the system's power and temperature.
This enables them to correlate external power consumption with workload execution.
However, their work is primarily intended for full system benchmarks rather than co-located software systems.

This study extends these works by explicitly comparing external measurements with the results of software energy consumption attribution approaches.
Due to the limitations of external measurements, hardware-level measurements have been introduced to allow energy consumption to be captured directly at the level of individual system components (e.g., the processor or memory).
Approaches using hardware measurements to attribute software energy consumption are discussed in the following section.

\subsection{Hardware measurements}

Hardware-level measurements extend beyond external meters by exposing counters embedded in modern processors and memory subsystems~\citep{6557170}.
Intel's RAPL interface is a widely used example, providing low-overhead and high-resolution readings of CPU and DRAM energy consumption.
Prior studies have demonstrated the accuracy and applicability of RAPL-based measurements~\citep{6557170, 10.1145/3177754} in contexts similar to the experimental setup of this work.
One of the most comprehensive studies on the accuracy of RAPL has been presented by \citet{10.1145/3177754}.
They use various application-level benchmarks to evaluate how hardware-level counters correlate with externally measured power consumption.
They conclude that RAPL measurements are highly correlated with external measurements in various environments and provide a useful basis for measuring server energy consumption without deploying external energy meters.

\citet{10.1145/2989081.2989088} specifically validated RAPL's DRAM measurements against external ground-truth power measurements.
They find that aggregate RAPL DRAM measurements typically match the external ground truth within 20\%, with the closest agreement on server-grade Haswell-EP hardware, where RAPL reports actual measured power rather than a model-based estimate; the largest divergences occur when the system, or only the CPU, is idle.
Even where absolute values diverge, the relative phase behavior of the RAPL readings closely follows the externally measured power, supporting its use as a lightweight proxy for tracking memory energy behavior over time.

\citet{10746340} present another in-depth study on how to properly measure energy consumption using RAPL.
The authors discuss how access mechanisms to RAPL values (e.g., perf-events and powercap versus model-specific registers (MSRs)) impact measurement tools.
They recommend using perf-events as this method has lower latency and consumes fewer resources than the others, although they also state that no mechanism provides a significant performance advantage.

\citet{dauner2026measurementfrequency} evaluate the influence of the measurement frequency on energy readings obtained from Intel RAPL and Nvidia NVML.
Across 588 controlled experiment runs covering compute-bound, memory-bound, and mixed workloads on Intel and AMD CPUs as well as several Nvidia GPU classes, they evaluate sampling intervals ranging from 0.5\,ms to 1\,s.
For RAPL, they find that energy readings remain stable at sampling intervals of 10\,ms or coarser, whereas sub-millisecond sampling increases overhead without improving accuracy.
They therefore conclude that energy measurement tools should not sample RAPL at intervals finer than this, a recommendation that the measurement frequencies used by the tools in the present study comply with.

\citet{ournaniEvaluatingImpactJava2021} evaluated the energy impact of different Java Virtual Machines (JVMs).
By using RAPL to capture CPU and DRAM power, they showed that the choice of runtime (e.g., HotSpot vs. OpenJ9) significantly influences energy consumption and performance.
Their work illustrates how hardware counters can be used to assess managed runtime environments.

In the microservices domain, \citet{houANTmanAgilePower2020} proposed ANT-man, a system for agile power management.
Leveraging RAPL readings in combination with scheduling strategies, they demonstrated that dynamic microservice placement can reduce energy consumption while maintaining performance goals.
\citet{valeraEnergySavingApproach2021} also investigated microservice energy efficiency in peer-to-peer deployments.
Their experiments, informed by hardware-level telemetry, highlighted the challenges of attributing energy consumption to individual services when workloads share physical resources.

\citet{islamMeasuringEnergyFootprint2016} studied the energy footprint of software features.
They estimated energy demand based on the CPU utilization and compared the results against RAPL-based measurements, thereby illustrating the trade-off between direct hardware counters and indirect utilization-based estimates.
Their findings highlight that while indirect methods can provide finer attribution granularity, their accuracy depends strongly on workload characteristics and model assumptions.

Together, these works demonstrate the practicality of hardware measurements for software energy analysis, but also underscore a shared limitation: values are aggregated across workloads on shared components, preventing accurate attribution.
The current study addresses this gap by systematically assessing attribution accuracy at software-abstraction levels, moving from hardware signals toward virtual machines, containers, processes, and transactions.
This transition reflects a broader research trend, where the shortcomings of hardware counters have led to increasing interest in attribution methods that operate at the virtual machine, container and process levels, which are discussed in the following subsection.

\subsection{Virtual machine-level attributions}

\citet{amaralKeplerFrameworkCalculate2023} introduced the Kubernetes Efficient Power Level Exporter (Kepler)\footnote{\url{https://github.com/sustainable-computing-io/kepler}} framework, which in its original form aimed to calculate the energy consumption of individual processes as well as containers and virtual machines.
Kepler treats higher-level entities such as containers as aggregations of process activity and attributes energy consumption hierarchically based on the sum of the resource usage of their processes.
In the original approach, this idea was also applied to virtual machines running on environments based on QEMU and the kernel-based virtual machine (KVM) hypervisor, where Kepler ran on the hypervisor itself.
As Kepler is designed especially for Kubernetes environments, it also supports the attribution of energy consumption to individual Kubernetes pods which are treated as a collection of containers.
In their original work, Kepler used a Berkeley Packet Filter (BPF)-based application to capture hardware counter events during processor context switches.
Using these hardware events, they introduced a regression model to disaggregate total energy consumption to individual processes and containers.
Total energy consumption could be provided to the model using hardware interfaces such as RAPL, Nvidia NVML, or power management interface (ACPI) sensors.
However, Kepler has been rewritten since release v0.10.0\footnote{\url{https://github.com/sustainable-computing-io/kepler/releases/tag/v0.10.0}} which was released after their study.
As of the latest version (v0.11.2), Kepler captures hardware events by reading the proc filesystem and uses RAPL for collecting energy data, optionally supplemented by platform-level readings obtained via Redfish, the successor of IPMI.
The Redfish support is, however, declared experimental and is disabled by default (\texttt{--experimental.platform.redfish.enabled})\footnote{\url{https://github.com/sustainable-computing-io/kepler/blob/v0.11.2/docs/user/configuration.md}}, so this evaluation relies on RAPL alone.
Also the energy attribution model is now different compared to the previous approach.
Furthermore, the current Kepler version no longer provides the VM-level attribution support described in the original publication, so in the experiments conducted for this evaluation, Kepler was restricted to container- and process-level attribution.
As this work uses the current state of Kepler, a more detailed explanation of that version is provided in Section~\ref{subsec:kepler}.

Another tool for VM-level attribution has been proposed by \citet{10820816}, namely the Compute Energy \& Emissions Monitoring Stack (CEEMS).
In comparison to the previous tools, they are not just relying on RAPL for their measurements but also include power data from IPMI (e.g., power draw of the power supply unit).
This total power reported by IPMI is distributed between CPU and DRAM using RAPL.
Then, these totals are attributed to individual VMs, containers and processes based on their resource usage (e.g., CPU time, memory usage).
While CEEMS is a promising tool for energy attribution in virtualized environments, it was not selected for inclusion in this study for reasons further discussed in Section~\ref{sec:toolselection}.

\citet{8811765} present CWatts++, a tool for energy attribution in virtualized environments.
In their approach, they propose the use of two power models for the attribution: an eventModel and a raplModel.
The eventModel estimates full system power draw on the basis of hardware events (e.g., CPU frequency, cache-misses and number of microinstructions) whereas the raplModel estimates the whole system power draw based on RAPL measurements.
They evaluate both models compared to external measurements and find that the eventModel has estimation errors of mostly below 10\% whereas the raplModel has errors mostly below 3\%.
Even though the cWatts++ tool is available online\footnote{\url{https://github.com/JamesPhung-dev/cWattsDoublePlus}}, it has not been maintained since 2022 and has no public releases; therefore, it was not included in this study.

A more generic approach to energy attribution in virtualized environments is presented by PowerAPI~\citep{Fieni2024}.
PowerAPI\footnote{\url{https://powerapi.org/}} is a framework for building software-defined power meters that uses a pluggable architecture to support different energy data sources (e.g., RAPL, NVML, IPMI) and different attribution models (e.g., based on resource usage or machine learning).
As PowerAPI is a framework rather than a ready-to-use tool, the authors also propose SelfWatts~\citep{9499557} and its predecessor SmartWatts~\citep{9139675} as two approaches to estimate the power consumption of software containers (e.g., pods or containers).
Similarly, a process-level power estimation within virtual machines called VirtualWatts (also known as BitWatts\footnote{\url{https://github.com/powerapi-ng/virtualwatts-formula}}) was proposed \citep{10.1145/2741948.2741971} on top of PowerAPI; this extension is now archived and no longer maintained.
Therefore, PowerAPI can no longer be used for attribution within virtual machines.
Similar to other attribution models, SmartWatts uses RAPL measurements to estimate the total power draw of the system and then attributes this power to individual containers based on their resource usage (e.g., CPU time, memory usage).
PowerAPI and SmartWatts work on the level of cgroups, which are readily available for containers and can also be used for process-level attribution.
However, if a specific process should be attributed, a dedicated cgroup needs to be created manually for this process and the process needs to be added to the cgroup.
SmartWatts adopts an online calibration that automatically adjusts the attribution model to maximize the accuracy of the attribution.
As this study uses PowerAPI with SmartWatts, a more detailed explanation of their attribution models is provided in Section~\ref{subsec:powerapiandsmartwatts}.

\citet{noureddine-ie-2022} presents PowerJoular, a tool for energy attribution at the process and VM levels.
PowerJoular uses RAPL and NVML measurements to capture the energy consumption and attributes this energy to individual processes and VMs based on their resource usage (e.g., CPU time).
It can also use model-based approaches to estimate energy consumption when RAPL measurements are not available.
One specific feature of PowerJoular is its integration with the JoularJX Java agent~\citep{noureddine-ie-2022}, which allows it to capture energy consumption at the transaction level as well.
PowerJoular can be used on hypervisor-based environments (e.g., QEMU/KVM) where it can attribute energy consumption to individual VMs.
This attributed energy can then be further attributed to individual processes and transactions using the JoularJX Java agent.

\subsection{Container- and process-level attributions}
As previously mentioned, Kepler is designed for containerized environments and attributes energy consumption to individual containers and processes based on their resource usage.
An in-depth analysis of the Kepler accuracy on containerized environments has been presented by \citet{11371310}.
Even though their evaluation is based on an older version of Kepler (v0.7.12), their findings are indicative of the challenges of using Kepler for energy attribution in containerized environments.
Their main takeaways are (1) that container-level power monitoring tools should integrate additional performance metrics (e.g., CPU frequency), (2) that their estimation should be independent of the number and composition of parallel workloads, and (3) that DRAM power attribution should be driven solely by memory and uncore-related resource utilization.
Furthermore, they highlight that container-level power monitoring tools should incorporate per-core C-state attribution models to enhance accuracy.
Overall, their results indicate that Kepler's container-level power estimates have a root mean squared error (RMSE) of 11.9 W compared to RAPL measurements, corresponding to an approximate fifteenfold overestimation.
All these findings are still relevant for the current version of Kepler, as they are based on the same underlying hardware measurements (i.e., RAPL) and a comparable attribution model.
Due to the significant changes in Kepler since their evaluation, this study evaluates the current state of Kepler as an update of the findings in \citet{11371310}.

\citet{CENTOFANTI2024110371} evaluated open-source power measurement tools for containerized cloud environments.
Their evaluation included Scaphandre as well as Kepler (v0.5.5), and they concluded that Kepler is underestimating the power in their scenario compared to Scaphandre.
However, compared to the external measurements conducted in their experiments, both tools underestimate the total system power as they rely on RAPL or models for their power measurements, which just focus on the CPU power consumption.
The present study evaluates the current state of Kepler and Scaphandre.
Furthermore, it extends the previous work using a more common application type (a containerized REST service) receiving load from an external load driver.

\citet{10171575} evaluated software-based power meters with a focus on CPU and GPU measurements.
In their evaluation they also evaluated Scaphandre against external power meters and also found that it underestimates the power consumption of their test system compared to external hardware power meters.
Similar software-based power meters included in their evaluation like EnergyScope, PowerAPI, and Perf seem to produce comparable results for their measurement setup.
In contrast to the current study, they did not include measurements in containerized environments and did not assess the attribution accuracy at the transaction level.

\citet{Weigell2026} present a very recent study on process-level attributions in the METRION framework.
They propose a metamodel and an attribution model for attributing energy consumption to individual processes, based on RAPL measurements and process-level resource usage.
In their evaluation, the METRION framework is also compared to Scaphandre and EnergAt, and it is found that METRION often overestimates energy consumption because it has the highest overhead of the three tools.
The paper provides a link to the tool implementation, but this was not accessible at the time of writing, so it was not possible to include it in this study.

Another notable work on the level of containers is the Green Metrics Tool~\citep{Hoffmann2024}, available online\footnote{\url{https://github.com/green-coding-solutions/green-metrics-tool}}.
The tool is capable of attributing energy metrics from RAPL measurements and estimations to individual containers based on their resource consumption.
This tool serves as an experiment controller for a set of docker containers to gather repeatable measurements for a given software application.
It considers common pitfalls such as temperature or frequency scaling as they can influence the experiment results.
However, it is not meant as a measurement tool for regular runtime environments as it needs to have its own controlled environment.
Therefore, it is not being considered in the experiments of this work.

\subsection{Transaction-level attributions}

One of the earliest works on transaction-level attributions is presented by \citet{WANG201123}.
They introduce a software power analyzer for multicore computer systems, called SPAN.
SPAN provides a set of APIs to an application to control the measurement boundaries.
Therefore, an application can instrument its transactions by setting corresponding boundaries to evaluate their power consumption.
To calculate the power consumption, SPAN leverages power data for common processor operations such as integer or floating point operations gathered during a training phase.
In their evaluation using the SPEC2008Cjvm Benchmark, they are able to attribute power consumption with high accuracy.
However, as the SPAN implementation is not generally available and requires previous benchmarking, it was not included in this study.

\citet{10.1145/2168836.2168841} introduce eprof, an energy profiler for mobile applications.
Eprof is able to account the energy consumption of a smartphone at process, thread and transaction levels.
This enables mobile application developers to optimize their apps for energy efficiency, which is important due to the limited battery capacity of these devices.
As their work is mainly focused on mobile apps, not on server-side applications, it was not included in this evaluation.

Another work focusing on regular software systems in data centers is presented by \citet{6471014}.
They introduce Safari, a profiler that can be used to generate power profiles of each software function automatically.
In their approach, they execute the target functions in infinite loops at high CPU utilization rates.
As this requires a benchmark setup in which only the target function is executed, it is not applicable in scenarios in which multiple software systems are co-located on a hardware server.

\citet{noureddine-ie-2022} presents JoularJX, a tool that has been introduced to track the energy consumption of Java-based systems.
It is based on its predecessor Jalen~\citep{10.1145/2351676.2351699, 10.1007/s10515-014-0171-1} and attributes total energy measurements to threads and methods running in a Java Virtual Machine (JVM) process.
JoularJX can either work with RAPL, data provided by PowerJoular from underlying VMs or using regression models to derive the total energy consumption to attribute it to individual methods (transactions) of the JVM.
Due to its easy applicability to existing Java-based applications without any code modifications, it was included in this evaluation.
The internal attribution models used by JoularJX are presented in Section~\ref{subsec:joularjx}.

An alternative approach to track the energy use of Java-based software systems has been presented by \citet{brunnert-gutzy-ssp-2024}.
They introduce an OpenTelemetry Java Agent Extension (OTJAE) to track the resource usage of individual transactions.
However, compared to JoularJX, OTJAE is not relying on RAPL or pretrained regression models but employs a purely model-based approach to derive the energy consumption that is explained later in Section~\ref{subsec:otjae}.
The authors also present a comparison of JoularJX and OTJAE~\citep{10.1145/3696630.3728709}, in which both tools are compared for an application running as a regular process on a bare-metal setup without containerization or virtualization.
They found that JoularJX provides more accurate results compared to OTJAE because it is based on actual measurements.
The mathematical models on which OTJAE is based seem to perform well at higher CPU utilization rates but result in high error rates at lower utilization rates.
The present study extends the previous evaluation in several ways: all resources (CPU, memory, network, storage) supported by OTJAE are considered, not just CPU as in~\citet{10.1145/3696630.3728709}.
Furthermore, it incorporates virtualized environments and includes Kepler, PowerAPI, and Scaphandre in its comparative analysis.
This work also assesses the accuracy of the tools for co-located software components.


\section{Tool selection}
\label{sec:toolselection}

In addition to the scientific literature, a comprehensive search for energy attribution tools was conducted in the software engineering community starting from the list provided by the German Green Software Association\footnote{\url{https://landscape.bundesverband-green-software.de/}}.
The search focused on tools that are open-source, actively maintained, and have a significant user base (as indicated by GitHub stars) to ensure that the tools evaluated are relevant and widely used in practice.
Furthermore, the focus was on tools that support attribution at runtime and not only during the development phase, as the present evaluation focuses on runtime attribution.
After removing archived tools such as the \href{https://github.com/Breakend/experiment-impact-tracker}{experiment impact tracker}, 24 publicly available GitHub tools were identified that can be used to measure the energy consumption of software at runtime.
These tools vary in their attribution models, supported languages/runtimes, energy data sources, and attribution levels.
Tables~\ref{tab:tool_overview}, \ref{tab:tool_overview_energy_sources}, and~\ref{tab:tool_overview_attribution_levels} provide an overview of these tools, including their names, GitHub stars, last release dates, energy data sources, and attribution levels.

\begin{table*}
    \centering
    \small
    \caption{Energy Attribution Tools for Software Systems -- Basic Information}
    \label{tab:tool_overview}
    \resizebox{\linewidth}{!}{%
    \begin{tabular}{|c|l|l|r|c|l|}
        \hline
        \textbf{\#} & \textbf{Tool Name} & \textbf{Paper} & \textbf{Stars} & \textbf{Last Release} & \textbf{Runtime} \\
        \hline
        1 & \href{https://github.com/hubblo-org/scaphandre}{Scaphandre} & --- & 1{,}903 & v1.0.2 [2025] & Any \\
        \hline
        2 & \href{https://github.com/mlco2/codecarbon}{CodeCarbon} & --- & 1{,}727 & v3.2.3 [2026] & Any, focus on Python \\
        \hline
        3 & \href{https://github.com/sustainable-computing-io/kepler}{Kepler} & \citet{amaralKeplerFrameworkCalculate2023} & 1{,}470 & v0.11.4 [2026] & Any \\
        \hline
        4 & \href{https://github.com/saintslab/carbontracker}{Carbontracker} & \citet{anthony2020carbontrackertrackingpredictingcarbon} & 472 & v2.4.2 [2025] & Python \\
        \hline
        5 & \href{https://github.com/ml-energy/zeus}{ZEUS} & \citet{you2022zeusunderstandingoptimizinggpu} & 338 & zeus-v0.15.0 [2026] & Python \\
        \hline
        6 & \href{https://github.com/marmelab/greenframe-cli}{GreenFrame} & --- & 274 & v2.0.1 [2024] & Any \\
        \hline
        7 & \href{https://github.com/powerapi-ng/powerapi}{PowerAPI} & \citet{Fieni2024} & 246 & v2.10.0 [2025] & Any \\
        \hline
        8 & \href{https://github.com/ThijsRay/coppers}{Coppers} & --- & 189 & v0.1.1 [2022] & Rust \\
        \hline
        9 & \href{https://github.com/powerapi-ng/pyRAPL}{PyRAPL} & --- & 117 & v0.2.3.1 [2019] & Python \\
        \hline
        10 & \href{https://github.com/fvaleye/tracarbon}{Tracarbon} & --- & 109 & v0.10.0 [2026] & Python \\
        \hline
        11 & \href{https://github.com/joular/powerjoular}{PowerJoular} & \citet{noureddine-ie-2022} & 101 & 1.1.1 [2025] & Any \\
        \hline
        12 & \href{https://github.com/joular/joularjx}{JoularJX} & \citet{noureddine-ie-2022} & 93 & 3.1.0 [2026] & Java \\
        \hline
        13 & \href{https://github.com/Helmholtz-AI-Energy/perun}{perun} & \citet{10.1007/978-3-031-39698-4_2} & 90 & v0.9.1 [2026] & Python (mainly) \\
        \hline
        14 & \href{https://github.com/ceems-dev/ceems}{CEEMS} & \citet{10820816} & 65 & v0.12.3 [2026] & Any \\
        \hline
        15 & \href{https://github.com/HongyuHe/energat}{EnergAt} & \citet{10.1145/3698365.3698369} & 55 & v1.0.6 [2023] & Any \\
        \hline
        16 & \href{https://github.com/green-kernel/powerletrics}{powerletrics} & --- & 55 & --- [2024] & Any \\
        \hline
        17 & \href{https://github.com/powerapi-ng/smartwatts-formula}{SmartWatts} & \citet{9139675} & 32 & v2.4.1 [2025] & Any \\
        \hline
        18 & \href{https://github.com/GreenAI-Uppa/AIPowerMeter}{AI Power Meter} & --- & 23 & --- [2022] & Python \\
        \hline
        19 & \href{https://github.com/RETIT/opentelemetry-javaagent-extension}{OTJAE} & \citet{brunnert-gutzy-ssp-2024} & 20 & v0.0.19-alpha [2026] & Java \\
        \hline
        20 & \href{https://github.com/msg-systems/jpowermonitor}{jPowerMonitor} & --- & 14 & release-2-0-0 [2025] & Java \\
        \hline
        21 & \href{https://github.com/hitabisgmbh/oaklean}{oaklean} & --- & 11 & 0.1.7 [2026] & JavaScript/Node.js \\
        \hline
        22 & \href{https://github.com/FairCompute/energy-monitoring-tool}{EMT} & --- & 8 & v0.0.1-alpha2 [2025] & Any \\
        \hline
        23 & \href{https://github.com/green-kernel/procpower}{procpower} & --- & 4 & latest [2026] & Any \\
        \hline
        24 & \href{https://github.com/JamesPhung-dev/cWattsDoublePlus}{cWatts++} & \citet{8811765} & 0 & --- [2022] & Any \\
        \hline
    \end{tabular}}
\end{table*}

As can be seen from Table~\ref{tab:tool_overview_energy_sources}, most tools rely on Intel RAPL for energy data, which only captures CPU and DRAM power and misses other critical components (e.g., network and storage).
Furthermore, while many tools support attribution at the virtual machine, container, and process levels, only a few extend this granularity to individual software transactions, as shown in Table~\ref{tab:tool_overview_attribution_levels}.
The majority of tools are designed for any runtime environment, while a few are specifically designed for Python or Java applications.
Only two of the tools are specifically designed for Rust and JavaScript/Node.js applications.

\begin{table*}
    \centering
    \small
    \caption{Energy Attribution Tools -- Energy Data Sources}
    \label{tab:tool_overview_energy_sources}
    \begin{tabular}{|c|l|c|c|c|c|}
        \hline
        \textbf{\#} & \textbf{Tool Name} & \textbf{External/IPMI} & \textbf{RAPL} & \textbf{NVML/SMI} & \textbf{Model-based} \\
        \hline
        1 & \href{https://github.com/hubblo-org/scaphandre}{Scaphandre} & & x & & \\
        \hline
        2 & \href{https://github.com/mlco2/codecarbon}{CodeCarbon} & & x & x & x \\
        \hline
        3 & \href{https://github.com/sustainable-computing-io/kepler}{Kepler} & x (Experimental) & x & x & \\
        \hline
        4 & \href{https://github.com/saintslab/carbontracker}{Carbontracker} & & x & x & \\
        \hline
        5 & \href{https://github.com/ml-energy/zeus}{ZEUS} & & x & x & \\
        \hline
        6 & \href{https://github.com/marmelab/greenframe-cli}{GreenFrame} & & & & x \\
        \hline
        7 & \href{https://github.com/powerapi-ng/powerapi}{PowerAPI} & x & x & & x \\
        \hline
        8 & \href{https://github.com/ThijsRay/coppers}{Coppers} & & x & & \\
        \hline
        9 & \href{https://github.com/powerapi-ng/pyRAPL}{PyRAPL} & & x & & \\
        \hline
        10 & \href{https://github.com/fvaleye/tracarbon}{Tracarbon} & & x & x & \\
        \hline
        11 & \href{https://github.com/joular/powerjoular}{PowerJoular} & & x & x & x \\
        \hline
        12 & \href{https://github.com/joular/joularjx}{JoularJX} & & x & & \\
        \hline
        13 & \href{https://github.com/Helmholtz-AI-Energy/perun}{perun} & & x & x & \\
        \hline
        14 & \href{https://github.com/ceems-dev/ceems}{CEEMS} & x & x & x & \\
        \hline
        15 & \href{https://github.com/HongyuHe/energat}{EnergAt} & & x & & \\
        \hline
        16 & \href{https://github.com/green-kernel/powerletrics}{powerletrics} & & x & & \\
        \hline
        17 & \href{https://github.com/powerapi-ng/smartwatts-formula}{SmartWatts} & & x & & \\
        \hline
        18 & \href{https://github.com/GreenAI-Uppa/AIPowerMeter}{AI Power Meter} & & x & x & \\
        \hline
        19 & \href{https://github.com/RETIT/opentelemetry-javaagent-extension}{OTJAE} & & & & x \\
        \hline
        20 & \href{https://github.com/msg-systems/jpowermonitor}{jPowerMonitor} & & x & x & \\
        \hline
        21 & \href{https://github.com/hitabisgmbh/oaklean}{oaklean} & & x & & \\
        \hline
        22 & \href{https://github.com/FairCompute/energy-monitoring-tool}{EMT} & & x & x & \\
        \hline
        23 & \href{https://github.com/green-kernel/procpower}{procpower} & & x & & x \\
        \hline
        24 & \href{https://github.com/JamesPhung-dev/cWattsDoublePlus}{cWatts++} & & x & & x \\
        \hline
    \end{tabular}
\end{table*}

\begin{table*}
    \centering
    \small
    \caption{Energy Attribution Tools -- Attribution Levels}
    \label{tab:tool_overview_attribution_levels}
    \resizebox{\textwidth}{!}{%
    \begin{tabular}{|c|l|c|c|c|c|}
        \hline
        \textbf{\#} & \textbf{Tool Name} & \textbf{VM} & \textbf{Container} & \textbf{Process} & \textbf{Transaction} \\
        \hline
        1 & \href{https://github.com/hubblo-org/scaphandre}{Scaphandre} & x & x & x & \\
        \hline
        2 & \href{https://github.com/mlco2/codecarbon}{CodeCarbon} & & & x & x (Python) \\
        \hline
        3 & \href{https://github.com/sustainable-computing-io/kepler}{Kepler} & x (pre v0.10.0) & x & x & \\
        \hline
        4 & \href{https://github.com/saintslab/carbontracker}{Carbontracker} & & & x & x (Python) \\
        \hline
        5 & \href{https://github.com/ml-energy/zeus}{ZEUS} & & & x & x (Python) \\
        \hline
        6 & \href{https://github.com/marmelab/greenframe-cli}{GreenFrame} & & x & & \\
        \hline
        7 & \href{https://github.com/powerapi-ng/powerapi}{PowerAPI} & x (via VirtualWatts) & x & x (via cgroup) & \\
        \hline
        8 & \href{https://github.com/ThijsRay/coppers}{Coppers} & & & x & \\
        \hline
        9 & \href{https://github.com/powerapi-ng/pyRAPL}{PyRAPL} & & & x & \\
        \hline
        10 & \href{https://github.com/fvaleye/tracarbon}{Tracarbon} & & & x & x (Python) \\
        \hline
        11 & \href{https://github.com/joular/powerjoular}{PowerJoular} & x & & x & \\
        \hline
        12 & \href{https://github.com/joular/joularjx}{JoularJX} & & & x & x (Java) \\
        \hline
        13 & \href{https://github.com/Helmholtz-AI-Energy/perun}{perun} & & & x & \\
        \hline
        14 & \href{https://github.com/ceems-dev/ceems}{CEEMS} & x & x & x & \\
        \hline
        15 & \href{https://github.com/HongyuHe/energat}{EnergAt} & & & x & x (per thread) \\
        \hline
        16 & \href{https://github.com/green-kernel/powerletrics}{powerletrics} & & & x & \\
        \hline
        17 & \href{https://github.com/powerapi-ng/smartwatts-formula}{SmartWatts} & & x & x (via cgroup) & \\
        \hline
        18 & \href{https://github.com/GreenAI-Uppa/AIPowerMeter}{AI Power Meter} & & & x & x (Python) \\
        \hline
        19 & \href{https://github.com/RETIT/opentelemetry-javaagent-extension}{OTJAE} & & & x & x (Java) \\
        \hline
        20 & \href{https://github.com/msg-systems/jpowermonitor}{jPowerMonitor} & & & x & x (Java) \\
        \hline
        21 & \href{https://github.com/hitabisgmbh/oaklean}{oaklean} & & & x & x (NodeJS) \\
        \hline
        22 & \href{https://github.com/FairCompute/energy-monitoring-tool}{EMT} & & & x & \\
        \hline
        23 & \href{https://github.com/green-kernel/procpower}{procpower} & & & x & \\
        \hline
        24 & \href{https://github.com/JamesPhung-dev/cWattsDoublePlus}{cWatts++} & & & x & \\
        \hline
    \end{tabular}%
    }
\end{table*}

In order to select the tools for this evaluation, the following criteria were applied:

\begin{itemize}
    \item \textbf{Support for virtualized and containerized environments:} Priority was given to tools that can attribute energy consumption in virtual machines and containers, as these are common runtime environments in modern cloud-based infrastructures. Out of the list in Table~\ref{tab:tool_overview_attribution_levels}, only tools 1 (\href{https://github.com/hubblo-org/scaphandre}{Scaphandre}), 3 (\href{https://github.com/sustainable-computing-io/kepler}{Kepler}), 6 (\href{https://github.com/marmelab/greenframe-cli}{GreenFrame}), 7 (\href{https://github.com/powerapi-ng/powerapi}{PowerAPI}), 11 (\href{https://github.com/joular/powerjoular}{PowerJoular}), 14 (\href{https://github.com/ceems-dev/ceems}{CEEMS}), and 17 (\href{https://github.com/powerapi-ng/smartwatts-formula}{SmartWatts}) support VM and/or container-level attribution.
    \item \textbf{Support for process- and transaction-level attribution:} Tools that can attribute energy consumption at the process and transaction levels were also prioritized, as this granularity is essential for understanding the energy impact of specific software components and operations. Out of the list in Table~\ref{tab:tool_overview_attribution_levels}, only tools 2 (\href{https://github.com/mlco2/codecarbon}{CodeCarbon}), 4 (\href{https://github.com/saintslab/carbontracker}{Carbontracker}), 5 (\href{https://github.com/ml-energy/zeus}{ZEUS}), 10 (\href{https://github.com/fvaleye/tracarbon}{Tracarbon}), 12 (\href{https://github.com/joular/joularjx}{JoularJX}), 15 (\href{https://github.com/HongyuHe/energat}{EnergAt}), 18 (\href{https://github.com/GreenAI-Uppa/AIPowerMeter}{AI Power Meter}), 19 (\href{https://github.com/RETIT/opentelemetry-javaagent-extension}{OTJAE}), 20 (\href{https://github.com/msg-systems/jpowermonitor}{jPowerMonitor}), and 21 (\href{https://github.com/hitabisgmbh/oaklean}{oaklean}) support process- and transaction-level attribution.
    \item \textbf{Active maintenance:} Only tools with a release in 2025 or 2026 were retained, reflecting a preference for active maintenance. This filter left the evaluation with tools 1 (\href{https://github.com/hubblo-org/scaphandre}{Scaphandre}), 2 (\href{https://github.com/mlco2/codecarbon}{CodeCarbon}), 3 (\href{https://github.com/sustainable-computing-io/kepler}{Kepler}), 4 (\href{https://github.com/saintslab/carbontracker}{Carbontracker}), 5 (\href{https://github.com/ml-energy/zeus}{ZEUS}), 7 (\href{https://github.com/powerapi-ng/powerapi}{PowerAPI}), 10 (\href{https://github.com/fvaleye/tracarbon}{Tracarbon}), 11 (\href{https://github.com/joular/powerjoular}{PowerJoular}), 12 (\href{https://github.com/joular/joularjx}{JoularJX}), 14 (\href{https://github.com/ceems-dev/ceems}{CEEMS}), 17 (\href{https://github.com/powerapi-ng/smartwatts-formula}{SmartWatts}), 19 (\href{https://github.com/RETIT/opentelemetry-javaagent-extension}{OTJAE}), 20 (\href{https://github.com/msg-systems/jpowermonitor}{jPowerMonitor}), and 21 (\href{https://github.com/hitabisgmbh/oaklean}{oaklean}).
    \item \textbf{Published research support:} Preference was given to tools for which attribution models are supported by published research, providing a robust basis for the evaluation and ensuring that the tools have been subjected to some level of academic scrutiny. After applying this filter, the evaluation was left with tools 3 (\href{https://github.com/sustainable-computing-io/kepler}{Kepler}), 4 (\href{https://github.com/saintslab/carbontracker}{Carbontracker}), 5 (\href{https://github.com/ml-energy/zeus}{ZEUS}), 7 (\href{https://github.com/powerapi-ng/powerapi}{PowerAPI}), 11 (\href{https://github.com/joular/powerjoular}{PowerJoular}), 12 (\href{https://github.com/joular/joularjx}{JoularJX}), 14 (\href{https://github.com/ceems-dev/ceems}{CEEMS}), 17 (\href{https://github.com/powerapi-ng/smartwatts-formula}{SmartWatts}), and 19 (\href{https://github.com/RETIT/opentelemetry-javaagent-extension}{OTJAE}).
    \item \textbf{Support for Java applications:} Given the prevalence of Java in enterprise software, tools that are specifically designed for Java-based applications were also preferred, as this allows evaluation of attribution for a widely used programming language. This filter was only applied to the tools with transaction-level attribution, as the VM-, container-, and process-levels are usually language independent, which left the evaluation with tools 3 (\href{https://github.com/sustainable-computing-io/kepler}{Kepler}), 7 (\href{https://github.com/powerapi-ng/powerapi}{PowerAPI}), 11 (\href{https://github.com/joular/powerjoular}{PowerJoular}), 12 (\href{https://github.com/joular/joularjx}{JoularJX}), 14 (\href{https://github.com/ceems-dev/ceems}{CEEMS}), 17 (\href{https://github.com/powerapi-ng/smartwatts-formula}{SmartWatts}), and 19 (\href{https://github.com/RETIT/opentelemetry-javaagent-extension}{OTJAE}).
    \item \textbf{Adoption in industry:} The adoption of the tools in industry was also considered, as this indicates their practical relevance and usability in real-world scenarios. In order to do this, highly adopted tools that also matched the evaluation's other selection criteria took priority. For the infrastructure-oriented container/process levels, the most relevant candidates by GitHub stars are \href{https://github.com/sustainable-computing-io/kepler}{Kepler} (1{,}470~stars) and \href{https://github.com/powerapi-ng/powerapi}{PowerAPI} (246~stars). For the Java-focused transaction level, the most relevant candidates are \href{https://github.com/joular/joularjx}{JoularJX} (93~stars) and \href{https://github.com/RETIT/opentelemetry-javaagent-extension}{OTJAE} (20~stars). It was decided to also add Scaphandre as a complementary tool for infrastructure-level attribution. Although \href{https://github.com/hubblo-org/scaphandre}{Scaphandre} lacks a peer-reviewed publication, it is the most widely adopted tool (1{,}903~stars) among the selected tools and the only selected infrastructure tool that also covers VM-level attribution.
\end{itemize}

Applying these criteria yields five tools or tool combinations: three covering infrastructure-level attribution (container, process, and VM) and two covering Java process- and transaction-level attribution.
Additional candidates from Tables~\ref{tab:tool_overview}, \ref{tab:tool_overview_energy_sources}, and~\ref{tab:tool_overview_attribution_levels} were not included because they either did not add attribution-level coverage beyond the selected set, did not match the Java and transaction-level focus of this evaluation, or provided less suitable maintenance/adoption/research trade-offs for this evaluation.
The attribution models of the selected tools are described in detail in Section~\ref{sec:attributionmodels}.

\begin{itemize}
    \item \textbf{Kepler}~\citep{amaralKeplerFrameworkCalculate2023}: As one of the most widely adopted infrastructure tools, Kepler was selected to cover container- and process-level attribution based on hardware event sampling and RAPL measurements.
    \item \textbf{Scaphandre}: Scaphandre complements Kepler as the only selected infrastructure tool that extends attribution to the VM level, covering the full range from virtual machines to containers and processes.
    \item \textbf{PowerAPI/SmartWatts}~\citep{Fieni2024,9139675}: PowerAPI with its SmartWatts attribution model was selected as a container- and process-level alternative, offering pluggable attribution models and support for both online and offline analysis.
    \item \textbf{PowerJoular/JoularJX}~\citep{noureddine-ie-2022}: The combination of PowerJoular and JoularJX was selected to bridge system-level RAPL measurements to individual Java transactions via stack-trace-based attribution, covering both process and transaction levels in virtualized and containerized environments.
    \item \textbf{OpenTelemetry Java Agent Extension (OTJAE)}~\citep{brunnert-gutzy-ssp-2024}: OTJAE was selected as a complementary Java transaction-level tool that relies on model-based energy calculations rather than direct hardware measurements, making it applicable in restricted-access environments such as public clouds.
\end{itemize}


%
%
%

\section{Attribution models}
\label{sec:attributionmodels}

To determine the energy consumption of software at the virtual machine, container, process, and transaction levels, Kepler, Scaphandre, PowerAPI, JoularJX, and OTJAE employ different approaches to estimate power consumption over time.
These approaches are outlined in the following sections to simplify the understanding of the experiment results.
One common denominator of most tools is the use of the Intel RAPL interface.

\begin{figure}[!htbp]
    \centering
    \includegraphics[width=0.5\textwidth]{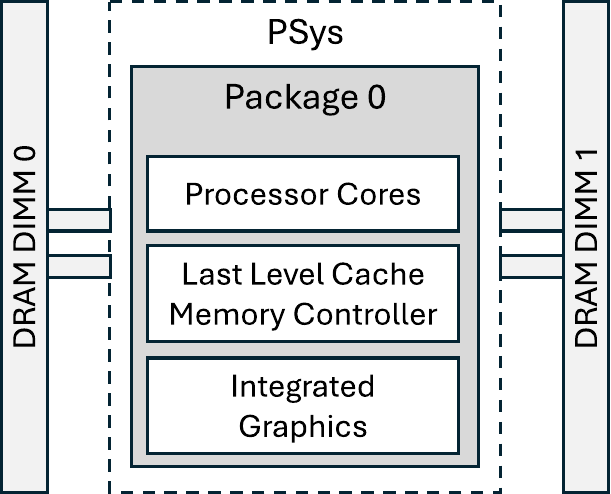}\hfill
    \caption{RAPL power domains (adapted from \citet{10.1145/3177754}). The dashed PSys domain encloses the whole system. Within it, the grey Package~0 domain covers one processor socket, comprising the processor cores, the last-level cache and memory controller, and the integrated graphics. The DRAM DIMMs attached to that socket's memory controller are shown outside the package, as they form a separate RAPL domain}
    \label{fig:RAPL_POWER_DOMAINS}
\end{figure}

RAPL provides direct access to the energy consumption of the processor and other components, such as random access memory (RAM), as illustrated in Fig.~\ref{fig:RAPL_POWER_DOMAINS}.
RAPL employs different domains to represent the components of a processor.
Each processor socket is represented as a package (see the grey box in the center of Fig.~\ref{fig:RAPL_POWER_DOMAINS}), encompassing the energy consumption of all processor cores, integrated graphics, and certain uncore components, such as last-level caches and the memory controller~\citep{10.1145/3177754}.
Another crucial RAPL domain is the DRAM domain, which measures the energy consumption of RAM attached to the integrated memory controller \citep{10.1145/3177754}.
Using model-specific registers (MSRs), applications can access the RAPL energy readings continuously at runtime.
Many of the following attribution models rely on these readings as they are more often accessible than external measurements.

\subsection{Kepler}
\label{subsec:kepler}

For Kepler it is important to note that it has been completely rewritten starting from version v0.10.0\footnote{\url{https://github.com/sustainable-computing-io/kepler/tree/v0.11.2?tab=readme-ov-file\#-major-rewrite-kepler-0100-and-above}} and that Kepler measurement results published in publications using older Kepler versions such as \citet{CENTOFANTI2024110371} are not directly comparable.
One of the main benefits of the newer version apart from the architectural improvements is the reduced number of access rights required to run Kepler on a server.
The following description and experiments refer to version v0.11.2 of Kepler, which is the version used for the evaluation in this work.

The current state of Kepler supports only bare-metal deployments and uses Intel RAPL as its power source.
It attributes the RAPL power demand (P\textsubscript{S}) to processes based on their CPU time\footnote{\url{https://github.com/sustainable-computing-io/kepler/blob/v0.11.2/docs/developer/power-attribution-guide.md}}.
The active power (\textit{ActivePower}) consumption is calculated using Intel RAPL by evaluating the current CPU utilization of the overall server (CPU\textsubscript{UTIL}) as shown in Eq.~\ref{eq:kepleractivepower}.

\begin{equation}
    Active Power =  CPU_{UTIL} \times P_{S}
    \label{eq:kepleractivepower}
\end{equation}

In their documentation they state the formula in Eq.~\ref{eq:keplerworkloadpower} for the attribution of the RAPL power to the individual processes and containers (workloads).
This means that they dispatch the active power consumption as shown in Eq.~\ref{eq:kepleractivepower} proportionally to each workload (e.g., process or container) based on the CPU utilization.

\begin{equation}
    Workload Power =  \frac{Workload CPU Time \Delta}{Node CPU Time \Delta} \times Active Power
    \label{eq:keplerworkloadpower}
\end{equation}

The CPU time for the node and the workload is collected using ProcFS.
For the CPU times Kepler employs a hierarchical approach to aggregate the CPU times from the process level to container and lower levels as shown in the following list.
Pods refer to a collection of containers in a Kubernetes environment; a virtual machine (VM) is again considered a process.
Overall, the node CPU time is the sum of the CPU time of all processes running on a node.

\begin{itemize}
    \item Process CPU Time = Process CPU time from \texttt{/proc/\textless{}pid\textgreater{}/stat}\footnote{\url{https://www.man7.org/linux/man-pages//man5/proc_pid_stat.5.html}}
    \item Container CPU Time = $\Sigma$(CPU time of all processes in the container)
    \item Pod CPU Time = $\Sigma$(CPU time of all containers in the pod)
    \item VM CPU Time = CPU time of the hypervisor process (e.g., KVM)
    \item Node CPU Time = $\Sigma$(All process CPU time deltas)
\end{itemize}

This CPU-time-based attribution approach has several limitations, as the Kepler developers also note in their documentation.
One of the key limitations is that it only works well for CPU-bound workloads, and likely underestimates I/O bound workloads.
Furthermore, it does not consider variations in CPU sleep (C-state) and performance (P-state) states, such as dynamic frequency scaling.
Frequency scaling in particular has a large impact on the number of instructions a processor can execute in a given time interval.
Therefore, in the old version of Kepler~\citep{amaralKeplerFrameworkCalculate2023} the authors used eBPF\footnote{\url{https://sustainable-computing.io/archive/design/ebpf_in_kepler/}} to capture CPU times, cycles, instructions and cache misses for each operating system process.
Kepler also used to consider the average CPU frequency during these times to account for dynamic frequency scaling that would influence the amount of instructions that can be executed during a given time interval.
However, due to the inherent complexities of these calculations the old version not only required root-level access to the system but also consumed more resources, which is counter-productive for a measurement tool that should optimize the power consumption.

\subsection{Scaphandre}
\label{subsec:scaphandre}

Similar to Kepler, Scaphandre attributes the overall power consumption measured using hardware measurements (e.g., using RAPL) to individual processes on a host\footnote{\url{https://hubblo-org.github.io/scaphandre-documentation/explanations/how-scaph-computes-per-process-power-consumption.html}}.
However, there are some differences in their attribution compared to what Kepler does.
First, Scaphandre relies on the number of jiffies instead of time to attribute the power to different processes.
Furthermore, it does not aggregate processes into containers or pods as Kepler does, but it allows users to tag process metrics with the container or pod to which they belong.
This allows doing a similar container- or pod-based aggregation like Kepler does.
Also, VM-based attributions are supported by Scaphandre for hypervisors such as QEMU/KVM.

However, overall it also reads the jiffies from the same sources as Kepler (e.g., /proc/stat\footnote{\url{https://www.man7.org/linux/man-pages//man5/proc_stat.5.html}} and \texttt{/proc/\textless{}pid\textgreater{}/stat}) and attributes the process power consumption (P\textsubscript{P}) based on these measurements.
Scaphandre attributes power to a process based on its share of the node's total CPU time capacity (CPU\textsubscript{UTIL\textsubscript{P}}), defined as the process's CPU time delta relative to the node's total CPU time capacity (Node CPU Time Capacity $\Delta$, i.e., all cores over the measurement interval, including idle time), as shown in Eq.~\ref{eq:scaphandreworkloadpower}\footnote{\url{https://github.com/hubblo-org/scaphandre/blob/v1.0.2/src/sensors/mod.rs\#L715}}.

\begin{equation}
    P_{P} = CPU_{UTIL_{P}} \times P_{S}, \quad CPU_{UTIL_{P}} = \frac{Process CPU Time \Delta}{Node CPU Time Capacity \Delta}
    \label{eq:scaphandreworkloadpower}
\end{equation}

The Node CPU Time Capacity $\Delta$ used here is derived from the aggregate \texttt{/proc/stat} counters, which include idle jiffies as part of the total\footnote{\url{https://github.com/hubblo-org/scaphandre/blob/v1.0.2/src/sensors/mod.rs\#L544}}, in contrast to the Node CPU Time $\Delta$ used by Kepler (see Eq.~\ref{eq:keplerworkloadpower}), which only sums the CPU time actually consumed by tracked processes and therefore excludes idle time.
Unlike Kepler, which first derives an active power estimate by scaling P\textsubscript{S} with the overall CPU utilization (Eq.~\ref{eq:kepleractivepower}) before attributing a workload's share of it (Eq.~\ref{eq:keplerworkloadpower}), Scaphandre attributes each process's share of the full system power directly, without this intermediate active/idle split.
Despite this conceptual difference, Kepler's two-step formula reduces to the same quantity: substituting Eq.~\ref{eq:kepleractivepower} into Eq.~\ref{eq:keplerworkloadpower} gives

\begin{equation}
    Workload Power = \frac{Workload CPU Time \Delta}{Node CPU Time \Delta} \times CPU_{UTIL} \times P_{S}
\end{equation}

Since CPU\textsubscript{UTIL} is itself the ratio of the actually consumed CPU time to the node's total capacity, i.e., CPU\textsubscript{UTIL} = Node CPU Time $\Delta$ / Node CPU Time Capacity $\Delta$, substituting this in gives

\begin{equation}
\begin{split}
    Workload Power &= \frac{Workload CPU Time \Delta}{Node CPU Time \Delta} \times \frac{Node CPU Time \Delta}{Node CPU Time Capacity \Delta} \times P_{S} \\
    &= \frac{Workload CPU Time \Delta}{Node CPU Time Capacity \Delta} \times P_{S} \\
    &= CPU_{UTIL_{P}} \times P_{S}
\end{split}
\end{equation}

so Kepler's workload power is algebraically identical to Scaphandre's, despite the different-looking formulas.
This holds regardless of the number of workloads on the node or how load is distributed between them, as long as Kepler's Node CPU Time $\Delta$ is consistent with the total activity reflected in its own CPU\textsubscript{UTIL} measurement.
It only breaks down when some CPU-consuming processes are invisible to Kepler's process enumeration (e.g., permission restrictions, cgroup boundaries, or short-lived processes missed between samples) but are still reflected in the system-wide CPU\textsubscript{UTIL} reading.



\subsection{PowerAPI and SmartWatts}
\label{subsec:powerapiandsmartwatts}

Unlike the simple CPU-time-based approaches described earlier, SmartWatts~\citep{9139675} uses Hardware Performance Counters (HWPC) and Elastic Net regression to dynamically estimate power consumption.
The PowerAPI architecture~\citep{Fieni2024} used by SmartWatts consists of a client-side HWPC sensor daemon deployed on each monitored node and a separate machine to calculate the power consumption based on the sensor data using the SmartWatts formula.
The sensor collects RAPL measurements, HWPC events, and cgroup information, reporting samples to the backend storage.
PowerAPI supports multiple backends, including MongoDB, InfluxDB, and Prometheus, and can be configured to store samples in JSON or CSV format.
The SmartWatts formula consumes these samples and produces power estimations at the granularity of nodes, VMs, containers, or processes storing results in various backends (JSON, CSV, MongoDB, InfluxDB, Prometheus).
This modular design supports both real-time power estimations and post-mortem analysis.

PowerAPI and SmartWatts work on the level of cgroups, which are readily available for containers and can also be used for process-level attribution.
However, if a specific process should be attributed, a cgroup needs to be created manually for this process and the process needs to be added to the cgroup.

For each RAPL power domain $res \in \{pkg, dram\}$, SmartWatts decomposes the total RAPL power consumption $p^{rapl}_{res}$ into a static component and a dynamic component as shown in Eq.~\ref{eq:smartwatts_power_decomposition}.
The static power $p^{static}_{res}$ represents the baseline power consumption of the host at idle and is determined by a dedicated idle monitoring component that runs at system boot.
This component logs RAPL measurements during periods of minimal activity (when idle CPU time and system process control activities exceed 99\%).
The median of these measurements, filtered using the interquartile range, is used as the static power value for each RAPL domain.
By default, SmartWatts does not distribute the static power consumption across active containers, treating it as fixed system overhead.

\begin{equation}
    p^{rapl}_{res} = p^{static}_{res} + p^{dyn}_{res}
    \label{eq:smartwatts_power_decomposition}
\end{equation}

For the dynamic power $p^{dyn}_{res}$, SmartWatts employs HWPC from the Linux perf events interface to estimate the power consumed by individual containers.
For a given processor frequency $f$, SmartWatts learns a power model $M^{f}_{res} = [\alpha_0, \ldots, \alpha_n]$, where each $\alpha_i$ is the learned regression coefficient expressing the marginal power contribution of HWPC event $e_i$, using Elastic Net regression that relates HWPC events $E^{f}_{res} = [e_0, \ldots, e_n]$ to the dynamic power of the RAPL domain.
Elastic Net regression combines two techniques to identify the most relevant hardware events and prevent overfitting, ensuring that only events with a strong influence on power consumption are assigned significant weights.
The resulting model estimates dynamic power as shown in Eq.~\ref{eq:smartwatts_dynamic_power}, with positive coefficients enforced during inference and the intercept constrained within the thermal design power (TDP) range.

\begin{equation}
    \widehat{p}^{dyn}_{res} = M^{f}_{res} \cdot E^{f}_{res} \quad \text{for some } f \in F
    \label{eq:smartwatts_dynamic_power}
\end{equation}

SmartWatts selects the most relevant HWPC events at runtime by computing the Pearson correlation coefficient between all available events from the Performance Monitoring Unit (PMU) and RAPL power measurements.
Only HWPC events from the PMU associated with the modeled component (e.g., core PMU for PKG) are considered.
Events with higher correlation than baseline events -- unhalted-cycles for CPU and llc-misses for DRAM -- are selected for the power model, with fixed HWPC counters prioritized to avoid consuming programmable counter slots.

Since modern CPUs employ dynamic frequency scaling via P-states, Turbo Boost, and C-states, SmartWatts maintains frequency-specific power models.
The average running frequency $F_{avg}$ is computed from the \texttt{APERF} and \texttt{MPERF} Model Specific Registers as shown in Eq.~\ref{eq:smartwatts_frequency} where $F_{base}$ is the processor base frequency extracted from the \texttt{PLATFORM\_INFO} MSR.
The \texttt{APERF} counter increments at the current operating frequency, while \texttt{MPERF} increments at the maximum (base) frequency.
These counters enable precise frequency tracking without consuming HWPC slots and account for performance states as well as idle C-states.
Sample tuples are grouped into memory by frequency layer, which enables SmartWatts to independently calibrate frequency-specific models and avoid overfitting to the current workload.

\begin{equation}
    F_{avg} = F_{base} \times \frac{\Delta APERF}{\Delta MPERF}
    \label{eq:smartwatts_frequency}
\end{equation}

To estimate the dynamic power $\widehat{p}^{dyn}_{res}(c)$ of an individual container $c$, SmartWatts applies the trained model $M^{f}_{res}$ to the container's HWPC events $E^{f}_{res}(c)$ as shown in Eq.~\ref{eq:smartwatts_container_power}:

\begin{equation}
    \widehat{p}^{dyn}_{res}(c) = M^{f}_{res} \cdot E^{f}_{res}(c)
    \label{eq:smartwatts_container_power}
\end{equation}

The intercept $\alpha_0$ included in $\widehat{p}^{dyn}_{res}(c)$ is distributed proportionally to each container based on its estimated share of dynamic power.
To prevent estimation outliers and ensure that the sum of all container power estimates does not exceed the total dynamic power, SmartWatts applies the capping shown in Eq.~\ref{eq:smartwatts_capped_power} where $\widetilde{p}^{dyn}_{res}(c) = \widehat{p}^{dyn}_{res}(c) - \alpha_0 \times (1 - \frac{\widehat{p}^{dyn}_{res}(c) - \alpha_0}{\widehat{p}^{dyn}_{res} - \alpha_0})$.
This approach also enables SmartWatts to report a confidence interval for each container by scaling down the observed global error proportionally to its share.

\begin{equation}
    \left\lceil \widetilde{p}^{dyn}_{res}(c) \right\rceil = p^{dyn}_{res} \times \frac{\widetilde{p}^{dyn}_{res}(c)}{\widehat{p}^{dyn}_{res}}
    \label{eq:smartwatts_capped_power}
\end{equation}

SmartWatts continuously monitors the estimation error $\epsilon_{res} = |p^{dyn}_{res} - \widehat{p}^{dyn}_{res}|$ between the RAPL-measured dynamic power and the HWPC-estimated dynamic power for each RAPL domain.
When the error for a domain exceeds a configurable threshold (e.g., 5 W for CPU PKG, 1 W for DRAM), SmartWatts triggers an online calibration by recomputing the Elastic Net model using all accumulated samples in the history window.
This self-calibrating approach based on sequential learning eliminates the need for a separate training phase or architecture-specific model tuning.
A configurable minimum number of samples (default: 10) is required before a model update is triggered, and a configurable history window size (default: 60 samples) determines how many recent samples are retained for relearning.

\subsection{JoularJX and PowerJoular}
\label{subsec:joularjx}

JoularJX is designed to measure power not at the process or container level, but at the finer-grained level of individual software transactions within Java processes.
JoularJX periodically (by default, at 1-second intervals) allocates the total system energy consumption in joules (J), measured using RAPL, to individual processes and threads based on their CPU demand in the same interval, as detailed in the publication of its predecessor, Jalen \citep{10.1145/2351676.2351699, 10.1007/s10515-014-0171-1}, and on the JoularJX website\footnote{\url{https://joular.github.io/joularjx/ref/how_it_works.html}}.
This method involves distributing the system power consumption (P\textsubscript{S}) in watts (W) in a given time interval (derived from the energy measurements) proportionally
among processes, based on their CPU utilization (CPU\textsubscript{UTIL\textsubscript{P}}) as a percentage of the total system utilization (CPU\textsubscript{UTIL}).
The calculation takes a similar form to the one employed by Scaphandre in Eq.~\ref{eq:scaphandreworkloadpower}, though here CPU\textsubscript{UTIL} denotes the overall system's CPU utilization rather than its total available capacity (including idle time), so a process's power is attributed proportionally to its share of the system's actual utilization:

\begin{equation}
    P_{P} = \left( \frac{CPU_{UTIL_{P}}}{CPU_{UTIL}} \right) \times P_{S}
    \label{eq:joularjxprocesspower}
\end{equation}

JoularJX extends this approach to threads and specific methods executed by a thread within a given time interval.
Consequently, the overall process power (P\textsubscript{P}), calculated in the previous step, is then attributed to the threads
(P\textsubscript{thread}) of a process by examining the CPU utilization of a given thread (CPU\textsubscript{UTIL\textsubscript{thread}})
within that interval \citep{10.1145/2351676.2351699}:

\begin{equation}
    P_{thread} = \left( \frac{CPU_{UTILthread}}{CPU_{UTIL_{P}}} \right) \times P_{P}
    \label{eq:joularthreadpower}
\end{equation}

In a final step, JoularJX tracks the ratio of method executions within a single thread over a given time interval.
This ratio is used to determine the CPU utilization attributed to each method invocation (CPU\textsubscript{UTILmethod}).
This method-specific utilization value is then used to calculate the power consumption of a method:

\begin{equation}
    P_{method} = \left( \frac{CPU_{UTILmethod}}{CPU_{UTILthread}} \right) \times P_{thread}
    \label{eq:joularmethodpower}
\end{equation}

The power consumption of a complete transaction can be calculated by summing all method power values involved in a single transaction, as shown in Equation \ref{eq:joulartransactionpower}.
This calculation needs to be done manually and is only necessary when a transaction spans multiple threads.
For transactions that only use a single thread, the power consumption of the top-level method includes the entire call tree.

\begin{equation}
    P_{T} = \sum_{i=0}^{n} P_{method_{i}}
    \label{eq:joulartransactionpower}
\end{equation}

In the context of transaction-level attribution in processes operating within virtual machines (VMs), JoularJX utilizes PowerJoular as the underlying power source, leveraging its process-level attribution capabilities.
When monitoring a specific VM process, PowerJoular reads RAPL energy data every second and outputs the results to CSV files or in a single-value overwrite mode for real-time sharing with JoularJX.
The calculation for the VM process is the same as for JoularJX shown in Eq.~\ref{eq:joularjxprocesspower}, where the CPU utilization of the VM process is used to determine its share of the total system power consumption.
The measured power data is then written to a shared file accessible by both the host and guest operating systems, enabling JoularJX running inside the guest VM to consume this value as the VM's total power instead of relying on the RAPL measurements of the host.

\subsection{OpenTelemetry Java Agent Extension (OTJAE)}
\label{subsec:otjae}

\begin{figure}[!htbp]
    \centering
    \includegraphics[width=0.40\textwidth]{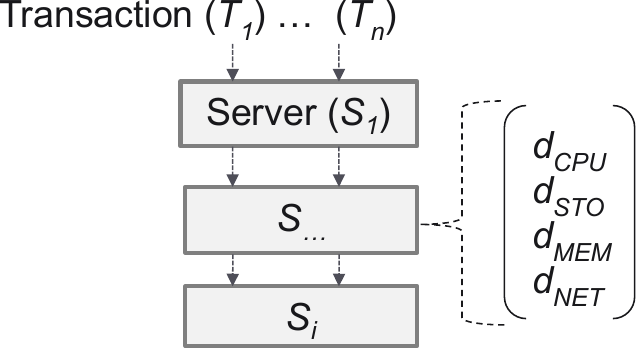}\hfill
    \caption{OTJAE metrics (adapted from \citet{BRUNNERT2017239}). For each transaction T\textsubscript{1} to T\textsubscript{n} entering a system, OTJAE records the CPU (d\textsubscript{CPU}), storage (d\textsubscript{STO}), memory (d\textsubscript{MEM}) and network (d\textsubscript{NET}) demand caused on every server S\textsubscript{1} to S\textsubscript{i} involved in processing that request}
    \label{fig:RESOURCE_PROFILE}
\end{figure}

OTJAE \citep{brunnert-gutzy-ssp-2024} not only focuses on CPU demand (d\textsubscript{CPU}), as do the other attribution models, but also measures the memory (d\textsubscript{MEM}), storage (d\textsubscript{STO}), and network (d\textsubscript{NET}) demand of an application to determine energy consumption.
Each of these metrics is captured for every transaction and server involved in request processing, as illustrated in Fig.~\ref{fig:RESOURCE_PROFILE}.
Unlike JoularJX, this tool does not employ a sampling-based approach but rather measures every transaction invocation.

OTJAE follows a methodology published by the Cloud Carbon Footprint (CCF)\footnote{\url{https://www.cloudcarbonfootprint.org/docs/methodology/}} project to calculate power consumption based on resource demand measurements for different resource types (CPU, memory, storage, network).
To determine the power consumption for CPU demands, the CCF methodology uses a simple model originally published by
Etsy as part of their Cloud Jewels conversion factors\footnote{\label{ETSY}\url{https://www.etsy.com/codeascraft/cloud-jewels-estimating-kwh-in-the-cloud}}.
This model utilizes data on the minimum (idle, P\textsubscript{CPUmin}) and maximum (100\% utilization, P\textsubscript{CPUmax}) power consumption of a processor
(e.g., obtained from SPECpower results\footnote{\url{https://www.spec.org/power_ssj2008/results/power_ssj2008.html}}) to calculate the actual power consumption (P\textsubscript{CPU}) based on the current CPU utilization (CPU\textsubscript{UTIL}) as follows:

\begin{equation}
    P_{CPU} = P_{CPUmin} + (CPU_{UTIL} \times (P_{CPUmax}-P_{CPUmin}))
    \label{eq:otelsystempower}
\end{equation}

This calculated CPU power value can then be attributed to individual processes based on their CPU utilization, similar to the model used by JoularJX shown in Equation \ref{eq:joularjxprocesspower}:

\begin{equation}
    P_{CPU_{P}} = \left( \frac{CPU_{UTIL_{P}}}{CPU_{UTIL}} \right) \times P_{CPU}
    \label{eq:otelprocesscpupower}
\end{equation}

In OTJAE this model has been extended for individual transactions by splitting the overall power consumption based on the CPU demand of a single transaction.
To achieve this, the CPU demand data is converted into a utilization value for a single transaction (CPU\textsubscript{UTIL\textsubscript{T}}) by summing all CPU demand values
(d\textsubscript{CPU}, measured in milliseconds (ms)) of a transaction in a given time interval (from t\textsubscript{0} to t\textsubscript{n} in seconds).
This sum is then divided by the duration of the time interval (converted to milliseconds by multiplying it with 1000) multiplied with the overall CPU core count (CPU\textsubscript{cores}), as follows:
\nopagebreak
\begin{equation}
    CPU_{UTIL_{T}} = \frac{\sum_{t=t_{0}}^{t_{n}} d_{CPU_{t}}}{CPU_{cores} \times (t_{n} - t_{0}) \times 1000}
    \label{eq:oteltransactionutilization}
\end{equation}

Using this data, the CPU power consumption of a transaction (P\textsubscript{CPU\textsubscript{T}}) can be calculated as follows:

\begin{equation}
    P_{CPU_{T}} = \left( \frac{CPU_{UTIL_{T}}}{CPU_{UTIL_{P}}} \right) \times P_{CPU_{P}}
    \label{eq:oteltransactioncpupower}
\end{equation}

For storage, memory, and network the CCF methodology provides a power consumption constant per GB (P\textsubscript{GB})\footnote{\url{https://www.cloudcarbonfootprint.org/docs/methodology}} depending on the type (RAM, HDD, SSD, or network), again following the initial publication by Etsy\textsuperscript{\ref{ETSY}} for storage and network.
Therefore, it is important to know how much data is consumed in a given time period, which can be calculated based on the resource demand measurements.
Since the resource demand measurement values (d\textsubscript{MEM}, d\textsubscript{NET}, d\textsubscript{STO}) are in bytes, they need to be multiplied by 10\textsuperscript{-9} to convert them to GB values.
Therefore, the calculation of power consumption for these resources is based on the sum of demand values in a given time period (typically one second) multiplied by the power consumption per GB for the different resource types as shown in Eqs.~\ref{eq:oteltransactionpowermemory},~\ref{eq:oteltransactionpowernetwork}, and~\ref{eq:oteltransactionpowerstorage}.

\begin{equation}
    P_{MEM} = \sum_{t_{0}}^{t_{n}}d_{MEM} * 10^{-9} * P_{GB_{MEM}}
    \label{eq:oteltransactionpowermemory}
\end{equation}

\begin{equation}
    P_{NET} = \sum_{t_{0}}^{t_{n}}d_{NET} * 10^{-9} * P_{GB_{NET}}
    \label{eq:oteltransactionpowernetwork}
\end{equation}

\begin{equation}
    P_{STO} = \sum_{t_{0}}^{t_{n}}d_{STO} * 10^{-9} * P_{GB_{STO}}
    \label{eq:oteltransactionpowerstorage}
\end{equation}

The total power consumption of a process (P\textsubscript{P}) or transaction (P\textsubscript{T}) can then be calculated as the sum of the power demands of the individual components as shown in Eqs.~\ref{eq:otelprocesspower} and~\ref{eq:oteltransactionpower}.
However, for the power values of the specific resources (P\textsubscript{CPU},P\textsubscript{MEM},P\textsubscript{NET},P\textsubscript{STO}) the corresponding sum of all resource demands for a specific transaction or the whole process should be used.

\begin{equation}
    P_{P} = P_{CPU_{P}} + P_{MEM_{P}} + P_{NET_{P}} + P_{STO_{P}}
    \label{eq:otelprocesspower}
\end{equation}

\begin{equation}
    P_{T} = P_{CPU_{T}} + P_{MEM_{T}} + P_{NET_{T}} + P_{STO_{T}}
    \label{eq:oteltransactionpower}
\end{equation}


\section{Experiment setup}
\label{sec:experimentsetup}

\begin{figure*}
    \centering
    \includegraphics[width=1.0\textwidth]{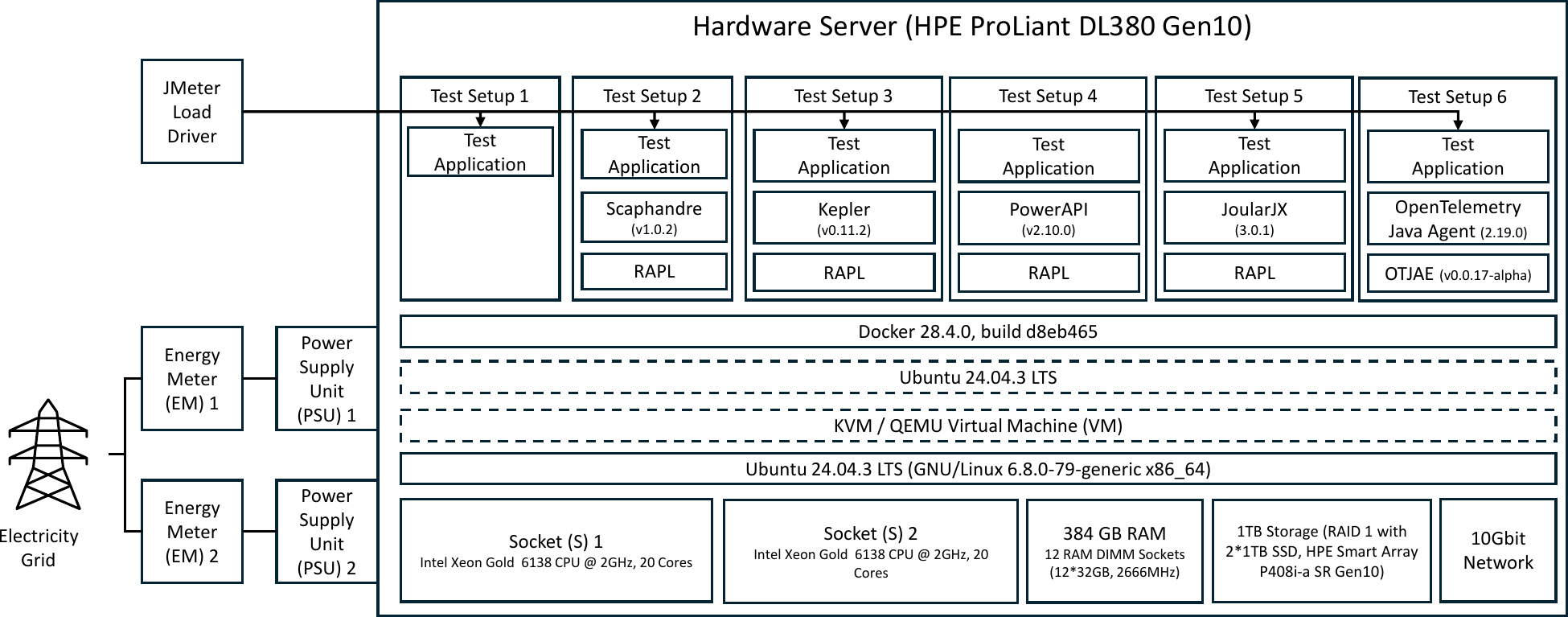}\hfill
    \caption{Experiment setup overview (adapted from \citep{10.1145/3696630.3728709}). The system under test is an HPE ProLiant DL380 Gen10 server with two Intel Xeon Gold 6138 CPUs and 384GB RAM. The test application runs as a container using Docker as the container runtime and receives its request load from an external JMeter load driver. The total power draw of the server is captured outside the software stack by the two energy meters (EM1 and EM2), one per power supply unit, which yields a ground truth that is independent of the tools under evaluation. The six test setups (TS) shown side by side differ only in the attribution tool attached to the same test application: TS1 uses none, TS2 Scaphandre, TS3 Kepler, TS4 PowerAPI, TS5 JoularJX, and TS6 the OpenTelemetry Java agent with OTJAE; the tools in TS2 to TS5 read Intel RAPL. The dotted layers show the KVM/QEMU virtual machine and its guest operating system, which are inserted between the container runtime and the host operating system only in the VM environment}
    \label{fig:experiment_setup}
\end{figure*}

To evaluate the accuracy of the attribution models outlined in Section~\ref{sec:attributionmodels}, the experiment setup shown in Fig.~\ref{fig:experiment_setup} is employed.
Testing is performed on a bare metal HPE ProLiant DL380 Gen10 server with two CPU sockets, each equipped with the same Intel Xeon Gold 6138\footnote{\url{https://www.intel.de/content/www/de/de/products/sku/120476/intel-xeon-gold-6138-processor-27-5m-cache-2-00-ghz/specifications.html}} processor.
Each processor has 20 cores (equivalent to 40 virtual threads due to the Intel Hyper-Threading feature) that run with a base frequency of 2GHz and a max turbo frequency of 3.7GHz.
The server is equipped with 384GB RAM, distributed across twelve RAM sockets containing twelve 32GB dual inline memory modules (DIMMs).
In addition, the server has two redundant power supply units (PSU)\footnote{\url{https://buy.hpe.com/de/de/options/power-supplies/server-power-supplies/flexible-slot-power-supplies/hpe-800w-flex-slot-platinum-hot-plug-low-halogen-power-supply-kit/p/865414-b21}}, whose power consumption can be measured using external energy meters (EM).
As EM, the measurement capabilities of the Rittal power distribution unit (PDU)\footnote{\url{https://www.rittal.com/de-de/products/PG20231215ITI101/PG20240403ITI201/PG20240913ITI001/PG20240925ZUB101/PRO115366}} of the rack in which the server is included are used.
The PDU allows measurement of the energy and power consumption of each power socket, therefore the energy consumption of the two power supply units of the server can be directly measured.

The experiment uses Ubuntu 24.04.3 LTS as operating system (OS) with Docker version 28.4.0 to isolate the test application from other applications on the operating system.
Furthermore, the KVM hypervisor is used to create a VM that uses QEMU for virtualization of the non-CPU resources.
The experiment is conducted either using an application container directly on the host OS (from now on referred to as the \textit{Container} environment) or using an application container inside a VM running on the host OS (from now on referred to as the \textit{VM} environment).
This is done to evaluate the attribution accuracy of the different attribution tools at the VM level, as well as at the container, process, and transaction levels.
As the VM is not used in all experiments, the additional layers of the KVM/QEMU virtualization and guest Ubuntu VM are shown as dotted lines in Fig.~\ref{fig:experiment_setup}.

\subsection{Test application}
\label{subsec:test-application}

A REST service implemented with the Spring framework, provided as an example application for OTJAE\footnote{\url{https://github.com/RETIT/opentelemetry-javaagent-extension/tree/v0.0.17-alpha/examples/spring-rest-service}}, is used as the test application.
This service receives load via the HTTP methods GET, POST, and DELETE, and generates load on the CPU, memory, disk, and network.
Each endpoint calls the same service method but uses different input parameters to generate varying resource demands.
The service method takes a size parameter that defines the amount of data to be processed during each request.
Within the service method, an integer array of the specified size is created and filled with random data to generate CPU and memory load.
Subsequently, the integer array is ordered using an inefficient sorting algorithm and written to a temporary file on disk to generate CPU and storage load.
Finally, the sum of the sorted data is calculated and sent back to the client as an HTTP response to generate network load.
For GET requests, the size parameter is set to 3,000, for POST requests to 4,000, and for DELETE requests to 6,000, resulting in increasing resource demands for each HTTP method.
Appendix~\ref{app:workload-profile} quantifies the actual per-request resource demand generated by each HTTP method, confirming that this results in the intended, increasing workload gradient across methods.

The application includes an Apache JMeter\footnote{\url{https://jmeter.apache.org}} load test script that executes this load using an open workload,
distributing an equal number of requests across each of the HTTP methods at any given time.
This load test script is used to generate different load levels, denoted by transactions per second (T/s), which are sent by an external JMeter load test driver to the system under test.

\subsection{Runtime setups}
\label{subsec:runtime-setups}

\begin{figure*}
    \centering
    \includegraphics[width=1.0\textwidth]{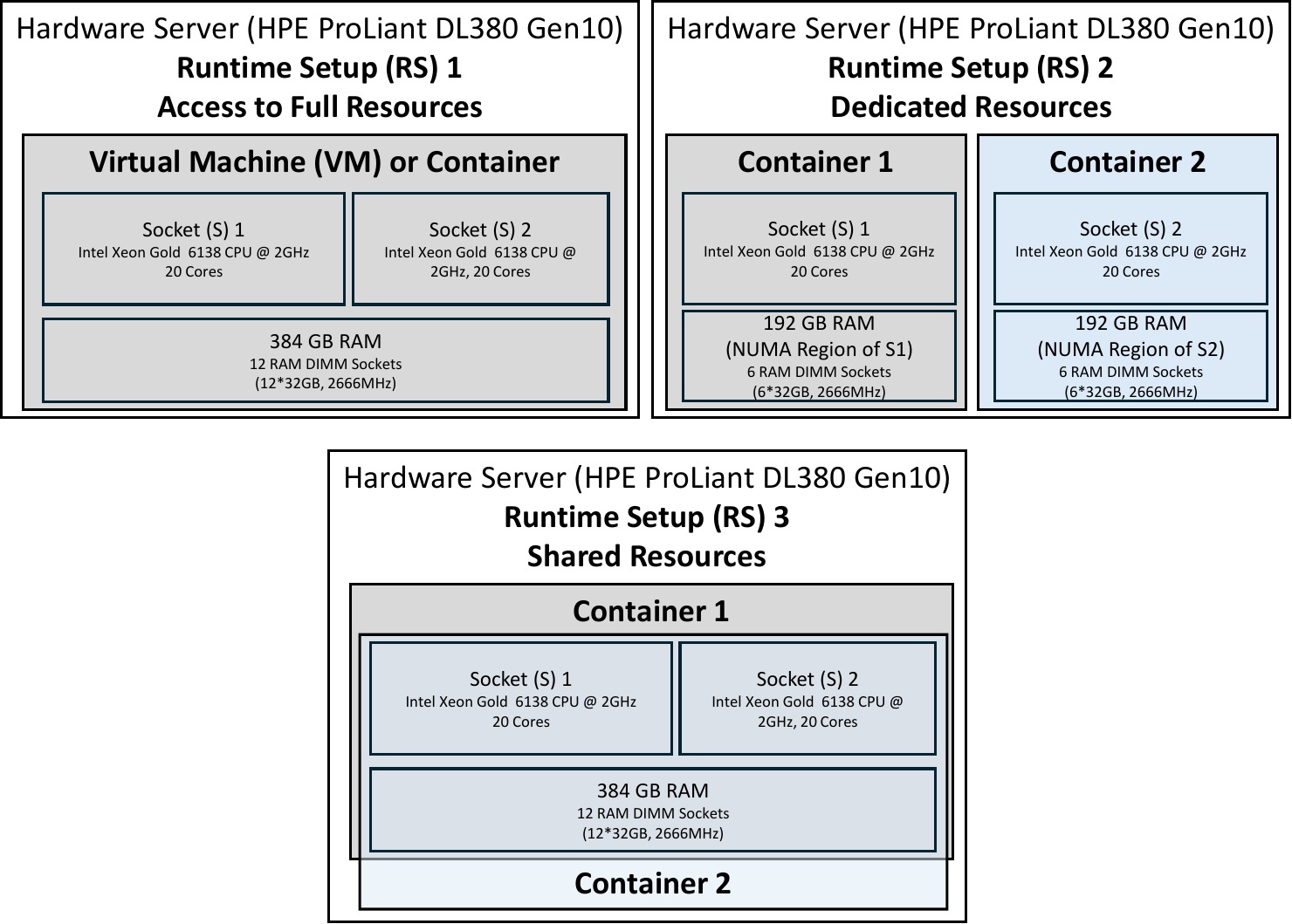}\hfill
    \caption{Runtime setups (RS), which vary the degree of resource contention between application instances. RS1 gives a single virtual machine or container access to all 40 CPU cores of both sockets and the full 384GB RAM, serving as the contention-free baseline. RS2 runs two containers, each pinned to the 20 cores of one socket and the 192GB RAM of that socket's NUMA region, so the two share the server but neither cores nor memory. RS3 runs two containers that both use all 40 cores and the full memory, which yields the highest contention. Virtual machines are used only in RS1, so that the contention setups cover every evaluated tool, including those that do not support VM-level attribution}
    \label{fig:runtime_setups}
\end{figure*}

To assess how resource contention affects attribution accuracy, the experiments vary the number of application instances and their resource allocation across three runtime setups (RS), as shown in Fig.~\ref{fig:runtime_setups}.
RS1 is used to address RQ1 (granularity) and, contrasted with the VM environment introduced above, RQ2 (virtualization); RS2 and RS3 are used to address RQ3 (multi-tenancy).

\begin{itemize}
    \item \textbf{RS1 - Access to full resources}: In this RS, a single instance of the test application is executed either in the \textit{Container} or in the \textit{VM} environment, which are measured in separate experiment runs rather than simultaneously. In both cases, the full 40 CPU cores (equivalent to two physical CPU sockets) and 384GB RAM are allocated to the application container on the host OS, or to the VM containing it, respectively. This mode serves as a baseline of the best achievable attribution accuracy on each attribution level as there is no resource contention between application instances.
    \item \textbf{RS2 - Dedicated resources}: Here, two instances of the test application are run in containers, each allocated all 20 CPU cores of one physical CPU socket and 192GB RAM that match the non-uniform memory access (NUMA) region of this socket.
    Virtual machines are not used in this setup, so that the contention scenarios cover every evaluated tool, including those that do not support attribution of energy consumption for virtual machines.
    This RS will already introduce some resource contention on the host OS as both application containers share the same physical hardware, but do not share any CPU cores or RAM.
    \item \textbf{RS3 - Shared resources}: In this RS, two instances of the test application are run in containers that are both allocated to the full hardware of the server.
    This RS introduces the highest resource contention on the host OS as both application containers share the same physical CPU cores and RAM.
    This RS represents a common scenario in cloud environments where multiple VMs and containers share the same physical resources.
\end{itemize}


\subsection{Test setups}
\label{subsec:test-setups}

Each RS is evaluated with six test setups (TS), where each TS attaches a different attribution tool (or no tool) to the application container.
This isolates the contribution of each tool's instrumentation and allows attribution results to be compared across all RS configurations:
\\

\textbf{TS1}: To evaluate the system and application behavior without any instrumentation, the test application is executed as a docker container without attaching any instrumentation agent.
This setup is used for the baseline measurements using external or hardware measurements without any attribution tools.
The other test setups are used to evaluate the attribution accuracy at VM, container, process, and transaction levels.

\textbf{TS2}: Here, the test application is started as a docker container and Scaphandre (version v1.0.2) is used to attribute energy consumption at container and process levels.
In the VM scenario, Scaphandre is installed on the host OS to attribute energy consumption at the VM level, and inside the VM to attribute energy consumption at container and process levels.

\textbf{TS3}: The test application is started here as a docker container, with Kepler (version v0.11.2) used to attribute energy consumption at container and process levels.
As the Kepler version used in this evaluation does not support VM-level attribution, this tool is not used in the VM scenario.

\textbf{TS4}: The test application is started here as a docker container, with the HWPC sensor from the PowerAPI framework (version v1.5.0) deployed to collect hardware performance counter and RAPL data, which is later processed offline using the SmartWatts formula (version v2.4.1) to attribute energy consumption at container and process levels.
As no PowerAPI model is currently available to attribute energy consumption at the VM level, this tool is not used in the VM scenario.

\textbf{TS5}: In this setup, the application is started with the JoularJX Java agent (version 3.0.1 with a reporting patch\footnote{The patch described in \url{https://github.com/joular/joularjx/issues/91} enables the per second reporting functionality of JoularJX, which was broken in version 3.0.1 whereas the total reporting worked.} applied) attached,
which continuously measures the CPU demand of the Java process and threads, as well as the energy consumption of the overall system using RAPL.
In the VM scenario, the PowerJoular agent is installed on the host OS to attribute energy consumption at the VM level.
JoularJX uses the PowerJoular data inside the VM to attribute energy consumption at process and transaction levels.

\textbf{TS6}: Here the test application is started using the OpenTelemetry Java agent (version 2.19.0)
and OTJAE (version v0.0.17-alpha) to capture the resource demand.\\

\subsection{Measurement tools}
\label{subsec:measurement-tools}

While the application is running under load, several metrics are measured using different tools:

\begin{enumerate}
    \item External power consumption per PSU (P\textsubscript{EM1} and P\textsubscript{EM2}) using the EMs
    \item Power consumption per socket (P\textsubscript{S1} and P\textsubscript{S2}) derived from RAPL energy readings using the power capping framework\footnote{\url{https://www.kernel.org/doc/html/latest/power/powercap/powercap.html}}. The processors of the system under test expose only the two RAPL package domains through the power capping framework; a DRAM domain is not available on this platform. P\textsubscript{S1} and P\textsubscript{S2} therefore cover the energy consumed by the two CPU packages, including cores and uncore components such as last-level caches and memory controllers, but not the energy consumed by the memory modules themselves.
    \item CPU utilization for the whole system (CPU\textsubscript{UTIL}) using \textit{/proc/stat}
    \item Process CPU utilization (CPU\textsubscript{UTIL\textsubscript{P}}) using \textit{/proc/[pid]/stat}
    \item Process memory demand (d\textsubscript{MEM\textsubscript{P}}) using \textit{/proc/[pid]/status}
    \item Process storage demand (d\textsubscript{STO\textsubscript{P}}) using \textit{/proc/[pid]/io}
    \item Power consumption per container (P\textsubscript{C}) and process (P\textsubscript{P}) using Scaphandre (TS2)
    \item Power consumption per container (P\textsubscript{C}) and process (P\textsubscript{P}) using Kepler (TS3)
    \item RAPL measurements, HWPC events, and cgroup information collected as CSV files at runtime by PowerAPI's HWPC sensor, from which power consumption per container (P\textsubscript{C}) and process (P\textsubscript{P}) is derived offline using the SmartWatts formula (TS4)
    \item Energy consumption per transaction in Joule (J) using JoularJX (TS5)
    \item Resource demand (d\textsubscript{CPU}, d\textsubscript{MEM}, d\textsubscript{STO}, d\textsubscript{NET}) per transaction collected by OTJAE, from which power consumption per transaction (P\textsubscript{T}) is derived using OTJAE's attribution model (TS6)
\end{enumerate}

To ensure comparable pre-conditions across all runs, processor temperatures are captured before and after each test using lm\_sensors\footnote{\url{https://github.com/lm-sensors/lm-sensors}} and the system is allowed to rest for at least five minutes between experiments to avoid thermal throttling~\citep{cruz2021green}.
Each experiment run lasts 12 minutes in total, with steady-state data collected during the central 10 minutes; the first and final 60 seconds are discarded as warm-up and ramp-down periods respectively to avoid measurement artefacts caused by tool startup and shutdown.

\subsection{Statistical analysis}
\label{subsec:statistical-analysis}

Each measurement is repeated three times to account for variability.
All result tables in Section~\ref{sec:experimentalresults} therefore report the sample mean and sample standard deviation (mean$\pm$std) across the three repetitions, computed from measurements collected and analyzed at per-second resolution using the aforementioned tools (except for Scaphandre, where a three-second interval was used instead, as detailed below).
Per-second is used as the common resolution across tools because it is the practical floor imposed by several of the tools included in this comparison: PowerJoular updates process power at most once per second via CSV\footnote{\url{https://github.com/joular/powerjoular/blob/1.1.1/src/powerjoular.adb\#L273}} and JoularJX aggregates its finer-grained stack samples into a power value on a hardcoded 1-second cycle\footnote{\url{https://github.com/joular/joularjx/blob/3.0.1/src/main/java/org/noureddine/joularjx/monitor/MonitoringHandler.java\#L53}}; PowerAPI's HWPC-sensor likewise defaults to a 1-second sampling interval\footnote{\url{https://github.com/powerapi-ng/hwpc-sensor/blob/v1.5.0/src/config.c\#L56}}, matching the setting used in this evaluation.
Kepler's Prometheus exporter, by contrast, recomputes fresh values whenever the scraped data exceeds its 500\,ms staleness threshold\footnote{\url{https://github.com/sustainable-computing-io/kepler/blob/v0.11.2/config/config.go\#L253}}, well within the per-second window used here. A finer aggregation interval would therefore not yield a meaningful cross-tool comparison, so no separate resolution-sensitivity analysis was performed.
Scaphandre's Prometheus exporter\footnote{\url{https://github.com/hubblo-org/scaphandre/blob/v1.0.2/src/exporters/prometheus.rs\#L180}} always checks whether the last metrics request was more than two seconds ago and, only if so, fetches fresh RAPL data and updates the Prometheus metrics.
Whenever the collection interval is set to a value lower than two seconds, the Scaphandre implementation will never update as the implementation always updates the last update timestamp when the Prometheus metrics endpoint is called, regardless of whether an update was performed\footnote{\url{https://github.com/hubblo-org/scaphandre/issues/434}}.
To avoid stale reads for Scaphandre, the measurement frequency for this tool was adjusted to three seconds to ensure that the counter values are always up to date, whereas all other tools use a one-second data collection interval.

Each repetition's per-second (or three-second, for Scaphandre) samples are first collapsed into a single mean value for that repetition.
Because all repetitions cover measurement windows of comparable length, this yields essentially the same mean as averaging all samples of the three repetitions directly, but the accompanying std expresses run-to-run variability rather than the spread of the underlying samples.
The boxplot accompanying each table pools these individual samples across all three repetitions, thereby showing within-run fluctuations and the empirical distribution's spread, skewness, and potential outliers.

Where a comparison is drawn between two quantities recorded within the same execution (e.g., P\textsubscript{EM} vs. P\textsubscript{S} in one run, or a tool's summed transaction power vs. its own process power in one run), the accompanying effect size is a paired Cohen's $d_z$~\citep{Cohen88} computed on the per-repetition differences.

Every attribution tool, however, is evaluated in its own dedicated test setup (Section~\ref{subsec:test-setups}), executed separately from the P\textsubscript{EM}/P\textsubscript{S} baseline and from every other tool.
P\textsubscript{S} and other same-load-level baselines used throughout Section~\ref{sec:experimentalresults} scale strongly with load, so pooling raw values across load levels as two independent samples would conflate this load-driven scaling with the effect under test.
Where this applies, each repetition's value is instead expressed as a deviation, or relative error for the P\textsubscript{S}-based accuracy comparisons, from that load level's own reference mean, before pooling across all load levels and summarizing the resulting load-centered values against zero.
Because these load-centered values are derived from a shared baseline estimate rather than from matched pairs, their effect size is reported as a one-sample Cohen's $d$~\citep{Cohen88}, the mean of the pooled values divided by their standard deviation, rather than as a paired $d_z$.

For the load-distribution experiments using runtime setups RS2 and RS3 (Section~\ref{subsec:runtime-setups}), a specific total load is distributed between two containers in fixed 50/50, 67/33, and 80/20 ratios.
The same one-sample $d$ is used for these comparisons in Section~\ref{sec:experimentalresults}, where each repetition's attributed power share is expressed as a deviation from the corresponding fixed workload-share target.
Because this target is a known constant rather than an estimated mean, the deviations remain independent across repetitions; they assess whether attributed power tracks the imposed workload distribution, rather than compare against physical-power ground truth.

A Wilcoxon signed-rank test~\citep{Wilcoxon45} is used for all three types of comparison rather than its parametric counterpart, as it does not assume normally distributed data, an assumption that cannot be safely made for power measurements.
Both $d_z$ and $d$ are reported descriptively: each is a mean difference standardized by its own sample standard deviation, which facilitates comparison of effect magnitude across conditions.
Inference itself rests solely on the rank-based test, so neither effect size reintroduces the normality assumption that this test avoids.
For a single load level, $n=3$ repetitions cannot yield conventional two-sided significance in an exact test; the results reported alongside a table therefore pool repetitions across all load levels, distribution variants, or scenarios of the runtime and test setup shown in that table, yielding $n$ between 9 and 18 depending on the comparison, and such a test supports a claim that a directional effect holds consistently across the whole experiment.
For the same-execution comparisons and for the deviations from the fixed target splits, whose observations are independent across runs, the test is evaluated exactly and the resulting $p$-values carry their conventional meaning.
For the load-centered comparisons, by contrast, the pooled values are not independent observations, as the three repetitions at each load level share that level's estimated reference mean; the accompanying $p$-values are therefore reported as descriptive indicators that a directional effect holds consistently across the experiment, and not as exact error probabilities or as conventional significance tests.

\subsection{Use of generative AI}
\label{subsec:generative-ai}

Mistral Vibe\footnote{\url{https://chat.mistral.ai}}, Anthropic Claude\footnote{\url{https://claude.ai/}}, and GitHub Copilot\footnote{\url{https://github.com/features/copilot}} were used to assist in developing the experiment automation and result-analysis scripts.
The author reviewed, tested, and validated the generated code and takes full responsibility for the resulting methods and analyses.

\section{Experimental results}
\label{sec:experimentalresults}

This section presents the experimental results\footnote{A replication package containing the raw data and the automation scripts used to perform the experiments and analyze the results is available here: \url{https://github.com/hm-green-it-lab/ase26}.} obtained using the experiment setup outlined in Section~\ref{sec:experimentsetup} and illustrated in Fig.~\ref{fig:experiment_setup}.
It begins with baseline measurements to evaluate the system's behavior under idle conditions, without any applied load.
Following this, the results at system, virtual machine, container, process, and transaction levels are presented, analyzing the accuracy and performance of the energy attribution models across these granularities.
Finally, the overhead introduced by the measurement tools is examined, providing insights into their impact on system performance and energy consumption.
Sections~\ref{subsec:system-level-results}--\ref{subsec:transaction-level-results} address RQ1 (granularity) in the isolated Container environment and RQ2 (virtualization) by contrasting the same levels between the Container and VM environments, Section~\ref{subsec:load-distribution-evaluation} addresses RQ3 (multi-tenancy), and Section~\ref{subsec:overhead-evaluation} examines tool overhead as a potential confound for the findings on all three research questions.

\subsection{Baseline measurements}
\label{subsec:baseline-measurements}

Before starting the actual experiments, baseline measurements captured the system's behavior without any load.
Furthermore, the different measurement tools outlined in Section~\ref{sec:experimentsetup} ran on the server without any load to quantify the overhead they create.
For this, external and hardware measurement devices recorded the power draw of the server, discarding the warm-up and ramp-down periods as described in Section~\ref{sec:experimentsetup}.
Three repetitions of each measurement accounted for variability.

\begin{figure*}
    \centering
    \includegraphics[width=1.0\textwidth]{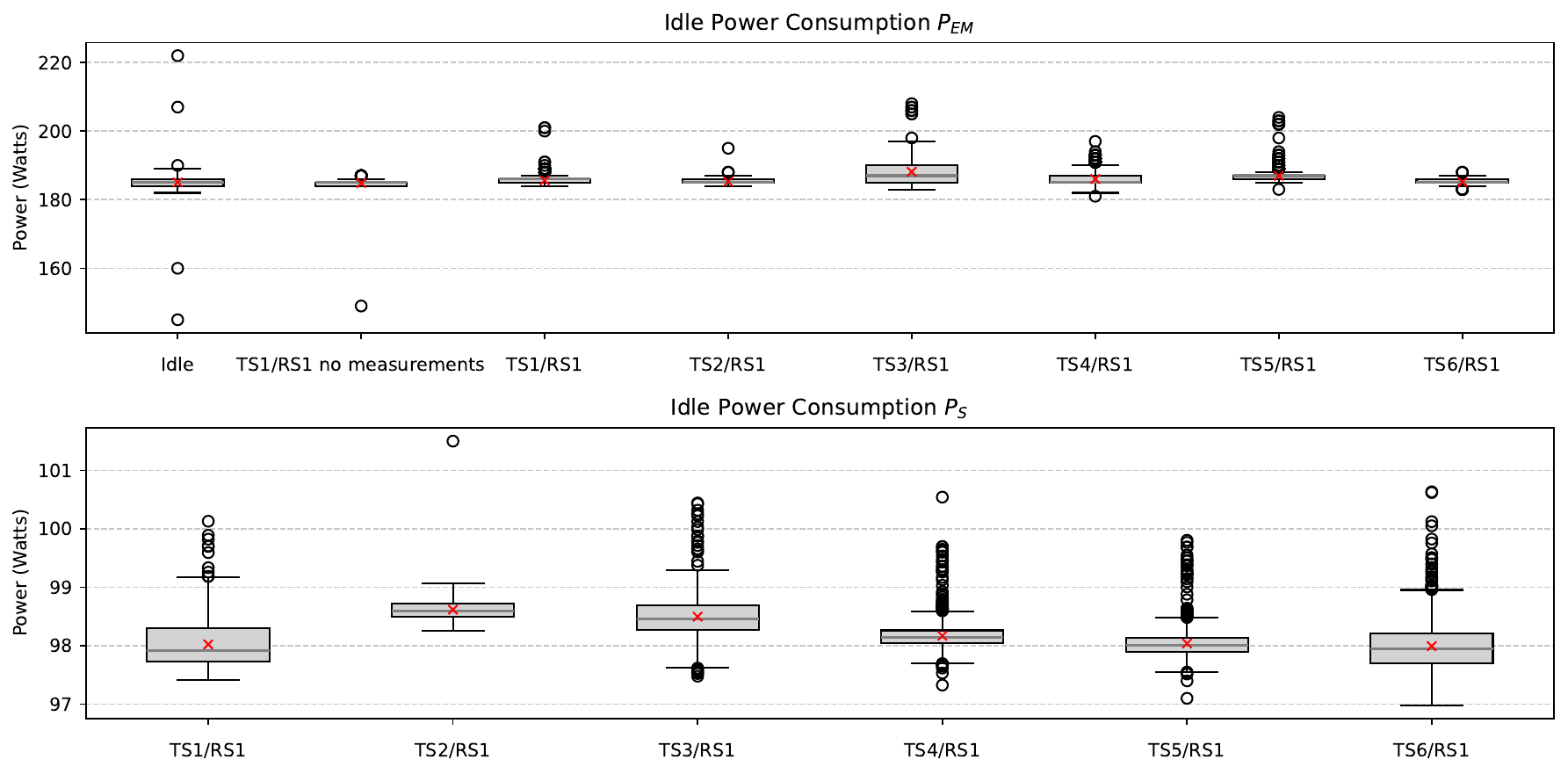}\hfill
    \caption{Idle power consumption overview (Environment: Container, Runtime setup: RS1). Boxplots of the per-second power readings across the three repetitions of each idle scenario, with the red cross marking the mean. The upper panel shows the externally measured power P\textsubscript{EM} and the lower panel the RAPL-measured system power P\textsubscript{S}, for the empty machine ("Idle"), the application container without monitoring ("TS1/RS1 no measurements"), and the six test setups TS1--TS6}
    \label{fig:idle_power_consumption_boxplot}
\end{figure*}

Fig.~\ref{fig:idle_power_consumption_boxplot} shows the idle power consumption measurement results on the Container environment in RS1.
The boxplots on the top show the idle power consumption measured externally using the EMs.
The boxplots on the bottom show the idle power consumption measured internally using Intel RAPL as a hardware measurement tool.
As there are two EMs (EM1 and EM2) and two sockets (S1 and S2), a power consumption (P) is received for each of these EMs (P\textsubscript{EM1},P\textsubscript{EM2}) and sockets (P\textsubscript{S1},P\textsubscript{S2}) via RAPL.
As the overall power consumption of the system is of interest, their results are combined in the following as shown in Eqs.~\ref{eq:combinedpowervaluesem} and \ref{eq:combinedpowervaluess}.

\begin{equation}
    P_{EM}=P_{EM1} + P_{EM2}
    \label{eq:combinedpowervaluesem}
\end{equation}

\begin{equation}
    P_{S}=P_{S1} + P_{S2}
    \label{eq:combinedpowervaluess}
\end{equation}

The first thing that is noticeable is that RAPL only captures a small fraction of the overall power consumption (98.02$\pm$0.36W (mean) out of 185.06$\pm$0.19W (mean) or about 53\% of the total).
This is expected as RAPL only captures power consumption related to the CPU socket whereas the EM captures the whole system including all hardware devices (e.g., memory, disks, network).
Furthermore, the EM captures the full power draw while not all power is forwarded to the internal components of a system due to the inefficiency of the power supply units (PSU).
The PSUs are 80 Plus Titanium rated and thus have an efficiency of about 90\% and 96\% depending on the load\footnote{\url{https://www.clearesult.com/80plus/program-details\#program-details-table}}.
Therefore between 4\% and 10\% (depending on the load) of the external power draw is lost during conversion, which accounts for $\sim$18.51W (10\%) in such idle measurements as the PSUs are less efficient in lower load scenarios.
This reduces the difference in the mean power consumption to 68.53W (185.06W - 18.51W - 98.02W) when measured externally vs. internally.
This EM-RAPL gap is present, large, and consistent across every measured scenario: pooling the paired per-repetition P\textsubscript{EM}-P\textsubscript{S} differences across all six tool scenarios (n=18) yields a very large paired effect size (Cohen's $d_z = 65.605$) and strong evidence that the gap remains consistently positive across the pooled repetitions (exact Wilcoxon signed-rank test, $p < 0.0001$).

However, when investigating the different idle measurements using the EM it becomes evident that running the test application container in TS1 with all resources allocated to the container ("TS1/RS1 no measurements", 184.86$\pm$0.21W) in idle does not change the power consumption appreciably.
The mean power consumption difference between a scenario where nothing is running on the machine ("Idle", 185.06$\pm$0.19W) and the application container ("TS1/RS1 no measurements") running on the machine is just -0.20W which is within the range of run-to-run variability.
It is also visible that the power consumption does not vary a lot in idle as the values are quite stable.

Also adding the measurement tools to collect the ProcFS and Powercap (RAPL) data (see section~\ref{subsec:measurement-tools}) on the machine every second only has a small impact on the power draw of the system (see "TS1/RS1", 185.62$\pm$0.44W).
Compared to the measurements of the application container in idle with no tools the mean power consumption is 0.76W higher, which is still within the range of run-to-run variability observed between the other repeated idle measurements.

Running Scaphandre (see "TS2/RS1", 185.27$\pm$0.13W), which exports measurements via a Prometheus HTTP metrics endpoint, does not show any real impact on the overall power consumption.
The mean value of the external measurements is nearly identical to the scenario without the tools (-0.35W).
One reason is likely that Scaphandre only ever updates the power attributions at most every two seconds for the Prometheus exporter regardless of the collection interval.

In contrast, running Kepler in TS3 on the host in RS1 without any additional load increases the power draw by 2.57W to 188.19$\pm$2.34W, despite using the same Prometheus-based collection approach.
This scenario also has by far the highest run-to-run variability observed among the eight baseline scenarios (std of 2.34W, versus at most 0.44W elsewhere).
This increase in power consumption is not just caused by the tool itself but also by the fact that the measurements of this tool are collected using the Prometheus metrics HTTP endpoint every second.
Therefore, just running Kepler without collecting this data or using a different data collection frequency might lead to different results but for the following experiments this is representative as the Kepler data is collected every second.

Running PowerAPI (see "TS4/RS1", 186.03$\pm$0.37W) does not show an appreciable impact on the overall power consumption either (+0.41W), with values close to those of the baseline measurement collection scenario (TS1/RS1).
Adding JoularJX (see "TS5/RS1", 186.96$\pm$0.14W) increases the power draw by about 1.34W.
OTJAE (see "TS6/RS1", 185.10$\pm$0.24W) does not increase the power draw; if anything, the mean is slightly lower (-0.52W).

When looking at the power consumption data collected using RAPL during the idle measurements, Scaphandre ("TS2/RS1", 98.62$\pm$0.07W) shows a minor internal impact (+0.60W) that was not visible in the external measurements, while the increase in power consumption for Kepler ("TS3/RS1", 98.50$\pm$0.25W, +0.48W) is also visible, but to a much smaller degree.
The increase in internally measured power consumption is below 1W for both, which is surprising for Kepler as the externally measured impact is much higher.
This is likely related to the network traffic caused by the fetching of metric data via HTTP, which is not captured by RAPL.
The RAPL data also shows a slight increase in power draw for PowerAPI ("TS4/RS1", 98.17$\pm$0.07W, +0.15W), while the increase for JoularJX ("TS5/RS1", 98.04$\pm$0.07W, +0.02W) is negligible, both markedly smaller than the internal impact observed for Scaphandre and Kepler.
The OTJAE ("TS6/RS1", 97.99$\pm$0.32W) power consumption is essentially unchanged (-0.03W) compared to the measurements without the tool, so no meaningful impact is visible.

\subsection{System-level results}
\label{subsec:system-level-results}

\begin{figure*}
    \centering
    \includegraphics[width=1.0\textwidth]{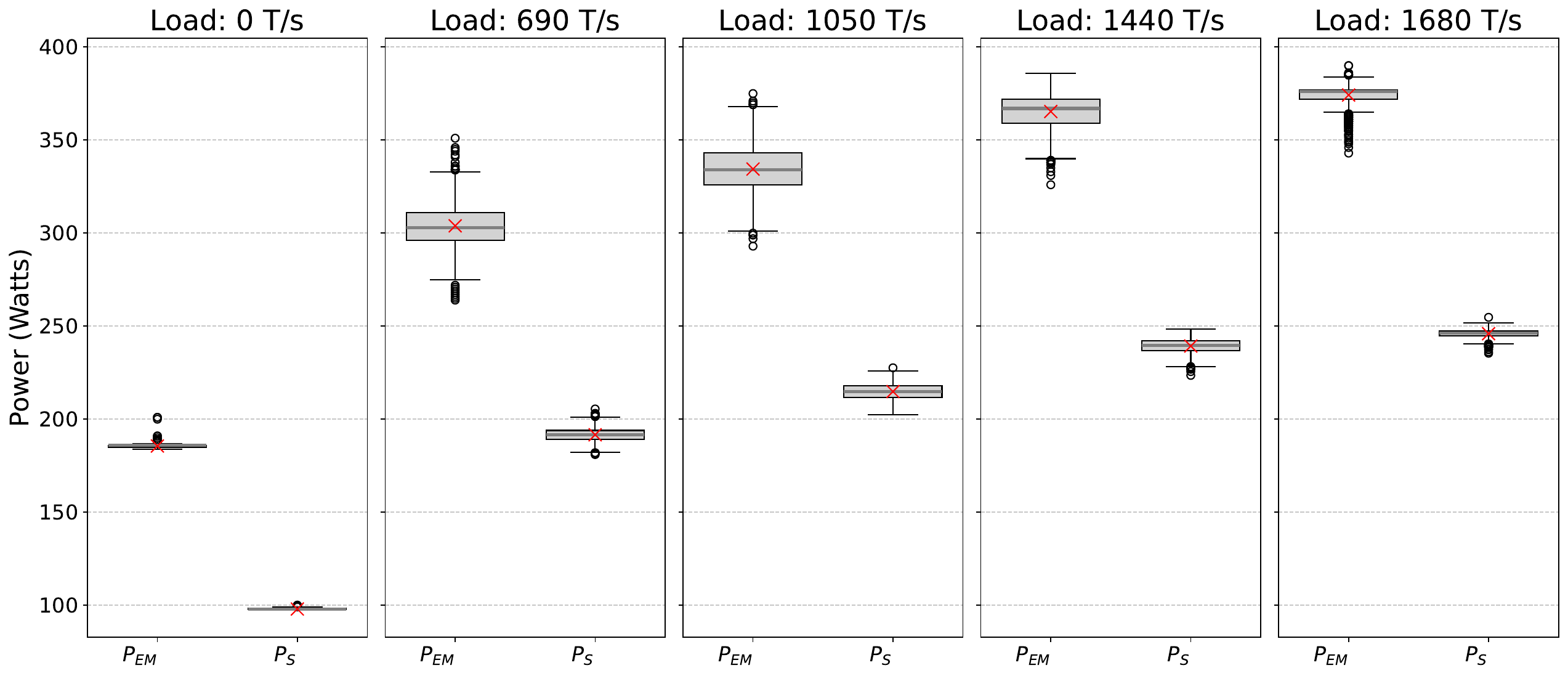}\hfill
    \caption{System power consumption by load level (Environment: Container, Runtime setup: RS1, Test setup: TS1). Each panel corresponds to one load level and contrasts the externally measured power P\textsubscript{EM} with the RAPL-measured system power P\textsubscript{S}; boxes summarize the per-second readings across the three repetitions, with the red cross marking the mean. Both grow with load, and P\textsubscript{EM} remains well above P\textsubscript{S} at every level}
    \label{fig:power_depending_on_utilization}
\end{figure*}

This section begins to address RQ1 by establishing, at the coarsest level of granularity, how closely the internally measured system power (P\textsubscript{S}) tracks the externally measured total (P\textsubscript{EM}) under RS1 as load increases; this system-level relationship is used as the reference against which the finer-grained container-, process-, and transaction-level attributions in the following sections are evaluated.
To understand how the system behaves under different load levels, the sample application ran in the container environment with TS1 and RS1 while the JMeter load test driver created four distinct load levels.
External and hardware-level measurement capabilities recorded the system energy consumption at each load level, as shown in Table \ref{tab:power_depending_on_utilization} and Fig.~\ref{fig:power_depending_on_utilization}.
For each load level, the experiment repeated each measurement three times, and the system rested for at least 5 minutes between all tests to reduce the temperature to a comparable level for each test execution \citep{cruz2021green}.
Table~\ref{tab:power_depending_on_utilization} includes a column P\textsubscript{$\Delta$}, which denotes the delta between the external (P\textsubscript{EM}) and internal (P\textsubscript{S}) power measurements which is calculated as shown in Eq.~\ref{eq:poweremsdelta}.

\begin{equation}
    P_{\Delta}=P_{EM} - P_{S}
    \label{eq:poweremsdelta}
\end{equation}

\begin{table}[!htbp]
    \centering
    \caption{Mean system power consumption by load level (Environment: Container, Runtime setup: RS1, Test setup: TS1); cells show mean$\pm$std across n=3 repetitions}
    \label{tab:power_depending_on_utilization}
        \begin{tabular}{ |c|c|c|c|c| }
            \hline
            Load (T/s)   & CPU\textsubscript{UTIL} (\%) & P\textsubscript{EM} (W)& P\textsubscript{S} (W)   & P\textsubscript{$\Delta$} (W)  \\
            \hline
            0 & 0.01$\pm$0.00 & 185.62$\pm$0.44 & 98.02$\pm$0.36 & 87.60$\pm$0.67 \\
            \hhline{|-|-|-|-|-|}
            690 & 28.52$\pm$0.73 & 303.98$\pm$1.34 & 191.63$\pm$0.73 & 112.35$\pm$0.62 \\
            \hhline{|-|-|-|-|-|}
            1050 & 48.58$\pm$2.40 & 334.55$\pm$3.50 & 214.86$\pm$2.76 & 119.69$\pm$2.21 \\
            \hhline{|-|-|-|-|-|}
            1440 & 74.67$\pm$3.90 & 365.35$\pm$3.49 & 239.32$\pm$2.53 & 126.03$\pm$1.00 \\
            \hhline{|-|-|-|-|-|}
            1680 & 90.79$\pm$3.49 & 374.20$\pm$0.96 & 245.97$\pm$1.11 & 128.24$\pm$0.21 \\
            \hline
        \end{tabular}
\end{table}

The difference in power consumption measured by the external meters (P\textsubscript{EM}) between idle and the highest tested load level is 188.58W (185.62W idle vs. 374.20W at 1680~T/s).
In contrast, the difference in RAPL measurements (P\textsubscript{S}) is 147.95W (98.02W idle vs. 245.97W at 1680~T/s).
The discrepancy between the external and internal measurements can be explained in part by the inefficiency of the power supply units, which are 80 Plus Titanium rated and thus have an efficiency of about 90\% and 96\% depending on the load\footnote{\url{https://www.clearesult.com/80plus/program-details\#program-details-table}}.
Approximately 4 to 10\% of the power is lost during conversion, depending on the total power draw.
Each of the two PSUs is capable of handling power draws of up to 800W; assuming an even split, the individual power draw of each PSU is $\sim$90W in idle and $\sim$190W at the highest tested load level.
This is equivalent to $\sim$11\% and $\sim$24\% of the rated capacity of these PSUs; at these load levels, the efficiency is between 90\% and 94\%.
Therefore, on average 8\% of the power measured externally is lost during conversion, which amounts to $\sim$15.1W for the EM growth rate.
This means that the difference between the external and internally measured power consumption growth is 25.54W (188.58W - 15.1W - 147.95W).
This systematic offset between P\textsubscript{EM} and P\textsubscript{S} is consistently positive and statistically robust across load levels: pairing repetitions at the session level across all five load levels (n=15) yields a large paired effect size (Cohen's $d_z = 7.542$) and strong evidence that the P\textsubscript{EM}-P\textsubscript{S} gap remains positive across the pooled repetitions (exact Wilcoxon signed-rank test, $p = 0.0001$), rather than reflecting measurement noise; the gap's magnitude, however, is not constant, growing from 87.60W at idle to 128.24W at the highest tested load level.

\begin{figure*}
    \centering
    \includegraphics[width=1.0\textwidth]{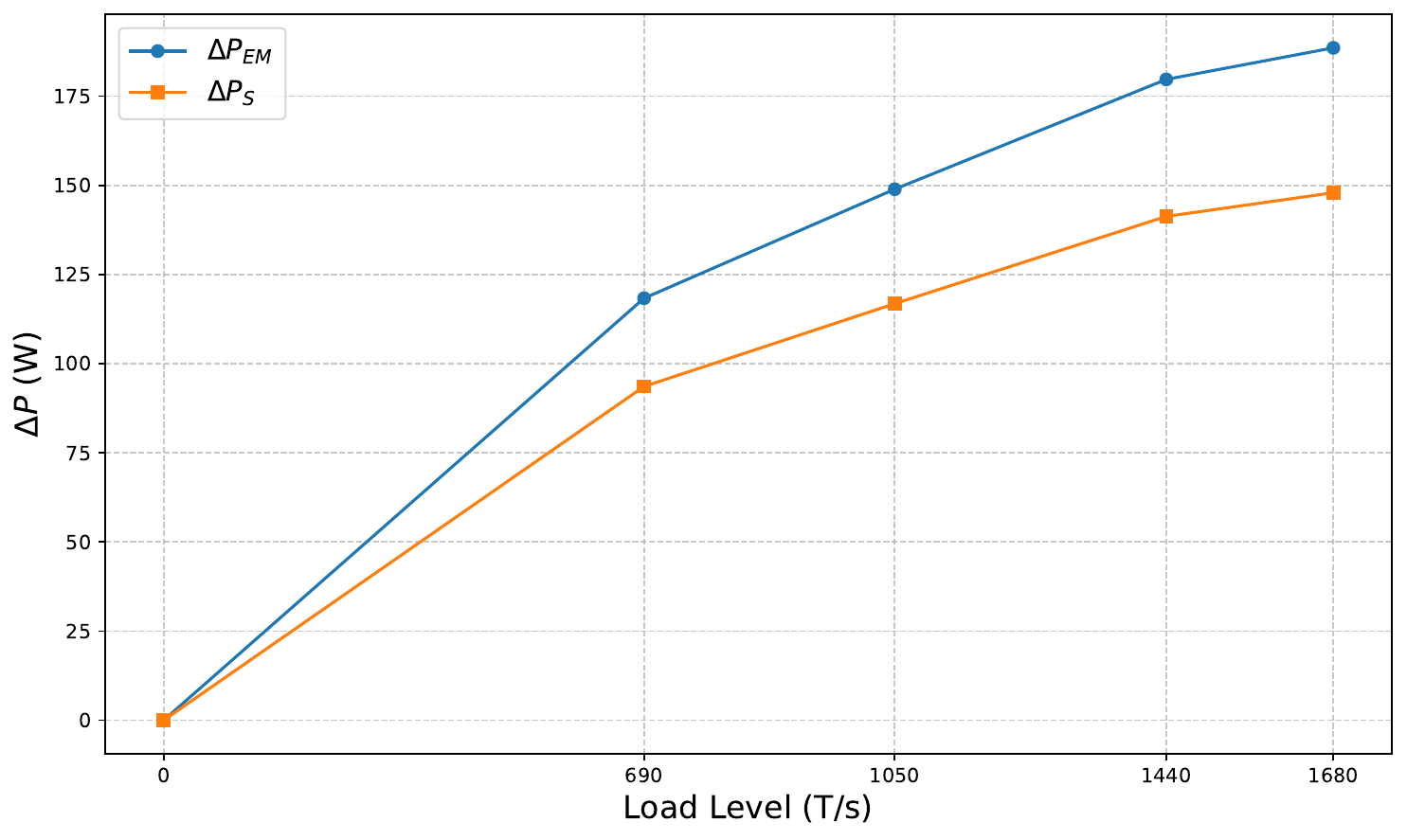}\hfill
    \caption{Power growth ($\Delta$P) relative to idle power draw for the external (P\textsubscript{EM}) and internal (P\textsubscript{S}) measurements, depending on load level (Environment: Container, Runtime setup: RS1, Test setup: TS1). Both curves rise steeply up to 1050~T/s and flatten towards the highest load levels, following a similar shape, which is what allows the RAPL-based P\textsubscript{S} to serve as the reference for the container-, process-, and transaction-level evaluations that follow}
    \label{fig:delta_power_depending_on_load_Level}
\end{figure*}

Furthermore, looking at the CPU utilization (CPU\textsubscript{UTIL}) during the different load levels, it is clearly visible that the growth in power consumption is mainly caused by the CPU utilization growth.
However, a small fraction of the power consumption growth cannot be attributed to the CPU and is likely caused by other resources that are utilized by the sample application and are not reflected in the RAPL measurements.
Overall, as shown in Fig.~\ref{fig:delta_power_depending_on_load_Level}, the growth in power consumption ($\Delta$P) relative to the idle power draw depending on the load level is quite similar for both measurement methods.
As such, the growth in power consumption is comparable when measured externally compared to the internal measurements.
This agreement is consistent with \citet{10.1145/3177754}, who similarly find RAPL readings to be highly correlated with plug power; such agreement likely depends on the workload, but it appears to hold for the workload used in this experiment, even though RAPL captures only about 53\% to 66\% of the externally measured total (see Section~\ref{subsec:baseline-measurements}).
Therefore, for the virtual machine-, container-, and process-level evaluations, the internal RAPL measurements can be used as a reference for the overall system power consumption.

\subsection{Virtual machine-level results}
\label{subsec:virtual-machine-level-results}

This section begins to address RQ2 by describing how, and how well, the evaluated tools propagate power attribution from the host into the VM environment; the resulting container-, process-, and transaction-level accuracy in the VM environment is then compared against the corresponding Container-environment (RS1) results in the following sections.

\begin{figure*} [ht]
    \centering
    \includegraphics[width=1.0\textwidth]{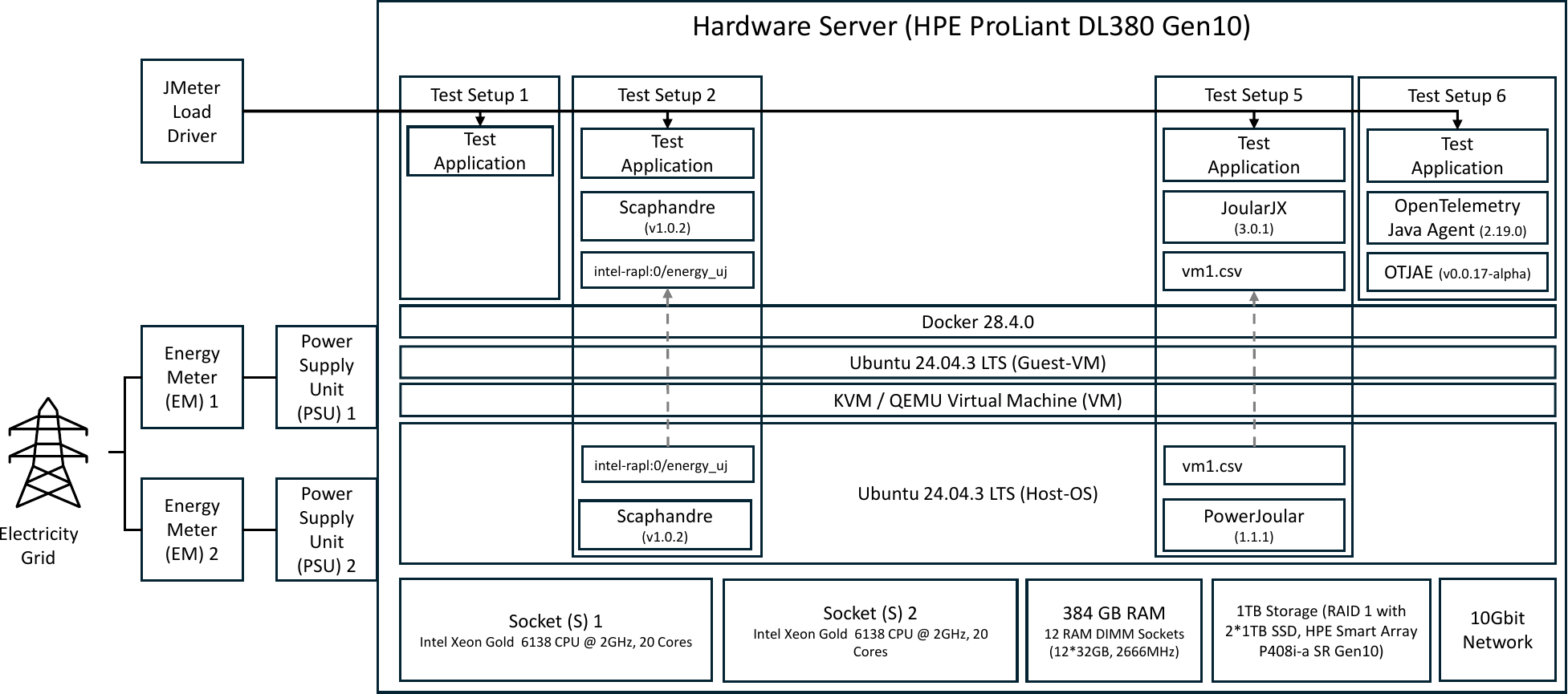}\hfill
    \caption{Virtual machine environment setup overview (adapted from \citep{10.1145/3696630.3728709}). Of the four test setups shown, only TS2 (Scaphandre) and TS5 (JoularJX with PowerJoular) propagate a host-side attribution into the guest, and they use different formats for it: Scaphandre's QEMU exporter writes a cumulative energy counter in microjoules into a directory tree that mimics the RAPL powercap file system (\texttt{intel-rapl:0/energy\_uj}), whereas PowerJoular repeatedly overwrites a CSV file holding the current power value of the VM (\texttt{vm1.csv}). TS1 (baseline without an attribution tool) and TS6 (model-based OTJAE) require no such transfer}
    \label{fig:vm-experiment-setup}
\end{figure*}

Despite some tools claiming to support virtual machine (VM) level power attribution, the experiments indicate that VMs are not well supported.
The only hypervisor most tools support is KVM, and the KVM VMs are often treated as just another OS process.
Among the evaluated tools, only Scaphandre and JoularJX (using PowerJoular) provide a host-side mechanism to attribute power to the VM process.
Kepler removed VM support with version v0.10.0 (see Section~\ref{sec:attributionmodels}) and PowerAPI archived its virtualwatts formula in September 2025\footnote{\url{https://github.com/powerapi-ng/virtualwatts-formula}}.
Therefore, it was decided not to report dedicated VM-level results as they are similar to the process-level results reported later in Section~\ref{subsec:process-level-results}.
Instead, the results for the VM environment are reported at the following levels (container, process, transaction) using Scaphandre, JoularJX (using PowerJoular), and OTJAE.
OTJAE does not require host-to-guest power propagation because it uses a purely model-based approach inside the VM.

The VM-level results are collected using the setup shown in Fig.~\ref{fig:vm-experiment-setup}, where the sample application is running in a guest VM on a host system.
For Scaphandre, a so-called QEMU exporter is used to attribute the RAPL data to the VM process and continuously writes the attributed energy for this VM as a cumulative counter in microjoules into a directory structure that mimics the RAPL powercap file system (see \texttt{intel-rapl:0/energy\_uj} in Fig.~\ref{fig:vm-experiment-setup}), which is then mapped into the VM file system\footnote{\url{https://hubblo-org.github.io/scaphandre-documentation/how-to_guides/propagate-metrics-hypervisor-to-vm_qemu-kvm.html}}.
A similar approach is used for JoularJX\footnote{\url{https://joular.github.io/powerjoular/ref/vm.html}} where PowerJoular\footnote{\url{https://github.com/joular/powerjoular}} is used to attribute the power consumption to the VM process and continuously overwrites a CSV file with the current power value of the VM (see \texttt{vm1.csv} in Fig.~\ref{fig:vm-experiment-setup}), which is then mapped into the VM file system.
Only for OTJAE no data transfer from the Hypervisor to the VM is necessary as OTJAE is using a pure model-based approach for the calculation.

The container-, process-, and transaction-level results therefore include two sets of results for each of these three tools, corresponding to the two environments (Container and VM).
When using the VM environment, the results are collected using the setup shown in Fig.~\ref{fig:vm-experiment-setup} and the results are attributed to the VM process.
When using the container environment, the results are collected using the setup shown in Fig.~\ref{fig:experiment_setup} and the results are attributed to the container process.

\subsection{Container-level results}
\label{subsec:container-level-results}

This section evaluates the accuracy of the tools capable of attributing power consumption at the container level (P\textsubscript{C}).
The results obtained in the Container environment provide the evidence for RQ1 (granularity), while comparing them with the results obtained for the same tools in the VM environment provides the evidence for RQ2 (virtualization).
Test setups TS2, TS3, and TS4 are applied on the Container environment, and TS2 additionally on the VM environment, both with resource setup RS1 (see Figs.~\ref{fig:experiment_setup} and \ref{fig:vm-experiment-setup}), to evaluate container-level power attribution by Scaphandre (P\textsubscript{C\textsubscript{Sc}}), Kepler (P\textsubscript{C\textsubscript{K}}), and PowerAPI (P\textsubscript{C\textsubscript{PA}}).

\begin{figure*}[ht]
    \centering
    \includegraphics[width=1.0\textwidth]{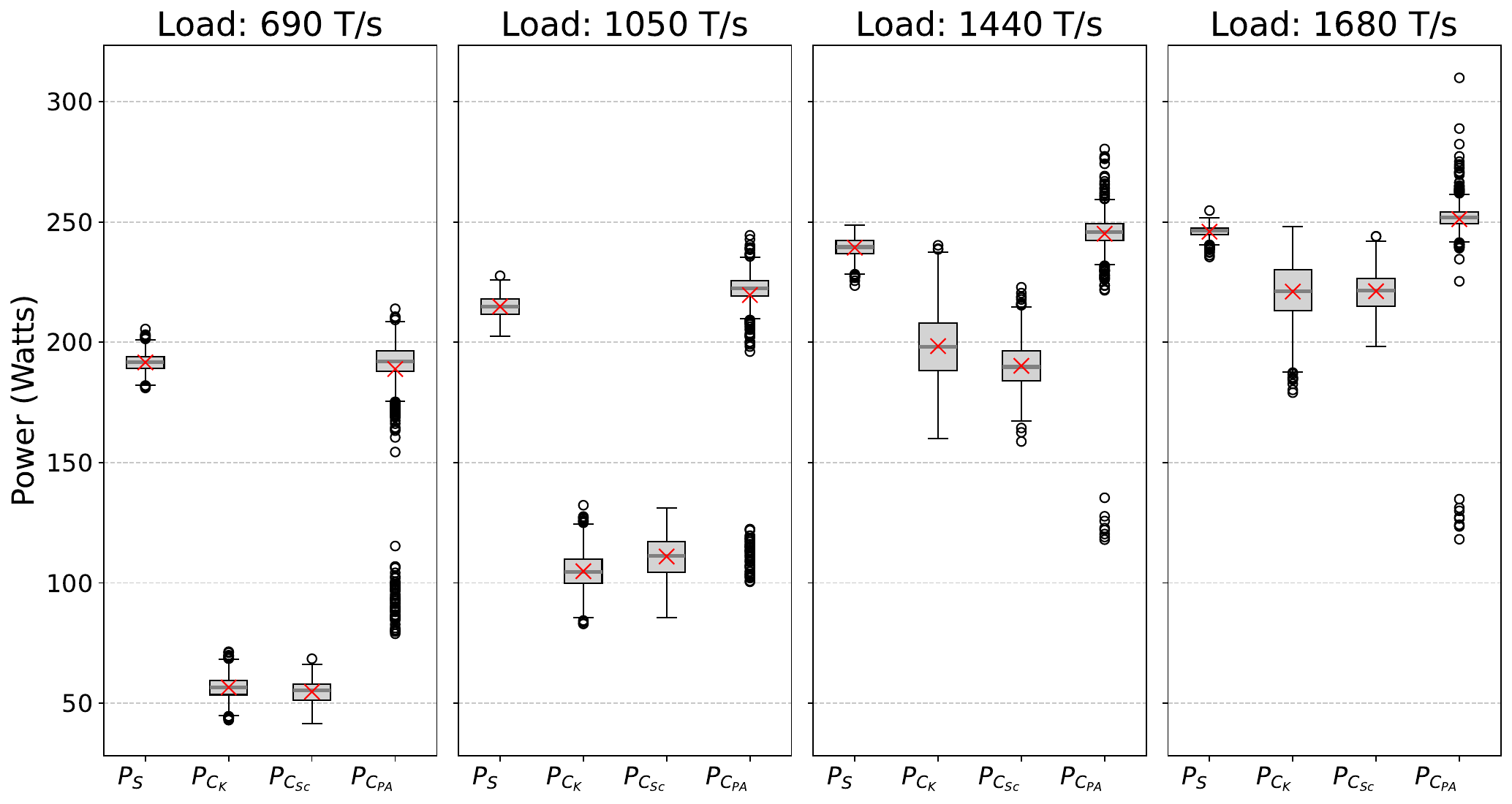}\hfill
    \caption{Container power consumption by load level (Environment: Container, Runtime setup: RS1). Each panel corresponds to one load level and compares the RAPL-measured system power P\textsubscript{S} with the container power attributed by Kepler (P\textsubscript{C\textsubscript{K}}), Scaphandre (P\textsubscript{C\textsubscript{Sc}}) and PowerAPI (P\textsubscript{C\textsubscript{PA}}); boxes summarize the per-second attributions across the three repetitions, with the red cross marking the mean. Kepler and Scaphandre fall far below P\textsubscript{S} at low load and approach it as load rises, whereas PowerAPI stays close to P\textsubscript{S} throughout}
    \label{fig:container_power_consumption_by_load}
\end{figure*}

\begin{figure*}[ht]
    \centering
    \includegraphics[width=1.0\textwidth]{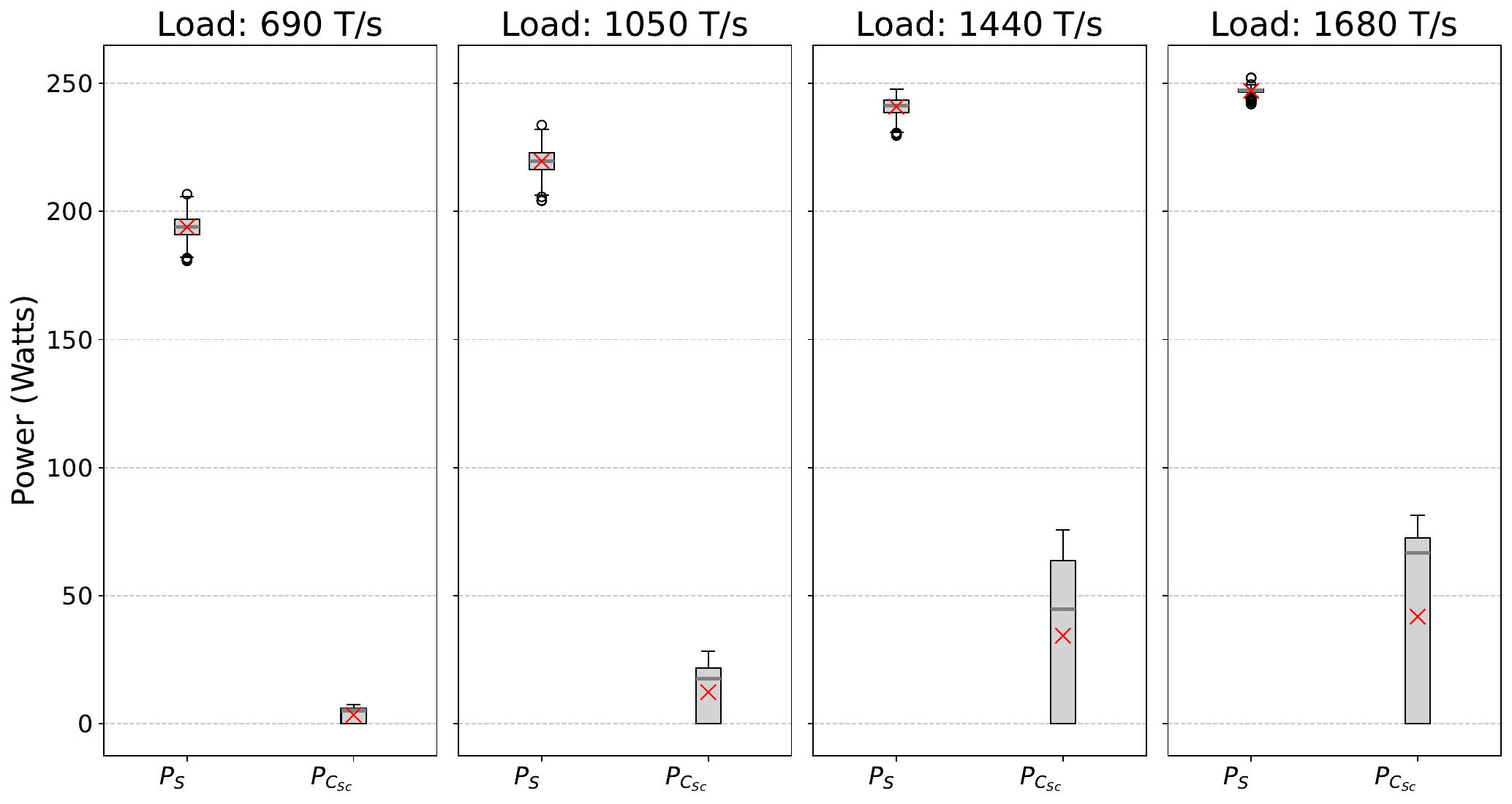}\hfill
    \caption{Container power consumption by load level (Environment: VM, Runtime setup: RS1). Layout as in Fig.~\ref{fig:container_power_consumption_by_load}, but for the VM environment, where only Scaphandre (P\textsubscript{C\textsubscript{Sc}}) provides container-level attribution. Its boxes remain far below the RAPL-measured system power P\textsubscript{S} at every load level}
    \label{fig:container_power_consumption_by_load_vm}
\end{figure*}

The results of these measurements are shown in Figs.~\ref{fig:container_power_consumption_by_load} and \ref{fig:container_power_consumption_by_load_vm} and Tables~\ref{tab:container_power_depending_throughput_container} and \ref{tab:container_power_depending_throughput_vm}, which show the aggregated results of three test runs for the different load levels for each environment (Container and VM, respectively).
The P\textsubscript{S} values are taken from the TS1 (no-instrumentation) measurements in the respective environment (Container or VM), serving as a reference for comparison.
The P\textsubscript{C} values in the table are average values calculated based on the output of the results of all three tools (see Sections~\ref{subsec:kepler}, \ref{subsec:scaphandre}, and \ref{subsec:powerapiandsmartwatts}) collected every second for Kepler and PowerAPI and every three seconds for Scaphandre.
The distribution of the P\textsubscript{C} values compared to the P\textsubscript{S} values are shown in Figs.~\ref{fig:container_power_consumption_by_load} and \ref{fig:container_power_consumption_by_load_vm}.
Finally, the table contains a relative delta value $\Delta$ between the actual total power consumption (which is P\textsubscript{S}, as all three tools are based on RAPL) and the attributed container power consumption, which is calculated as follows:

\begin{equation}
    \Delta=\frac{P_{C}}{P_{S}}
    \label{eq:powercsdelta}
\end{equation}

\begin{table*}
    \centering
    \caption{Mean container power consumption by load level (Environment: Container, Runtime setup: RS1); cells show mean$\pm$std across n=3 repetitions}
    \label{tab:container_power_depending_throughput_container}
    \resizebox{\textwidth}{!}{%
        \begin{tabular}{ |c|c|c|c|c|c|c|c| }
            \hline
            \multirow{2}{*}{Load (T/s)} & \multirow{2}{*}{P\textsubscript{S} (W)}  & \multicolumn{2}{|c|}{Kepler}  & \multicolumn{2}{|c|}{Scaphandre}  & \multicolumn{2}{|c|}{PowerAPI} \\
            \hhline{|~|~|-|-|-|-|-|-|}
            &  & P\textsubscript{C} (W) &  $\Delta$ (\%) & P\textsubscript{C} (W) &  $\Delta$ (\%) & P\textsubscript{C} (W) &  $\Delta$ (\%) \\
            \hline
            690 & 191.63$\pm$0.73 & 56.56$\pm$0.18 & 29.51$\pm$0.02 & 54.72$\pm$4.15 & 28.55$\pm$2.14 & 188.85$\pm$2.44 & 98.55$\pm$0.90 \\
            \hhline{|-|-|-|-|-|-|-|-|}
            1050 & 214.86$\pm$2.76 & 104.63$\pm$3.18 & 48.71$\pm$1.97 & 110.95$\pm$8.01 & 51.64$\pm$3.69 & 219.63$\pm$2.62 & 102.24$\pm$2.39 \\
            \hhline{|-|-|-|-|-|-|-|-|}
            1440 & 239.32$\pm$2.53 & 198.37$\pm$8.08 & 82.91$\pm$4.12 & 190.21$\pm$5.52 & 79.49$\pm$2.84 & 245.10$\pm$2.07 & 102.42$\pm$1.13 \\
            \hhline{|-|-|-|-|-|-|-|-|}
            1680 & 245.97$\pm$1.11 & 221.12$\pm$0.89 & 89.90$\pm$0.43 & 221.21$\pm$0.81 & 89.94$\pm$0.73 & 251.15$\pm$1.42 & 102.11$\pm$0.95 \\
            \hline
        \end{tabular}
    }
\end{table*}
\begin{table*}
    \centering
    \caption{Mean container power consumption by load level (Environment: VM, Runtime setup: RS1); cells show mean$\pm$std across n=3 repetitions}
    \label{tab:container_power_depending_throughput_vm}
    \resizebox{\textwidth}{!}{%
        \begin{tabular}{ |c|c|c|c| }
            \hline
            \multirow{2}{*}{Load (T/s)} & \multirow{2}{*}{P\textsubscript{S} (W)}  & \multicolumn{2}{|c|}{Scaphandre} \\
            \hhline{|~|~|-|-|}
            &  & P\textsubscript{C} (W) &  $\Delta$ (\%) \\
            \hline
            690 & 193.84$\pm$3.13 & 3.43$\pm$0.26 & 1.77$\pm$0.14 \\
            \hhline{|-|-|-|-|}
            1050 & 219.59$\pm$3.94 & 12.31$\pm$1.80 & 5.62$\pm$0.91 \\
            \hhline{|-|-|-|-|}
            1440 & 240.88$\pm$2.39 & 34.34$\pm$6.97 & 14.27$\pm$3.02 \\
            \hhline{|-|-|-|-|}
            1680 & 247.05$\pm$0.07 & 41.80$\pm$0.91 & 16.92$\pm$0.36 \\
            \hline
        \end{tabular}
    }
\end{table*}

It is clearly visible that the accuracy of the Kepler and Scaphandre attribution models in the Container environment grows with the CPU utilization whereas the PowerAPI model shows a more consistent performance across different utilization levels.
The attributed container power consumption of PowerAPI is in all cases higher than the attributed power by Kepler and Scaphandre.
For Kepler, this is a consequence of the fact that it only attributes the active power to a container (see Section~\ref{subsec:kepler}).
However, when also considering the difference between the idle power (98.02W) and the active power, it is noticeable that the linear attribution models used by Scaphandre and Kepler underestimate the power demand growth at lower utilization levels.
Especially at low load levels (e.g., 690T/s), the power draw increase of 93.61W (98.02W in idle to 191.63W at 690T/s) is substantially underestimated by both tools as they attribute only 56.56W (Kepler) or 54.72W (Scaphandre) to the container.
The similarity between the Kepler and Scaphandre values at each load level follows directly from the algebraic equivalence between their attribution models established in Section~\ref{subsec:scaphandre}: as only one container contributes meaningful load to an otherwise idle server, both models collapse to the same quantity, CPU\textsubscript{UTIL\textsubscript{P}} $\times$ P\textsubscript{S} (see Sections~\ref{subsec:kepler} and \ref{subsec:scaphandre}).
Because P\textsubscript{S} itself scales strongly with load (from 191.63W to 245.97W across the four tested load levels), pooling each tool's raw Watt values against P\textsubscript{S}'s raw Watt values as two independent samples would conflate this load-driven scaling with the tools' actual attribution accuracy.
To isolate the accuracy signal, each repetition's relative error, $(P_{C}-P_{S})/P_{S}$, is instead computed against that load level's own P\textsubscript{S} mean before pooling repetitions across all four load levels (n=12 each), and a one-sample Wilcoxon signed-rank test against zero is used in place of an independent-samples test.
This systematic underestimation by Kepler and Scaphandre is highly consistent under this load-centered analysis: both show a large one-sample Cohen's $d$ and a negative relative error in every one of the pooled repetitions (Wilcoxon signed-rank test) -- Kepler $d = -1.440$, $p = 0.0005$; Scaphandre $d = -1.492$, $p = 0.0005$.
As set out in Section~\ref{subsec:statistical-analysis}, the $p$-values of such load-centered comparisons are descriptive indicators that the effect holds consistently across the experiment rather than exact error probabilities, because the repetitions at each load level share that level's estimated reference mean; this qualification does not apply to the comparisons drawn within a single execution, such as a tool's summed transaction power against its own process power.
PowerAPI, in contrast, remains far more accurate in absolute terms, staying within about 2.5\% of P\textsubscript{S} at every load level, compared to Kepler and Scaphandre's 10--70\% underestimation; however, it shows a moderate positive relative error that is less consistent across the pooled repetitions (one-sample Cohen's $d = 0.700$, $p = 0.0522$), driven by a shift from a small underestimate at the lowest load level (98.55\% of P\textsubscript{S}) to a consistent slight overestimate ($\sim$102\%) at the three higher load levels.

While PowerAPI shows more accurate results, part of this advantage stems from its offline approach, whereas Kepler and Scaphandre are online tools that can be used to monitor the power consumption of containers in real-time.
Therefore, the PowerAPI results can be better fitted to the actual consumption over time using the SmartWatts formula.

Looking at the Scaphandre results for the VM environment, it is clearly visible that the accuracy of the attribution model is very low.
This is confirmed using the same load-centered relative-error approach introduced above, which yields an extremely large one-sample effect size (Cohen's $d = -13.738$) and a negative relative error in every pooled repetition (Wilcoxon signed-rank test, $p = 0.0005$).
While some of the inaccuracies can be explained by the fact that the attribution model is based on a linear regression model, one reason for this is the frequency with which the two Scaphandre instances are updated on the host and guest operating systems (see Fig.~\ref{fig:vm-experiment-setup}).
While the Scaphandre instance on the host is updating the energy attribution data in the VM files based on RAPL data every five seconds\footnote{\url{https://github.com/hubblo-org/scaphandre/blob/v1.0.2/src/exporters/qemu.rs\#L27}}, the Scaphandre instance on the guest using the Prometheus exporter is updating at most every two seconds\footnote{\url{https://github.com/hubblo-org/scaphandre/blob/v1.0.2/src/exporters/prometheus.rs\#L167}}.
Therefore, the Scaphandre instance on the guest is likely to read the same data multiple times, which leads to a very low accuracy of the attributed power consumption.
As both update frequencies are hardcoded and cannot be updated by the user, it was decided not to adjust the Scaphandre source code to report the results as regular users would see it.
However, the Scaphandre Prometheus Exporter only updates on demand when a request is made to the metrics endpoint.
Therefore, the Scaphandre instance on the guest can be forced to read fresh data by increasing its measurement interval.
Leveraging this behavior, the measurement interval for the Scaphandre instance on the VM was increased to six seconds to ensure that only fresh data was read.
Even with the increased measurement interval, the accuracy of the attribution results remains comparable to those with a three second measurement interval in Table~\ref{tab:container_power_depending_throughput_vm} and Fig.~\ref{fig:container_power_consumption_by_load_vm}.
These additional runs are not reported here, as they do not provide additional insight, but are included in the replication package.

A further analysis of the Scaphandre source code revealed a bug in the QEMU exporter on the host side, as the energy attribution data is not updated correctly in the VM files.
Instead of writing energy data as expected by the Scaphandre instance on the guest, the QEMU exporter writes power data into the VM files.
The power value describes an instantaneous value for a 1s interval but the QEMU exporter writes this value unmodified as an energy value every five seconds.
This leads to a substantial underestimation of the attributed power consumption in the VM environment, as the Scaphandre instance on the guest expects energy data and calculates power based on the difference between two energy values.
This bug was reported to the Scaphandre developers\footnote{\url{https://github.com/hubblo-org/scaphandre/issues/428}}.

\subsection{Process-level results}
\label{subsec:process-level-results}

Moving one level deeper, this section examines process-level power attribution using JoularJX, Kepler, OTJAE, PowerAPI, and Scaphandre.
The two research questions are approached in the same way as at the container level: the findings for RQ1 (granularity) are derived from the Container environment, and those for RQ2 (virtualization) from the comparison with the VM environment.
JoularJX and OTJAE do not directly publish a process-level power consumption value, but they are included here as a baseline for the transaction-level results in the following section.

For JoularJX, test setup 5 (see Figs.~\ref{fig:experiment_setup} and ~\ref{fig:vm-experiment-setup}) is used, with a stack-monitoring-sample-rate\footnote{\url{https://github.com/joular/joularjx/blob/3.0.1/config.properties\#L66}} of 10ms in order to achieve a good compromise between accuracy and overhead.
This was done as the highest stack-monitoring-sample-rate of 1ms caused a substantial overhead and as such would lead to incorrect results.
For the VM-level measurements, PowerJoular (as outlined in Section~\ref{subsec:virtual-machine-level-results}) is used to attribute the power consumption to the VM process and map the results as a file to the VM.
JoularJX uses this file as input for the power attribution to the transactions in the VM environment whereas RAPL is used directly in the Container environment.

The OTJAE measurements are collected using test setup 6 (see Figs.~\ref{fig:experiment_setup} and ~\ref{fig:vm-experiment-setup}).
As OTJAE is a model-based approach, it does not require any additional configuration for the VM-level measurements.

\begin{figure*}
    \centering
    \includegraphics[width=1.0\textwidth]{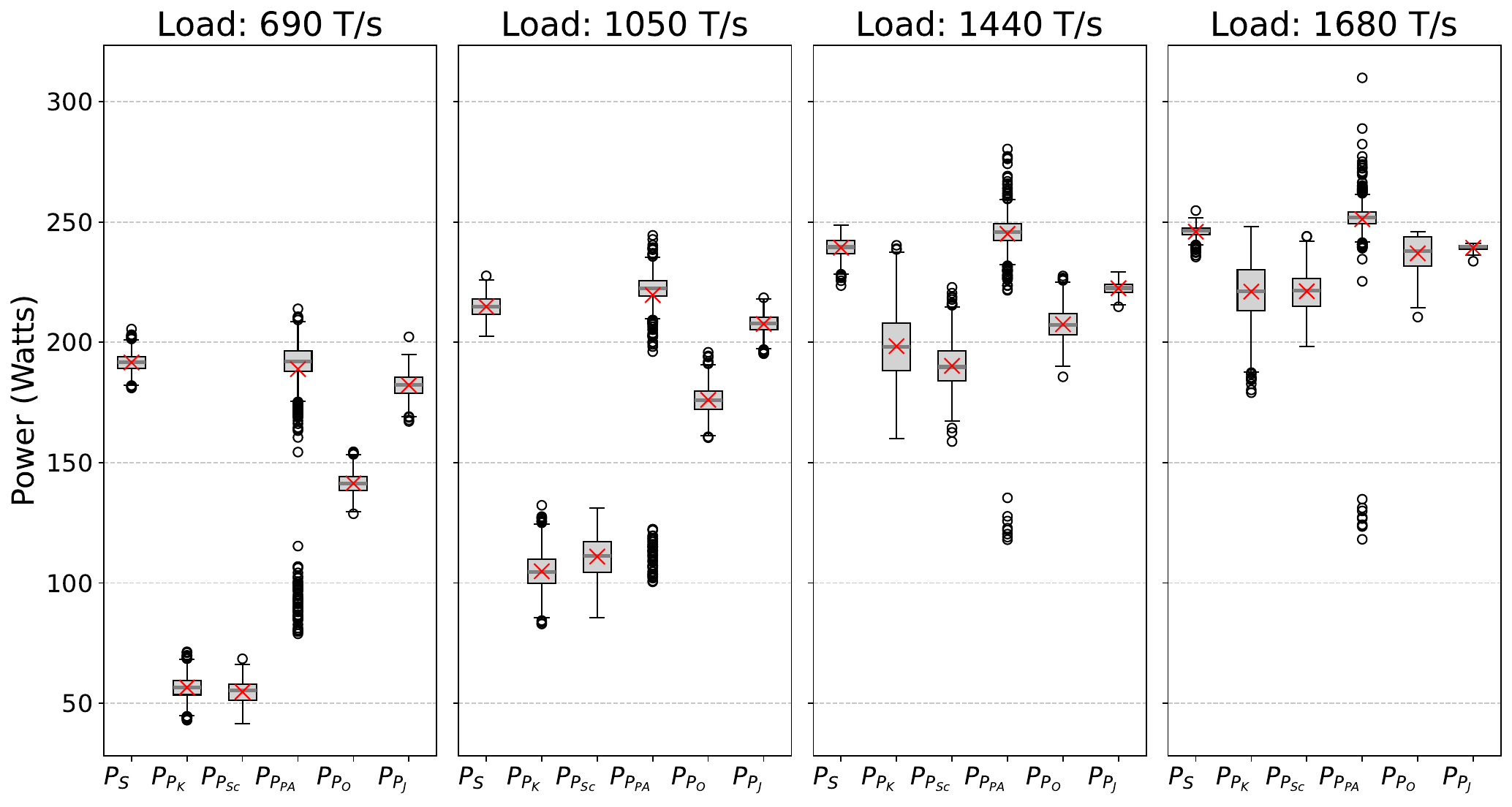}\hfill
    \caption{Process power consumption by load level (Environment: Container, Runtime setup: RS1). Each panel corresponds to one load level and compares the RAPL-measured system power P\textsubscript{S} with the process power attributed by Kepler (P\textsubscript{P\textsubscript{K}}), Scaphandre (P\textsubscript{P\textsubscript{Sc}}), PowerAPI (P\textsubscript{P\textsubscript{PA}}), OTJAE (P\textsubscript{P\textsubscript{O}}) and JoularJX (P\textsubscript{P\textsubscript{J}}); boxes summarize the per-second attributions across the three repetitions, with the red cross marking the mean}
    \label{fig:process_power_consumption_by_load}
\end{figure*}

\begin{figure*}
    \centering
    \includegraphics[width=1.0\textwidth]{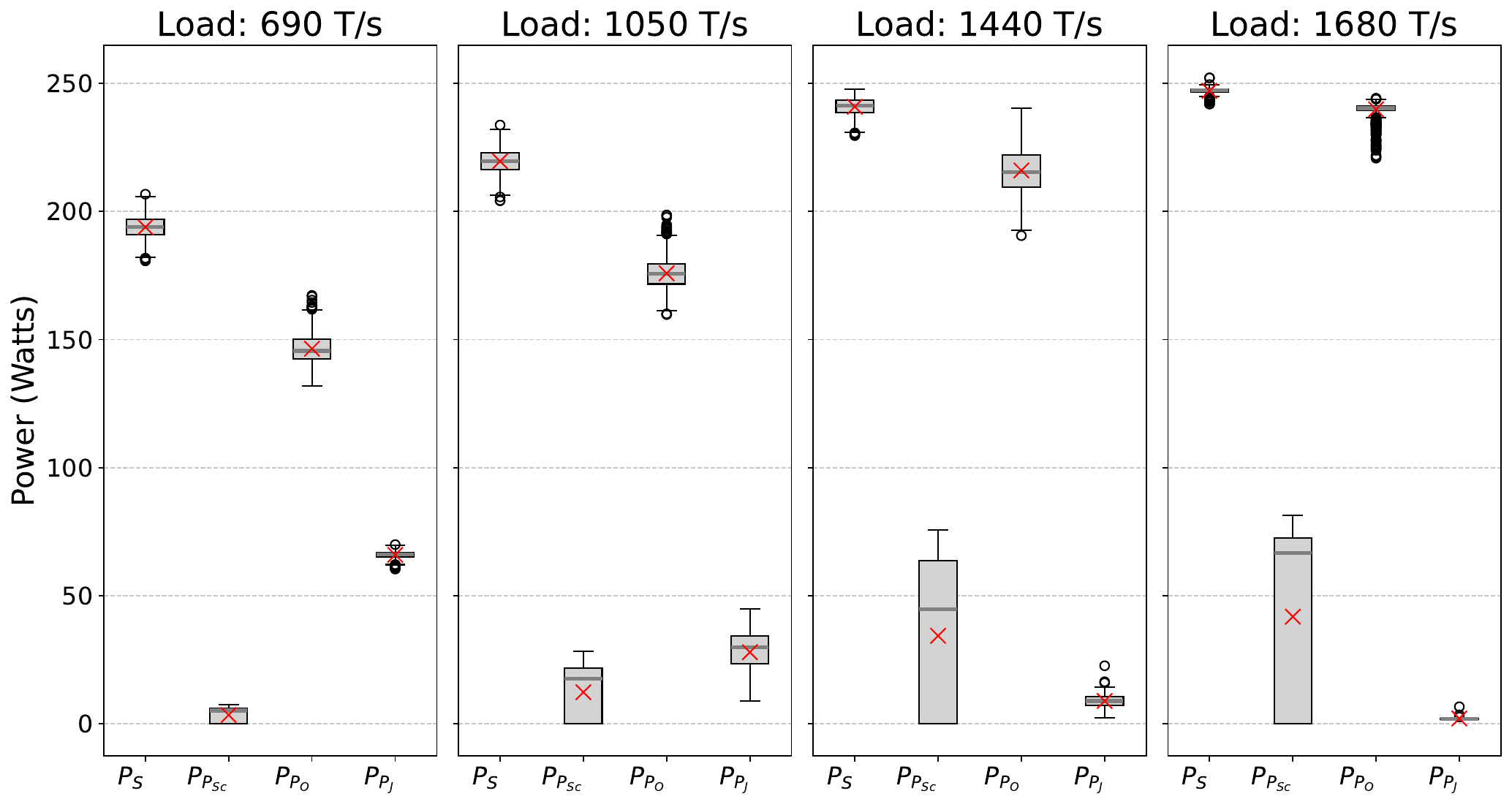}\hfill
    \caption{Process power consumption by load level (Environment: VM, Runtime setup: RS1). Layout as in Fig.~\ref{fig:process_power_consumption_by_load}, but for the VM environment, where only Scaphandre (P\textsubscript{P\textsubscript{Sc}}), OTJAE (P\textsubscript{P\textsubscript{O}}) and JoularJX (P\textsubscript{P\textsubscript{J}}) provide process-level attribution. OTJAE stays close to the RAPL-measured system power P\textsubscript{S}, whereas Scaphandre and JoularJX fall far below it}
    \label{fig:process_power_consumption_by_load_vm}
\end{figure*}

For JoularJX, the process power consumption is calculated using the sum of all reported method power consumption values (P\textsubscript{method}, see Equation \ref{eq:joularmethodpower}) for all methods that are executed by the process.
For OTJAE, the process power consumption (P\textsubscript{P}) is calculated using Equation \ref{eq:otelprocesspower}.
In order to employ this model, the resource (CPU, memory, storage) consumption of the Java process was measured using the proc filesystem during the measurements.
The results of this evaluation are presented in Tables~\ref{tab:process_power_depending_throughput_container} and \ref{tab:process_power_depending_throughput_vm} and Figs.~\ref{fig:process_power_consumption_by_load} and \ref{fig:process_power_consumption_by_load_vm}, which again contain the aggregated results of three test runs for each load level and environment.
In Fig.~\ref{fig:process_power_consumption_by_load} the process power values P\textsubscript{P\textsubscript{Tool}} contain an indication for the different tools used to collect them (Kepler (P\textsubscript{P\textsubscript{K}}), PowerAPI (P\textsubscript{P\textsubscript{PA}}), Scaphandre (P\textsubscript{P\textsubscript{Sc}}), OTJAE (P\textsubscript{P\textsubscript{O}}), JoularJX (P\textsubscript{P\textsubscript{J}})).

Interestingly, the process power attribution results for Kepler and Scaphandre seem to achieve a much lower accuracy compared to the models employed by PowerAPI, OTJAE and JoularJX at the process level.
Especially for lower CPU utilization rates (e.g., at a load of 690T/s) the Kepler and Scaphandre results deviate substantially, representing less than $\sim$30\% of the actual system power consumption.
Accuracy improves at higher utilization rates, but even here, the results are only comparable with those that OTJAE and JoularJX achieve at low or medium utilization levels.
The increase in accuracy when CPU utilization increases is clear for Kepler, as it only attributes active CPU power and disregards idle CPU power in process-level statistics.
However, even with the attribution relative to the overall power consumption in Scaphandre, only a fraction of the power consumption increase can be explained.
This gap to PowerAPI, OTJAE, and JoularJX stems from the same structural reason already discussed for the container level (see Section~\ref{subsec:container-level-results}): Kepler and Scaphandre both attribute at most CPU\textsubscript{UTIL\textsubscript{P}} $\times$ P\textsubscript{S} to a workload -- Scaphandre because its CPU time share is computed against a denominator that includes idle time (see Section~\ref{subsec:scaphandre}), and Kepler because it scales P\textsubscript{S} by the overall CPU utilization before attributing a workload's share of it (see Section~\ref{subsec:kepler}) -- whereas PowerAPI, OTJAE, and JoularJX normalize the process's CPU usage against the CPU time actually consumed on the system, so a dominant process's ratio approaches 1 and its attributed power approaches the full P\textsubscript{S}.

It is also noticeable that the process power values of Kepler, PowerAPI, and Scaphandre are identical to the reported container consumption values.
This is expected for Scaphandre, as it only reports process-level power data and only one process is present in the container.
Kepler and PowerAPI, however, are capable of reporting both container- and process-level power data, so it seems that the Java process dominates the container energy consumption.
Because these values are identical, the load-centered statistical result already reported for the container level (Section~\ref{subsec:container-level-results}) carries over unchanged: Kepler and Scaphandre each show a large and consistently negative relative error (one-sample Cohen's $d = -1.440$, $p = 0.0005$ and $d = -1.492$, $p = 0.0005$, respectively), while PowerAPI's moderate positive relative error is less consistent across the pooled repetitions ($d = 0.700$, $p = 0.0522$).

\begin{table*}[!htbp]
    \centering
    \caption{Mean process power consumption by load level (Environment: Container, Runtime setup: RS1); cells show mean$\pm$std across n=3 repetitions}
    \label{tab:process_power_depending_throughput_container}
    \resizebox{\textwidth}{!}{%
        \begin{tabular}{ |c|c|c|c|c|c|c|c|c|c|c|c| }
            \hline
            \multirow{2}{*}{Load (T/s)} & \multirow{2}{*}{P\textsubscript{S} (W)} & \multicolumn{2}{|c|}{Kepler} & \multicolumn{2}{|c|}{Scaphandre} & \multicolumn{2}{|c|}{PowerAPI} & \multicolumn{2}{|c|}{OTJAE} & \multicolumn{2}{|c|}{JoularJX} \\
            \hhline{|~|~|-|-|-|-|-|-|-|-|-|-|}
            &  & P\textsubscript{P} (W) &  $\Delta$ (\%) & P\textsubscript{P} (W) &  $\Delta$ (\%) & P\textsubscript{P} (W) &  $\Delta$ (\%) & P\textsubscript{P} (W) &  $\Delta$ (\%) & P\textsubscript{P} (W) &  $\Delta$ (\%) \\
            \hline
            690 & 191.63$\pm$0.73 & 56.56$\pm$0.18 & 29.51$\pm$0.02 & 54.72$\pm$4.15 & 28.55$\pm$2.14 & 188.85$\pm$2.44 & 98.55$\pm$0.90 & 141.40$\pm$2.90 & 73.79$\pm$1.77 & 182.23$\pm$3.56 & 95.09$\pm$1.80 \\
            \hhline{|-|-|-|-|-|-|-|-|-|-|-|-|}
            1050 & 214.86$\pm$2.76 & 104.63$\pm$3.18 & 48.71$\pm$1.97 & 110.95$\pm$8.01 & 51.64$\pm$3.69 & 219.63$\pm$2.62 & 102.24$\pm$2.39 & 176.07$\pm$1.25 & 81.95$\pm$0.73 & 207.63$\pm$1.59 & 96.65$\pm$1.83 \\
            \hhline{|-|-|-|-|-|-|-|-|-|-|-|-|}
            1440 & 239.32$\pm$2.53 & 198.37$\pm$8.08 & 82.91$\pm$4.12 & 190.21$\pm$5.52 & 79.49$\pm$2.84 & 245.10$\pm$2.07 & 102.42$\pm$1.13 & 207.50$\pm$0.44 & 86.71$\pm$1.09 & 222.48$\pm$0.80 & 92.97$\pm$1.25 \\
            \hhline{|-|-|-|-|-|-|-|-|-|-|-|-|}
            1680 & 245.97$\pm$1.11 & 221.12$\pm$0.89 & 89.90$\pm$0.43 & 221.21$\pm$0.81 & 89.94$\pm$0.73 & 251.15$\pm$1.42 & 102.11$\pm$0.95 & 236.97$\pm$4.41 & 96.35$\pm$2.20 & 239.27$\pm$0.25 & 97.28$\pm$0.47 \\
            \hline
        \end{tabular}
    }
\end{table*}
\begin{table*}[!htbp]
    \centering
    \caption{Mean process power consumption by load level (Environment: VM, Runtime setup: RS1); cells show mean$\pm$std across n=3 repetitions}
    \label{tab:process_power_depending_throughput_vm}
    \resizebox{\textwidth}{!}{%
        \begin{tabular}{ |c|c|c|c|c|c|c|c| }
            \hline
            \multirow{2}{*}{Load (T/s)} & \multirow{2}{*}{P\textsubscript{S} (W)} & \multicolumn{2}{|c|}{Scaphandre} & \multicolumn{2}{|c|}{OTJAE} & \multicolumn{2}{|c|}{JoularJX} \\
            \hhline{|~|~|-|-|-|-|-|-|}
            &  & P\textsubscript{P} (W) &  $\Delta$ (\%) & P\textsubscript{P} (W) &  $\Delta$ (\%) & P\textsubscript{P} (W) &  $\Delta$ (\%) \\
            \hline
            690 & 193.84$\pm$3.13 & 3.43$\pm$0.26 & 1.77$\pm$0.14 & 146.40$\pm$5.03 & 75.53$\pm$2.25 & 65.94$\pm$0.46 & 34.02$\pm$0.32 \\
            \hhline{|-|-|-|-|-|-|-|-|}
            1050 & 219.59$\pm$3.94 & 12.31$\pm$1.80 & 5.62$\pm$0.91 & 175.85$\pm$3.48 & 80.08$\pm$0.88 & 24.94$\pm$10.42 & 11.38$\pm$4.83 \\
            \hhline{|-|-|-|-|-|-|-|-|}
            1440 & 240.88$\pm$2.39 & 34.34$\pm$6.97 & 14.27$\pm$3.02 & 215.99$\pm$7.06 & 89.69$\pm$3.65 & 7.98$\pm$3.20 & 3.31$\pm$1.32 \\
            \hhline{|-|-|-|-|-|-|-|-|}
            1680 & 247.05$\pm$0.07 & 41.80$\pm$0.91 & 16.92$\pm$0.36 & 239.85$\pm$0.60 & 97.09$\pm$0.26 & 2.09$\pm$0.24 & 0.84$\pm$0.10 \\
            \hline
        \end{tabular}
    }
\end{table*}

PowerAPI demonstrated the highest accuracy at the process level, remaining within about 2.5\% of P\textsubscript{S} at every load level and showing no consistent directional relative error, as reported above.
JoularJX is close behind in absolute terms, remaining within about 3--7\% of P\textsubscript{S} across all four load levels -- much closer than Kepler, Scaphandre, or OTJAE.
The good attribution results for JoularJX in the Container environment can be explained by the fact that the process (CPU\textsubscript{UTIL\textsubscript{P}}) and system CPU utilization (CPU\textsubscript{UTIL}) values are nearly identical.
Therefore, the calculated power consumption of the process (see column P\textsubscript{P} for JoularJX) is also very close to the power consumption of the overall system (P\textsubscript{S}) when employing the model of JoularJX (Equation \ref{eq:joularjxprocesspower}).
However, this small gap is remarkably consistent across load levels and repetitions: pooling repetitions across all four load levels as load-centered relative errors (n=12) shows the largest one-sample Cohen's $d$ of all five tools evaluated at the process level ($d = -2.324$), larger in magnitude than Kepler's, Scaphandre's, or OTJAE's, even though all four reach the same Wilcoxon signed-rank test $p = 0.0005$, the smallest value attainable at this sample size.
This illustrates a general property of the standardized effect size $d$: JoularJX's average underestimation is smaller in absolute terms than Kepler's, Scaphandre's, or OTJAE's, but it is far more consistent across load levels and repetitions (low variance), so a small but highly reliable bias yields a larger standardized effect size than a bigger but noisier one.

The process power model of OTJAE (P\textsubscript{P}, see Equation \ref{eq:otelprocesspower}) is the only model that not only considers CPU but also other resources such as memory, storage, and network.
On the process level, however, only CPU, memory, and storage can be considered as per-process network data is not available.
Even though their contribution to the overall process power is low, considering these resources seems to increase the accuracy of the attribution results compared to a previous evaluation \citep{10.1145/3696630.3728709} that focused only on the CPU model employed by OTJAE.
However, it is again visible that OTJAE underestimates process power consumption at low and medium utilization rates, even though its accuracy seems higher than that of Kepler and Scaphandre.
This underestimation is consistent when pooling repetitions across all four load levels as load-centered relative errors (n=12): one-sample Cohen's $d = -1.783$, Wilcoxon signed-rank test $p = 0.0005$.

For the VM environment, the OTJAE model shows comparable accuracy in both environments (Container and VM), though the relative error remains consistently negative when pooling repetitions across all four load levels as load-centered relative errors (one-sample Cohen's $d = -1.613$, $p = 0.0005$).
Scaphandre and JoularJX both show a substantial decrease in accuracy in the VM environment.
This is confirmed by extremely large one-sample Cohen's $d$ values and consistently negative relative errors (Wilcoxon signed-rank test, repetitions pooled across all four load levels as load-centered relative errors, n=12 each): Scaphandre $d = -13.738$, $p = 0.0005$; JoularJX $d = -6.338$, $p = 0.0005$.
Scaphandre shows a similar behavior as in the container level results, with a very low accuracy of the attributed process power consumption.

The low accuracy in the VM environment for JoularJX is likely due to the fact that the attributed process power consumption is based on PowerJoular instead of RAPL.
PowerJoular updates the power attribution for the VM process every second\footnote{\url{https://github.com/joular/powerjoular/blob/1.1.1/src/powerjoular.adb\#L273}} whereas the RAPL counters are updated far more frequently~\citep{10.1145/3177754}.
Therefore, the issue seems to be similar to the one of Scaphandre on the VM environment, where the update frequency of the two Scaphandre instances on the host and guest operating systems is not aligned.
JoularJX collects stack traces every 10ms, but the power attribution for the VM process is only updated every second.
Another issue seems to be that PowerJoular cannot handle multi-socket environments properly\footnote{\url{https://github.com/joular/powerjoular/issues/81}}.
This is caused by the fact that PowerJoular only reads the RAPL counters of one socket and does not consider the other sockets.
PowerJoular assumes that the powercap path /sys/class/powercap/intel-rapl/intel-rapl:1/energy\_uj represents the Psys domain\footnote{\url{https://github.com/joular/powerjoular/blob/1.1.1/src/intel_rapl_sysfs.adb\#L24}} and ignores all others as it assumes that Psys includes the energy of all other system components.
This assumption might be correct on single socket desktop devices but not on multi-socket servers.
Therefore, even though the underlying model might be accurate these implementation issues lead to a substantial underestimation of the attributed process power consumption in the VM environment and thus also of the transaction-level results derived from it.
This implementation issue might also explain a pattern visible in Fig.~\ref{fig:transaction_power_consumption_by_load_vm}.
At lower load levels, the transaction power consumption appears higher whenever the VM happens to run on the socket that PowerJoular reads, since the RAPL counters then correctly correspond to the VM's actual socket.

For JoularJX it was also noticeable that it was the only tool that caused so much overhead in the VM environment that a few request errors were experienced in the highest load level (1680~T/s) on the VM environment.
This behavior was consistent across multiple reruns and was not observed in the container environment; it might contribute a further small reduction of the attributed power at the highest load level in the VM environment, in addition to the much larger underestimation caused by the PowerJoular issues described above.
As the overall error rate was below 1.3\% of all requests for the highest load level in the VM environment, it was decided to keep the results in the evaluation.

Investigating this issue also revealed that the frequency with which JoularJX reports power consumption data to the log file drops with increasing load.
JoularJX converts each sample's accumulated energy to power assuming a fixed 1-second sampling interval.
When its own sampling thread falls behind (e.g., under heavy load) and a sample is only flushed several seconds after the previous one, that assumption breaks: the reported value is really the energy accumulated over the whole gap, reported as if it were a 1-second power reading, producing an extreme spike.
To correct this, samples more than one second after the previous one are divided by the actual elapsed time (in seconds) to recover the true average power over that interval.

\subsection{Transaction-level results}
\label{subsec:transaction-level-results}

As the final step in this progression, this section turns to the transaction level, the finest granularity considered in this study.
Both research questions are revisited once more, with RQ1 (granularity) answered by the Container-environment results and RQ2 (virtualization) by how far those results change when the same measurements are repeated in the VM environment.
To do this, the data that JoularJX and OTJAE measure for each transaction of the system (GET, POST, DELETE) for the test application is used.
To account for variability in the measurements, each of the following measurement runs has been executed three times similar to the system-level measurements.

JoularJX provides both the total energy consumption in joules for each method after each test run, which is calculated based on the sum of all P\textsubscript{method} calculations in Equation \ref{eq:joularmethodpower} during the test duration of 720s ($\sum_{t=0}^{720} P_{method_{t}}$), and the underlying per-second P\textsubscript{method} power values themselves.
As the transactions only use a single thread during execution, the top-level method energy consumption is equivalent to the transaction energy consumption.
Tables~\ref{tab:power_consumption_transaction_container} and \ref{tab:power_consumption_transaction_vm} show the mean power consumption per transaction for each load level (P\textsubscript{T}), calculated as the mean over the per-second power values JoularJX reports for each transaction type in the steady-state (600s).

\begin{figure*}[ht]
    \centering
    \includegraphics[width=1.0\textwidth]{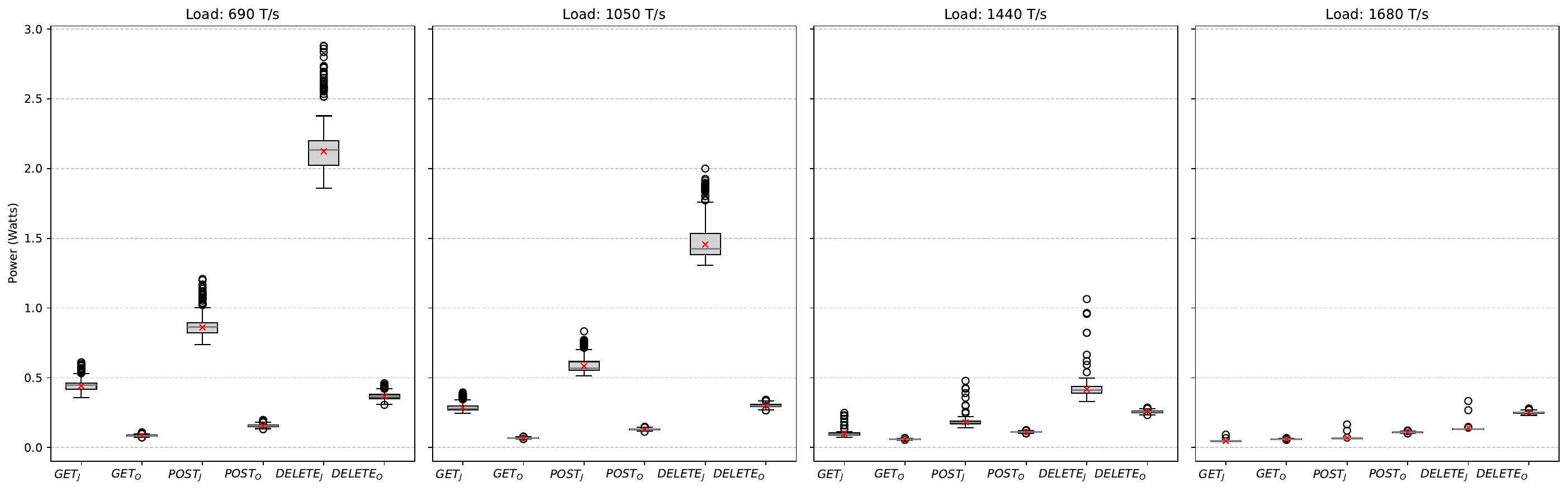}\hfill
    \caption{Individual transaction power consumption by load level (Environment: Container, Runtime setup: RS1). Each panel corresponds to one load level and shows, for the GET, POST and DELETE transactions, the power attributed to a single invocation by JoularJX (subscript J) and OTJAE (subscript O); boxes summarize the individual invocations across the three repetitions, with the red cross marking the mean. The OTJAE values remain nearly constant across load levels, whereas the JoularJX distributions are considerably wider at low load and converge towards the OTJAE values as load increases. As no ground truth exists at the transaction level, this convergence is the main indication that the converged value reflects the actual power of a single invocation}
    \label{fig:transaction_power_consumption_by_load}
\end{figure*}

\begin{figure*}[ht]
    \centering
    \includegraphics[width=1.0\textwidth]{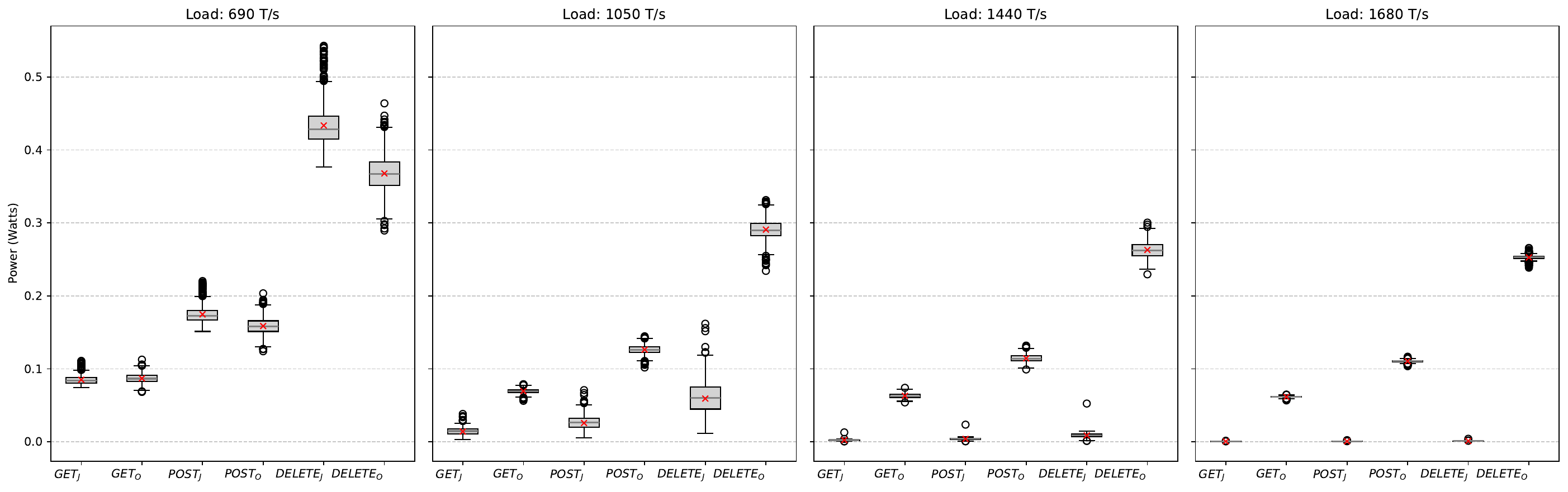}\hfill
    \caption{Individual transaction power consumption by load level (Environment: VM, Runtime setup: RS1). Layout as in Fig.~\ref{fig:transaction_power_consumption_by_load}, but for the VM environment. The JoularJX values (subscript J) collapse towards zero as load increases, reflecting the PowerJoular limitations discussed in Section~\ref{subsec:process-level-results}, whereas the OTJAE values (subscript O) remain comparable to those of the Container environment}
    \label{fig:transaction_power_consumption_by_load_vm}
\end{figure*}

For OTJAE, test setup 6 (see Fig.~\ref{fig:experiment_setup} and ~\ref{fig:vm-experiment-setup}) is used, storing only the spans\footnote{\url{https://opentelemetry.io/docs/concepts/signals/traces/\#spans}} captured by the OpenTelemetry agent locally in the logs.
Using the sum of CPU time per transaction ($\sum_{t=0}^{N} d_{CPU_{t \cdot \Delta t}}$) for each second ($\Delta t$) during the steady-state (600s), the CPU utilization per transaction is calculated as shown in Equation \ref{eq:oteltransactionutilization}.
With this value, the overall process power consumption (P\textsubscript{CPU\textsubscript{P}}) for the same second can be allocated to each individual transaction using Equation \ref{eq:oteltransactioncpupower}.
Similarly, the sum of memory ($\sum_{t=0}^{N} d_{MEM_{t \cdot \Delta t}}$), storage ($\sum_{t=0}^{N} d_{STO_{t \cdot \Delta t}}$), and network ($\sum_{t=0}^{N} d_{NET_{t \cdot \Delta t}}$) demands measured using OTJAE is used to calculate their power consumption as shown in Eqs.~\ref{eq:oteltransactionpowermemory}, \ref{eq:oteltransactionpowernetwork}, and  \ref{eq:oteltransactionpowerstorage}.
The results are presented in Figs.~\ref{fig:transaction_power_consumption_by_load} and \ref{fig:transaction_power_consumption_by_load_vm} and Tables~\ref{tab:power_consumption_transaction_container} and \ref{tab:power_consumption_transaction_vm} for the transaction power calculation models of both tools.
Note that the load labels in Tables~\ref{tab:power_consumption_transaction_container} and \ref{tab:power_consumption_transaction_vm} denote the rate for a single transaction type (GET, POST, or DELETE individually), since the table breaks results down by transaction type; this differs from the combined-throughput convention used by the other tables in this section (Tables~\ref{tab:power_depending_on_utilization}, \ref{tab:container_power_depending_throughput_container}, \ref{tab:container_power_depending_throughput_vm}, \ref{tab:process_power_depending_throughput_container}, and \ref{tab:process_power_depending_throughput_vm}), where the reported load level is the sum across all three transaction types, i.e., three times higher than the per-transaction-type rate shown here.

\begin{table*}[!htbp]
    \begin{center}
        \caption{Mean transaction power consumption per second by load level (Environment: Container, Runtime setup: RS1); cells show mean$\pm$std across n=3 repetitions}
        \label{tab:power_consumption_transaction_container}
        \resizebox{\textwidth}{!}{%
        \begin{tabular}{ |c|c|c|c|c|c| }
            \hline
            \multirow{2}{*}{Load (T/s)} & \multirow{2}{*}{Transaction} & \multicolumn{2}{|c|}{OTJAE} & \multicolumn{2}{|c|}{JoularJX} \\
            \hhline{|~|~|-|-|-|-|}
            &  & P\textsubscript{T} (W) & P\textsubscript{$\Delta$} (W) & P\textsubscript{T} (W) & P\textsubscript{$\Delta$} (W) \\
            \hline
            \multirow{3}{*}{230} & GET & 19.47$\pm$0.37 & \multirow{3}{*}{-1.81$\pm$0.04} & 23.34$\pm$0.63 & \multirow{3}{*}{-0.47$\pm$0.03} \\
            \hhline{|~|-|-|~|-|~|}
             & POST & 35.96$\pm$0.82 &  & 45.64$\pm$0.98 &  \\
            \hhline{|~|-|-|~|-|~|}
             & DELETE & 84.16$\pm$1.84 &  & 112.78$\pm$2.10 &  \\
            \hhline{|-|-|-|-|-|-|}
            \multirow{3}{*}{350} & GET & 23.84$\pm$0.34 & \multirow{3}{*}{-2.01$\pm$0.06} & 25.23$\pm$0.46 & \multirow{3}{*}{-0.44$\pm$0.02} \\
            \hhline{|~|-|-|~|-|~|}
             & POST & 45.20$\pm$0.34 &  & 51.98$\pm$0.56 &  \\
            \hhline{|~|-|-|~|-|~|}
             & DELETE & 105.02$\pm$0.75 &  & 129.98$\pm$0.94 &  \\
            \hhline{|-|-|-|-|-|-|}
            \multirow{3}{*}{480} & GET & 28.66$\pm$0.06 & \multirow{3}{*}{-2.64$\pm$0.13} & 30.81$\pm$0.14 & \multirow{3}{*}{-0.43$\pm$0.03} \\
            \hhline{|~|-|-|~|-|~|}
             & POST & 53.31$\pm$0.20 &  & 57.70$\pm$0.17 &  \\
            \hhline{|~|-|-|~|-|~|}
             & DELETE & 122.90$\pm$0.29 &  & 133.54$\pm$0.53 &  \\
            \hhline{|-|-|-|-|-|-|}
            \multirow{3}{*}{560} & GET & 33.47$\pm$0.61 & \multirow{3}{*}{-3.07$\pm$0.14} & 43.63$\pm$0.50 & \multirow{3}{*}{-0.32$\pm$0.11} \\
            \hhline{|~|-|-|~|-|~|}
             & POST & 60.69$\pm$1.06 &  & 64.32$\pm$0.63 &  \\
            \hhline{|~|-|-|~|-|~|}
             & DELETE & 139.75$\pm$2.66 &  & 131.00$\pm$0.68 &  \\
            \hline
        \end{tabular}
        }
    \end{center}
\end{table*}
\begin{table*}[!htbp]
    \begin{center}
        \caption{Mean transaction power consumption per second by load level (Environment: VM, Runtime setup: RS1); cells show mean$\pm$std across n=3 repetitions}
        \label{tab:power_consumption_transaction_vm}
        \resizebox{\textwidth}{!}{%
        \begin{tabular}{ |c|c|c|c|c|c| }
            \hline
            \multirow{2}{*}{Load (T/s)} & \multirow{2}{*}{Transaction} & \multicolumn{2}{|c|}{OTJAE} & \multicolumn{2}{|c|}{JoularJX} \\
            \hhline{|~|~|-|-|-|-|}
            &  & P\textsubscript{T} (W) & P\textsubscript{$\Delta$} (W) & P\textsubscript{T} (W) & P\textsubscript{$\Delta$} (W) \\
            \hline
            \multirow{3}{*}{230} & GET & 19.99$\pm$0.91 & \multirow{3}{*}{-5.38$\pm$0.71} & 8.04$\pm$0.06 & \multirow{3}{*}{-0.18$\pm$0.01} \\
            \hhline{|~|-|-|~|-|~|}
             & POST & 36.47$\pm$1.60 &  & 16.56$\pm$0.08 &  \\
            \hhline{|~|-|-|~|-|~|}
             & DELETE & 84.56$\pm$3.09 &  & 41.16$\pm$0.37 &  \\
            \hhline{|-|-|-|-|-|-|}
            \multirow{3}{*}{350} & GET & 24.27$\pm$0.49 & \multirow{3}{*}{-5.73$\pm$0.46} & 3.47$\pm$1.41 & \multirow{3}{*}{-0.07$\pm$0.04} \\
            \hhline{|~|-|-|~|-|~|}
             & POST & 44.14$\pm$1.05 &  & 6.46$\pm$2.70 &  \\
            \hhline{|~|-|-|~|-|~|}
             & DELETE & 101.71$\pm$2.38 &  & 14.94$\pm$6.28 &  \\
            \hhline{|-|-|-|-|-|-|}
            \multirow{3}{*}{480} & GET & 30.19$\pm$1.22 & \multirow{3}{*}{-4.90$\pm$0.64} & 1.24$\pm$0.41 & \multirow{3}{*}{-0.02$\pm$0.01} \\
            \hhline{|~|-|-|~|-|~|}
             & POST & 54.83$\pm$2.04 &  & 2.09$\pm$0.82 &  \\
            \hhline{|~|-|-|~|-|~|}
             & DELETE & 126.07$\pm$4.45 &  & 4.64$\pm$1.97 &  \\
            \hhline{|-|-|-|-|-|-|}
            \multirow{3}{*}{560} & GET & 34.34$\pm$0.32 & \multirow{3}{*}{-3.31$\pm$0.19} & 0.45$\pm$0.04 & \multirow{3}{*}{-0.00$\pm$0.00} \\
            \hhline{|~|-|-|~|-|~|}
             & POST & 61.56$\pm$0.34 &  & 0.59$\pm$0.06 &  \\
            \hhline{|~|-|-|~|-|~|}
             & DELETE & 140.65$\pm$0.41 &  & 1.04$\pm$0.14 &  \\
            \hline
        \end{tabular}
        }
    \end{center}
\end{table*}

What is immediately noticeable is that both tools and their underlying models attribute the overall power consumption to the individual transactions in a relatively similar way in the Container environment.
However, OTJAE seems to consistently underestimate the power consumption of the transactions in all load levels whereas the values get closer when the load increases.
This is explainable by the fact that OTJAE also underestimates the process power consumption in low and medium load levels as shown in the previous section.
One notable outlier between both tools is the attributed power consumption of the DELETE transaction in the highest load level (560T/s).
Here, the attributed power consumption is even slightly higher for OTJAE compared to JoularJX.
The reason seems to be that JoularJX attributes more CPU time to other transactions as their energy consumption increased substantially compared to the lower load levels.

In the VM environment, the attributed power consumption of the transactions is substantially lower for JoularJX for reasons already outlined in the process-level results.

Tables~\ref{tab:power_consumption_transaction_container} and \ref{tab:power_consumption_transaction_vm} also include a column P\textsubscript{$\Delta$}, which denotes the delta between the process (P\textsubscript{P}) and transaction (P\textsubscript{T}) power attributions which is calculated as shown in Eq.~\ref{eq:processtransactiondelta}.
It is noticeable that the sum of the transaction-level attributions for JoularJX and OTJAE results in lower estimations compared to the process level results for all environments and load levels.
For JoularJX, this difference is consistently small and decreases further as the load increases, from -0.47W at 230T/s to -0.32W at 560T/s in the Container environment, and from -0.18W to close to 0W in the VM environment.
This small but consistently negative gap is statistically significant in both environments when pooling repetitions across all four load levels as session-paired observations (n=12 in both environments): Cohen's $d_z = -5.252$, exact Wilcoxon signed-rank test $p = 0.0005$ (Container); Cohen's $d_z = -0.925$, $p = 0.0005$ (VM).
Given that JoularJX attributes both the process and the transaction power relative to the CPU utilization of the process, thread, and transaction respectively, it is not surprising that the sum of the transaction power draw is a bit lower than the process power consumption, with the remaining difference attributable to background activities such as garbage collection.
However, since the process-level power attribution of JoularJX in the VM environment was already shown to be unreliable due to the PowerJoular implementation issues discussed in Section~\ref{subsec:process-level-results}, the small VM-level delta should not be read as an indication of accuracy: as the transaction-level results for JoularJX in the VM environment are derived from that same unreliable process power, they are similarly not usable there.

For OTJAE, the difference is considerably larger and, in contrast to JoularJX, grows rather than shrinks with increasing load, from -1.81W at 230T/s to -3.07W at 560T/s in the Container environment, and from -5.38W at 230T/s to a peak of -5.73W at 350T/s, before falling back to -3.31W at 560T/s in the VM environment.
This gap is statistically significant in both environments (n=12 session-paired observations each): Cohen's $d_z = -4.488$, $p = 0.0005$ (Container); Cohen's $d_z = -4.508$, $p = 0.0005$ (VM).
In the VM environment this effect size is far larger than JoularJX's ($d_z = -0.925$), matching the much larger absolute gap, whereas in the Container environment JoularJX reaches a slightly larger effect size ($d_z = -5.252$) despite its far smaller absolute gap, another instance of the property discussed in Section~\ref{subsec:process-level-results}, where a small but highly consistent deviation yields a larger standardized effect size than a bigger but more variable one.
This is related to the way OTJAE works, as the OpenTelemetry agent collects data for each transaction.
As the load increases, the overhead of the data collection and processing increases, which is not attributed to the transactions themselves but to the process as a whole.

\begin{equation}
    P_{\Delta}=\sum P_{T} - P_{P}
    \label{eq:processtransactiondelta}
\end{equation}

In order to further analyze the differences in transaction power consumption between both tools, the power draw of individual transaction invocations over time was also calculated.
Figs.~\ref{fig:transaction_power_consumption_by_load} and \ref{fig:transaction_power_consumption_by_load_vm} show the distribution of the individual transaction power consumption for both tools at the different load levels.

The boxplots in Fig.~\ref{fig:transaction_power_consumption_by_load} show that the calculation of the power demand for individual transaction invocations is relatively constant for OTJAE (see GET\textsubscript{O}, POST\textsubscript{O}, DELETE\textsubscript{O}) across all load levels as expected.
For JoularJX, the individual transaction power consumption seems to be more variable, especially in the lower load levels (see GET\textsubscript{J}, POST\textsubscript{J}, DELETE\textsubscript{J}).
This is likely due to the fact that the stack sampling approach of JoularJX can lead to more fluctuations in the measured power consumption.
However, as the load increases, the individual transaction power consumption seems to stabilize and align more closely with the results of OTJAE.
This is also visible in the mean values presented in Table~\ref{tab:power_consumption_transaction_container}, where the difference between both tools decreases with increasing load levels.
As there is no ground truth for the transaction power consumption, it is difficult to assess which tool provides more accurate results on this level but as both converge on comparable values at high load levels in the container environment, it is likely that this value represents the actual power consumption of a single transaction invocation.

\subsection{Impact of load distribution on accuracy}
\label{subsec:load-distribution-evaluation}

\begin{figure*}[ht]
    \centering
    \includegraphics[width=1.0\textwidth]{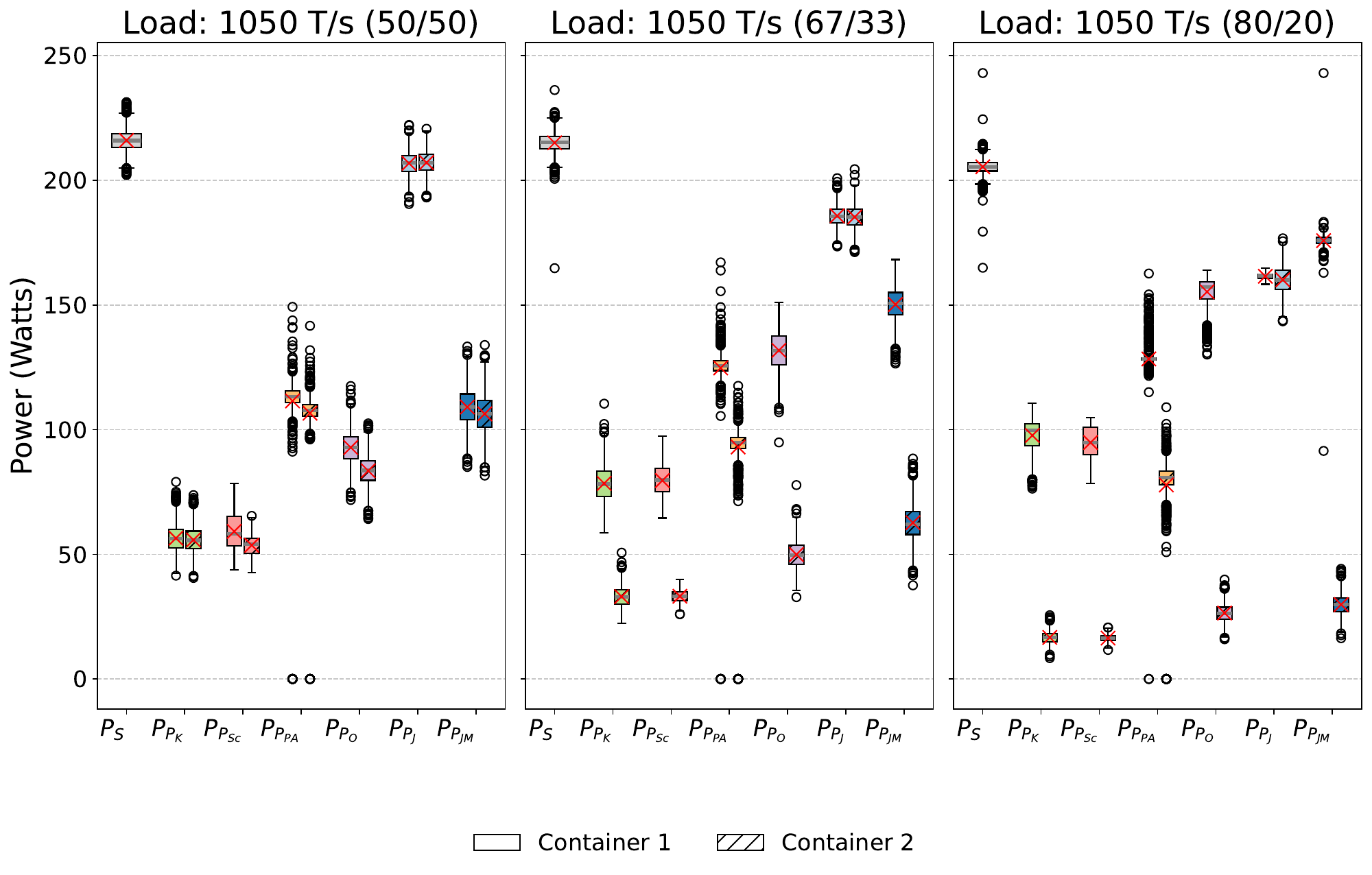}\hfill
    \caption{Power attribution of processes by load distribution (Environment: Container, Runtime setup: RS2). Each panel corresponds to one load distribution (50/50, 67/33 and 80/20) of the same total load of 1050~T/s across the two co-located containers. For each tool, the unhatched box shows container 1 and the hatched box container 2, alongside the RAPL-measured system power P\textsubscript{S}; P\textsubscript{P\textsubscript{JM}} denotes the JoularJX attribution model recomputed with procfs-based CPU utilization. Kepler, Scaphandre and OTJAE follow the enforced imbalance, PowerAPI (P\textsubscript{P\textsubscript{PA}}) compresses it towards an equal split, and JoularJX (P\textsubscript{P\textsubscript{J}}) attributes an almost equal share to both containers irrespective of the split}
    \label{fig:process_power_consumption_distributed_by_load_rs2}
\end{figure*}

This section addresses RQ3 by evaluating whether the tools correctly distribute energy across two co-located, resource-contending application instances under RS2 and RS3, rather than only how much of the total power they capture for a single instance.
To evaluate the impact of load distribution and resource allocation on attribution accuracy, additional experiments were conducted in RS2 and RS3 with two co-located application containers.
Rather than varying the total system load, a single fixed total load of 1050~T/s is distributed across the two containers using three distinct proportions (see Fig.~\ref{fig:runtime_setups}), so that the degree of load imbalance between the containers can be assessed independently of the overall system utilization.
This isolates the effect of skewed resource contention on attribution accuracy from the effect of increasing total load, which would otherwise be conflated if both were varied together, and allows an assessment of whether the attribution models correctly attribute power consumption to each container under increasing resource contention.

\begin{figure*}[ht]
    \centering
    \includegraphics[width=1.0\textwidth]{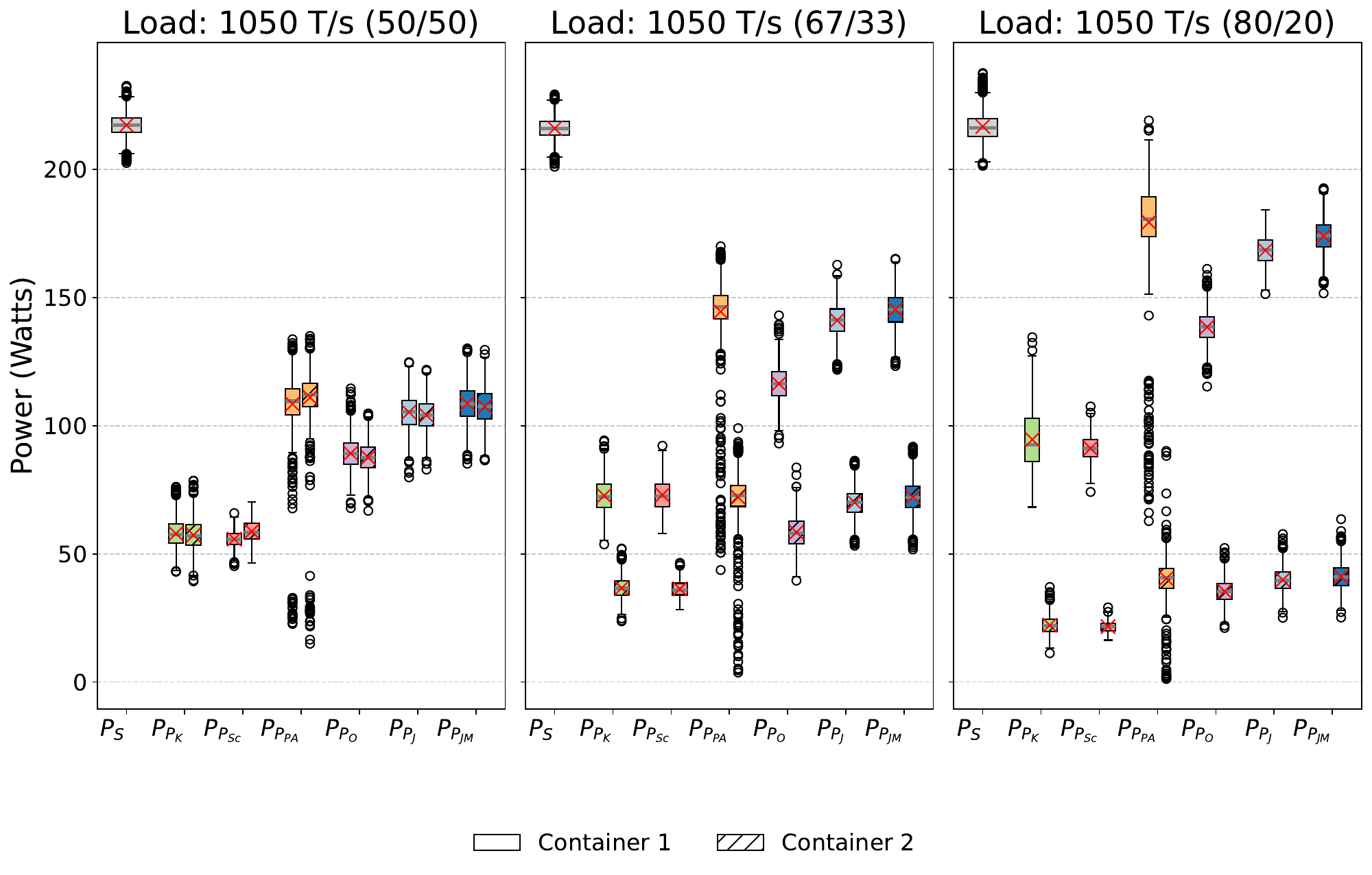}\hfill
    \caption{Power attribution of processes by load distribution (Environment: Container, Runtime setup: RS3). Layout as in Fig.~\ref{fig:process_power_consumption_distributed_by_load_rs2}, but for the shared-resource setup RS3, in which the two containers are not pinned to separate CPU sockets. Here all tools, including JoularJX (P\textsubscript{P\textsubscript{J}}), track the enforced load imbalance}
    \label{fig:process_power_consumption_distributed_by_load_rs3}
\end{figure*}

The three proportions are applied as follows: a 50/50 split distributes the load equally between the two containers, denoted C1 and C2, resulting in approximately 25\% CPU utilization on each, and serves as the symmetric baseline.
A 67/33 split assigns 67\% of the load to C1 and 33\% to C2, introducing a moderate load imbalance between the two containers, while an 80/20 split assigns 80\% to C1, introducing a stronger imbalance.
A more extreme split (e.g., 90/10) was deliberately avoided to keep the more heavily loaded container within RS2's per-socket capacity (each container is pinned to a single 20-core CPU socket in RS2); higher total loads combined with an uneven split were found to saturate the heavier container and produce a large number of JMeter request failures, independent of the attribution tool used, which would confound the accuracy comparison below.
Together, the three proportions form a gradient of increasing load imbalance at a constant total system load, allowing an assessment of whether attribution accuracy degrades progressively as load becomes more skewed between co-located containers.
The results are shown in Figs.~\ref{fig:process_power_consumption_distributed_by_load_rs2} and~\ref{fig:process_power_consumption_distributed_by_load_rs3} for RS2 and RS3 respectively.

In RS3, all tools track the enforced split closely (see Fig.~\ref{fig:process_power_consumption_distributed_by_load_rs3}).
In RS2 (see Fig.~\ref{fig:process_power_consumption_distributed_by_load_rs2}), Kepler, Scaphandre, and OTJAE still broadly follow the imbalance, whereas PowerAPI compresses the split toward 50/50 and JoularJX collapses it almost entirely to 50/50.
Apart from PowerAPI and its SmartWatts formula, which tend to estimate the power draw of the two containers in the uneven load scenario (67/33 split) as closer together than the other tools suggest, JoularJX (P\textsubscript{P\textsubscript{J}}) shows a considerably more pronounced version of the same problem in RS2: at both the moderate (67/33) and the strong (80/20) split, it attributes an almost equal power share to the two containers, essentially failing to reflect the load imbalance that was actually enforced between them.
This pattern is statistically confirmed by comparing each tool's measured C1 power share against the corresponding target split, pooled across all three distribution variants and repetitions in RS2 (n=9 deviations from the target split).
JoularJX shows a large, statistically significant deviation (one-sample Cohen's $d = -1.207$, exact Wilcoxon signed-rank test $p = 0.0039$): it tracks the 50/50 split almost exactly but its measured split stays close to 50/50 even at 67/33 and 80/20, a deviation of up to -29.78 percentage points at the 80/20 target.
PowerAPI shows the same compression-toward-50/50 pattern at the imbalanced splits (up to -17.74 percentage points at 80/20), but because it is accurate at 50/50, pooling the accurate and the biased conditions together leaves the aggregate test just short of conventional significance ($d = -1.069$, $p = 0.0547$); the effect at the two imbalanced splits alone is nonetheless clearly the same phenomenon as JoularJX's.
Kepler, Scaphandre, and OTJAE instead show a smaller positive bias toward the more heavily loaded container in RS2: their measured C1 share remains close to the target overall, but tends to overshoot it by a few percentage points in the imbalanced cases, with maximum deviations of about 5.5 percentage points (one-sample Cohen's $d$ between 1.315 and 2.456, $p \leq 0.0078$ for all three).

To determine whether this misattribution originates from JoularJX's underlying energy measurement or from how it distributes that energy between the two co-located processes, its attribution model (Eq.~\ref{eq:joularjxprocesspower}) was reapplied to the same RS2 runs, substituting the process and system CPU utilization values (CPU\textsubscript{UTIL\textsubscript{P}}, CPU\textsubscript{UTIL}) that JoularJX derives internally from Java's \texttt{OperatingSystemMXBean} with the process CPU utilization measured independently via the proc filesystem, i.e., the same procfs-based measurement already used for the OTJAE model.
The system power consumption (P\textsubscript{S}) used in Eq.~\ref{eq:joularjxprocesspower} is left unchanged in both cases, so this variant, denoted P\textsubscript{P\textsubscript{JM}} in Figs.~\ref{fig:process_power_consumption_distributed_by_load_rs2} and~\ref{fig:process_power_consumption_distributed_by_load_rs3}, differs from JoularJX's own P\textsubscript{P\textsubscript{J}} only in the source of CPU\textsubscript{UTIL\textsubscript{P}} and CPU\textsubscript{UTIL}.
In RS2, unlike P\textsubscript{P\textsubscript{J}}, P\textsubscript{P\textsubscript{JM}} closely tracks the enforced load imbalance at both the 67/33 and 80/20 splits and aligns with the proportions reported by the other tools.
This is confirmed statistically: P\textsubscript{P\textsubscript{JM}}'s measured C1 split shows the same kind of modest, statistically significant overshoot toward the more heavily loaded container as Kepler, Scaphandre, and OTJAE (one-sample Cohen's $d = 1.361$, exact Wilcoxon signed-rank test $p = 0.0078$, n=9 deviations from the target split), rather than JoularJX's own severe collapse toward 50/50 -- its largest deviation is +5.49 percentage points at the 80/20 split, essentially the same magnitude as the other procfs-based tools.
Since P\textsubscript{P\textsubscript{J}} and P\textsubscript{P\textsubscript{JM}} apply an identical model to an identical energy measurement and differ only in the CPU utilization input, this isolates the cause of JoularJX's misattribution in RS2 to its CPU utilization measurement rather than to its underlying energy measurement.

Notably, this misattribution is specific to RS2 and does not occur in RS3 (see Fig.~\ref{fig:process_power_consumption_distributed_by_load_rs3}): there, JoularJX's own P\textsubscript{P\textsubscript{J}} already closely tracks the enforced 67/33 and 80/20 imbalance and is virtually indistinguishable from P\textsubscript{P\textsubscript{JM}}.
This is confirmed statistically: pooling the same way as for RS2 (n=9 per tool), none of the five tools -- nor the P\textsubscript{P\textsubscript{JM}} variant, tested the same way ($d = 0.264$, $p = 0.4961$) -- shows a significant deviation between its measured C1 split and the target split in RS3 (Wilcoxon signed-rank $p \geq 0.496$ for all), consistent with the load imbalance being tracked correctly across the board once RS2's CPU pinning is removed.
This points to RS2's CPU pinning, rather than a general limitation of JoularJX, as the source of the problem: as noted above, RS2 assigns each container to a disjoint, fixed set of CPU cores tied to a single socket (\texttt{docker update --cpuset-cpus}) independent of the intended load distribution, whereas RS3 applies no such pinning and lets the two containers compete for the full shared core pool, with the OS scheduler apportioning CPU time according to actual demand.
JoularJX derives CPU\textsubscript{UTIL} and CPU\textsubscript{UTIL\textsubscript{P}} from Java's JMX-based, host-wide CPU-load metrics, which are not aware of a process's cpuset restriction.
Under RS2's fixed core pinning, both JVMs are free to keep their own dedicated cores similarly occupied irrespective of how much traffic each actually receives, so JoularJX perceives both containers as consuming a similar share of CPU capacity regardless of the enforced load split.
Under RS3's unrestricted, demand-driven CPU sharing, by contrast, the same JMX-based metrics do correctly track each container's relative CPU consumption, which is why JoularJX's own attribution already matches P\textsubscript{P\textsubscript{JM}} there.

However, in RS3, PowerAPI/SmartWatts exhibits higher variance than it does in RS2, and higher variance than most other tools show in RS3.
The overhead of the different tools is therefore examined in the following section to assess its potential impact on attribution accuracy.

\subsection{Overhead evaluation}
\label{subsec:overhead-evaluation}

\begin{figure}[ht]
    \centering
    \includegraphics[width=0.92\textwidth]{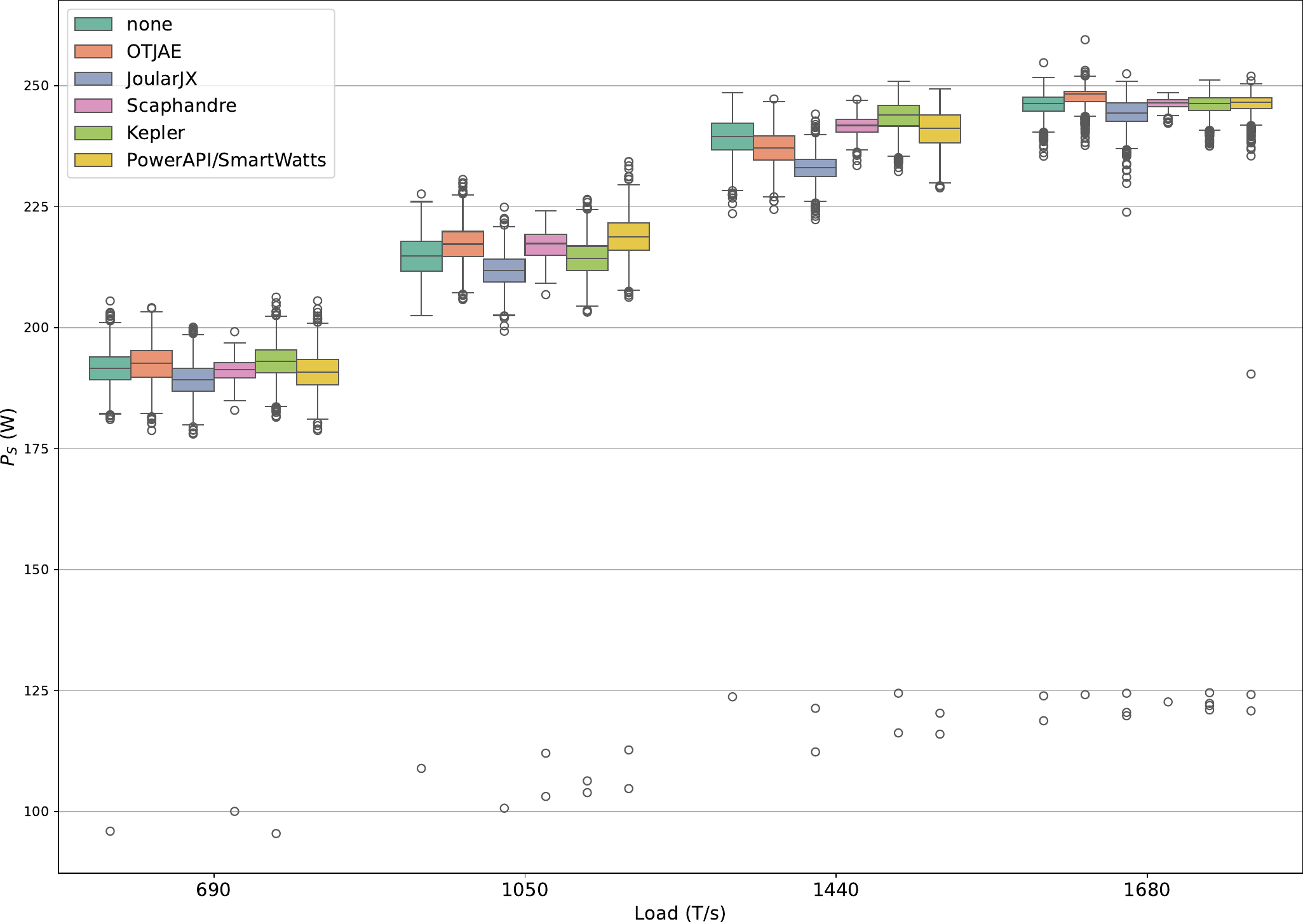}\hfill
    \caption{Power consumption distribution of measurement runs on different test setups (Environment: Container, Runtime setup: RS1). Boxplots of the RAPL-measured system power P\textsubscript{S} recorded while each test setup was running, grouped by load level along the horizontal axis and coloured by test setup: no attribution tool ("none"), OTJAE, JoularJX, Scaphandre, Kepler and PowerAPI/SmartWatts. The JoularJX boxes lie below the uninstrumented baseline at every load level, whereas the other tools stay close to it}
    \label{fig:power_distribution_of_experiment_runs}
\end{figure}

This section examines whether the tools' own instrumentation overhead could be a confounding factor for the RQ1--RQ3 findings above.
The overall system utilization (CPU\textsubscript{UTIL}) and power consumption (P\textsubscript{S}) were also measured while executing the measurements on the different test setups shown in Fig.~\ref{fig:experiment_setup}.
The results for each run are shown in Table \ref{tab:overhead_evaluation} and Fig.~\ref{fig:power_distribution_of_experiment_runs}.
The CPU utilization for each test setup (TS) is denoted by the corresponding measurement tool (CPU\textsubscript{none} for TS1, CPU\textsubscript{Sc} for TS2, CPU\textsubscript{K} for TS3, CPU\textsubscript{PA} for TS4, CPU\textsubscript{J} for TS5, and CPU\textsubscript{O} for TS6).

The impact on the overall system CPU utilization is visible but not uniformly positive across tools and load levels: since CPU utilization itself scales strongly with load, each repetition's deviation from CPU\textsubscript{none}'s own mean at the same load level is computed first, and only these load-centered deviations (n=15 per tool) are pooled across load levels.
This shows a consistent net overhead only for JoularJX (one-sample Cohen's $d = 1.216$, Wilcoxon signed-rank test $p = 0.0001$); for Kepler, Scaphandre, PowerAPI, and OTJAE the pooled deviations are not directionally consistent ($d$ between 0.301 and 0.574, $p \geq 0.0554$ for all four).
For PowerAPI specifically, this near-zero net effect reflects two opposing patterns rather than a genuinely negligible overhead: it shows reduced CPU utilization at the highest load level, which offsets whatever overhead it adds at low and medium load; PowerAPI seems to benefit from the fact that power attribution happens offline, so fewer calculations need to be done during runtime.
Kepler, by contrast, does not fit this offsetting pattern: its deviation from CPU\textsubscript{none} instead grows with load and peaks at 1440~T/s (+6.51 percentage points), before dropping to slightly below the baseline at the highest load level (1680~T/s, -1.15 percentage points), which keeps its pooled effect size below significance without the overhead actually canceling out.
This drop at the highest load level is likely related to the network overhead of fetching Prometheus metrics every second, which introduces additional network traffic that competes with the application's own traffic under the JMeter load driver.

At low and medium load levels, the impact of Kepler, PowerAPI and Scaphandre seems to be comparable to that of OTJAE and JoularJX.
The highest increase of the CPU utilization compared to CPU\textsubscript{none} is visible in the JoularJX values, consistent with it being the only tool to show a directionally consistent net overhead above.
While the overhead at low load levels is comparable to the other tools, the overhead increases noticeably when the utilization goes up.
This is likely because JoularJX needs to account for the data for all threads in the system that are active at a given time.
As the number of active threads increases in each load level, the overhead increases accordingly.

\begin{table*}
    \begin{center}
        \caption{Mean CPU utilization of the measurement runs by load level and test setup (Environment: Container, Runtime setup: RS1); cells show mean$\pm$std across n=3 repetitions}
        \label{tab:overhead_evaluation}
        \resizebox{\textwidth}{!}{%
        \begin{tabular}{|c||c||c||c||c||c||c||}
            \hline
            Load & CPU\textsubscript{none} & CPU\textsubscript{K} & CPU\textsubscript{Sc} & CPU\textsubscript{PA} & CPU\textsubscript{O} & CPU\textsubscript{J}\\
            \hline
            0T/s & 0.01$\pm$0.00\% & 0.08$\pm$0.01\% & 0.32$\pm$0.00\% & 0.15$\pm$0.01\% & 0.02$\pm$0.00\% & 0.11$\pm$0.01\% \\
            \hline
            690T/s & 28.52$\pm$0.73\% & 29.35$\pm$0.03\% & 28.79$\pm$1.93\% & 27.86$\pm$1.43\% & 29.23$\pm$1.97\% & 31.32$\pm$1.75\% \\
            \hline
            1050T/s & 48.58$\pm$2.40\% & 48.74$\pm$1.20\% & 51.12$\pm$3.05\% & 52.46$\pm$1.25\% & 52.64$\pm$0.76\% & 53.98$\pm$1.16\% \\
            \hline
            1440T/s & 74.67$\pm$3.90\% & 81.18$\pm$2.64\% & 78.38$\pm$1.87\% & 77.63$\pm$6.26\% & 73.76$\pm$0.30\% & 84.74$\pm$0.59\% \\
            \hline
            1680T/s & 90.79$\pm$3.49\% & 89.64$\pm$0.11\% & 89.31$\pm$0.48\% & 89.42$\pm$0.90\% & 93.78$\pm$3.06\% & 94.02$\pm$0.29\% \\
            \hline
        \end{tabular}
        }
    \end{center}
\end{table*}

Given that the JoularJX CPU utilization impact is so clearly visible, the results in Fig.~\ref{fig:power_distribution_of_experiment_runs} are surprising.
The system power consumption (measured using RAPL) in Fig.~\ref{fig:power_distribution_of_experiment_runs} is lower when JoularJX is being used compared to all the other tools at all four non-idle load levels.
It is even lower than the power measurements when no tools are active: applying the same load-centered-deviation approach used for the CPU utilization overhead above, JoularJX shows the only consistently negative deviation from the "none" baseline in the Container environment (one-sample Cohen's $d = -1.556$, Wilcoxon signed-rank test $p = 0.0005$, n=12).
Kepler, OTJAE, Scaphandre, and PowerAPI/SmartWatts all deviate from the baseline in the opposite (positive) direction, but none of these deviations is directionally consistent across the pooled repetitions (one-sample Cohen's $d$ between 0.358 and 0.538, $p \geq 0.064$ for all four).
This indicates that the continuous operations (every 10ms) to distribute the RAPL measurements to the different threads used by JoularJX might trigger some CPU operations that are less energy-intensive than the ones triggered by the application.
Kepler shows the largest of these positive deviations, which is likely related not only to the network overhead already discussed above (fetching Prometheus metrics every second), but also to the fact that each such request triggers Kepler's exporter to recompute the power attribution on demand (see Section~\ref{subsec:statistical-analysis}), adding further CPU-driven power draw beyond what the application alone would produce; at n=12 pooled repetitions, however, this effect does not separate from the baseline with statistical confidence.
The remaining tools' (OTJAE, Scaphandre, and PowerAPI/SmartWatts) power consumption distributions more closely follow the results expected from the CPU utilization figures.

\begin{table*}
    \begin{center}
        \caption{Mean response time (ms) of the measurement runs by load level, HTTP method and test setup (Environment: Container, Runtime setup: RS1); cells show mean$\pm$std across n=3 repetitions}
        \label{tab:response_time_overhead}
        \resizebox{\textwidth}{!}{%
        \begin{tabular}{|c|c|c|c|c|c|c|c|}
            \hline
            Load & Method & None (ms) & Kepler (ms) & Scaphandre (ms) & PowerAPI (ms) & OTJAE (ms) & JoularJX (ms) \\
            \hline
            230T/s & GET & 14.73$\pm$0.39 & 15.10$\pm$0.02 & 14.67$\pm$0.99 & 14.37$\pm$0.71 & 14.82$\pm$0.86 & 17.73$\pm$1.10 \\
            230T/s & POST & 25.81$\pm$0.70 & 26.48$\pm$0.04 & 25.78$\pm$1.77 & 25.13$\pm$1.28 & 26.30$\pm$1.78 & 31.28$\pm$1.97 \\
            230T/s & DELETE & 59.86$\pm$1.49 & 61.33$\pm$0.04 & 59.85$\pm$3.96 & 58.12$\pm$2.98 & 60.92$\pm$4.14 & 72.69$\pm$4.29 \\
            \hline
            350T/s & GET & 16.75$\pm$0.57 & 16.84$\pm$0.85 & 17.24$\pm$1.04 & 17.75$\pm$0.42 & 17.45$\pm$0.39 & 21.35$\pm$0.43 \\
            350T/s & POST & 28.93$\pm$1.42 & 28.99$\pm$0.66 & 30.35$\pm$1.86 & 31.20$\pm$0.76 & 31.40$\pm$0.42 & 37.56$\pm$0.87 \\
            350T/s & DELETE & 66.87$\pm$3.34 & 66.94$\pm$1.68 & 70.04$\pm$4.26 & 72.03$\pm$1.66 & 72.32$\pm$0.96 & 86.81$\pm$2.36 \\
            \hline
            480T/s & GET & 20.38$\pm$1.64 & 23.36$\pm$1.53 & 22.44$\pm$1.01 & 22.34$\pm$3.48 & 19.48$\pm$0.12 & 64.53$\pm$7.19 \\
            480T/s & POST & 33.62$\pm$2.33 & 38.19$\pm$2.33 & 36.74$\pm$1.46 & 36.49$\pm$4.96 & 32.85$\pm$0.21 & 101.52$\pm$12.30 \\
            480T/s & DELETE & 76.19$\pm$4.66 & 85.01$\pm$4.35 & 81.92$\pm$2.65 & 81.16$\pm$9.53 & 74.20$\pm$0.32 & 214.71$\pm$27.10 \\
            \hline
            560T/s & GET & 30.38$\pm$4.82 & 27.35$\pm$1.42 & 28.49$\pm$0.60 & 29.55$\pm$2.47 & 36.07$\pm$9.22 & 564.96$\pm$215.33 \\
            560T/s & POST & 44.96$\pm$7.07 & 40.66$\pm$2.03 & 42.44$\pm$0.88 & 43.66$\pm$3.67 & 51.85$\pm$12.84 & 698.72$\pm$225.63 \\
            560T/s & DELETE & 94.86$\pm$13.22 & 86.77$\pm$3.51 & 89.90$\pm$1.45 & 92.14$\pm$6.58 & 106.38$\pm$23.92 & 1133.53$\pm$253.02 \\
            \hline
        \end{tabular}
        }
    \end{center}
\end{table*}

Table~\ref{tab:response_time_overhead} reports the client-observed response time (JMeter's \textit{elapsed} field) for each HTTP method, load level, and scenario, providing an end-to-end complement to the CPU utilization overhead above.
JoularJX is again the only tool with a consistent deviation from the "None" baseline, present across all three HTTP methods (one-sample Cohen's $d$ between 0.582 and 0.658, Wilcoxon signed-rank test $p = 0.0005$ for all three, the smallest attainable value at this sample size) and at every load level rather than being confined to a single repetition; this matches its CPU utilization overhead reported above, since the additional CPU demand from JoularJX's own instrumentation directly competes with the application for CPU time and thereby slows down request processing.
Kepler, Scaphandre, PowerAPI, and OTJAE do not show a comparably systematic effect ($p \geq 0.204$ for all three methods and all four tools).

Kepler, Scaphandre, PowerAPI, and OTJAE remain close to the "None" baseline and to each other across every load level, including the highest one tested (1680~T/s total, i.e., 560~T/s per HTTP method), with no directionally consistent deviation for any of them.
Overall, JoularJX's overhead extends from CPU utilization and power consumption to end-to-end response time as well, as a direct consequence of the number of active threads in the system.
Since the tool relies on thread sampling during runtime, it would similarly affect any service in which the number of threads in the system scales with the load, so it does not confound the RQ1--RQ3 findings above.

\section{Discussion}
\label{sec:discussion}

\begin{figure}
    \centering
    \includegraphics[width=1.0\textwidth]{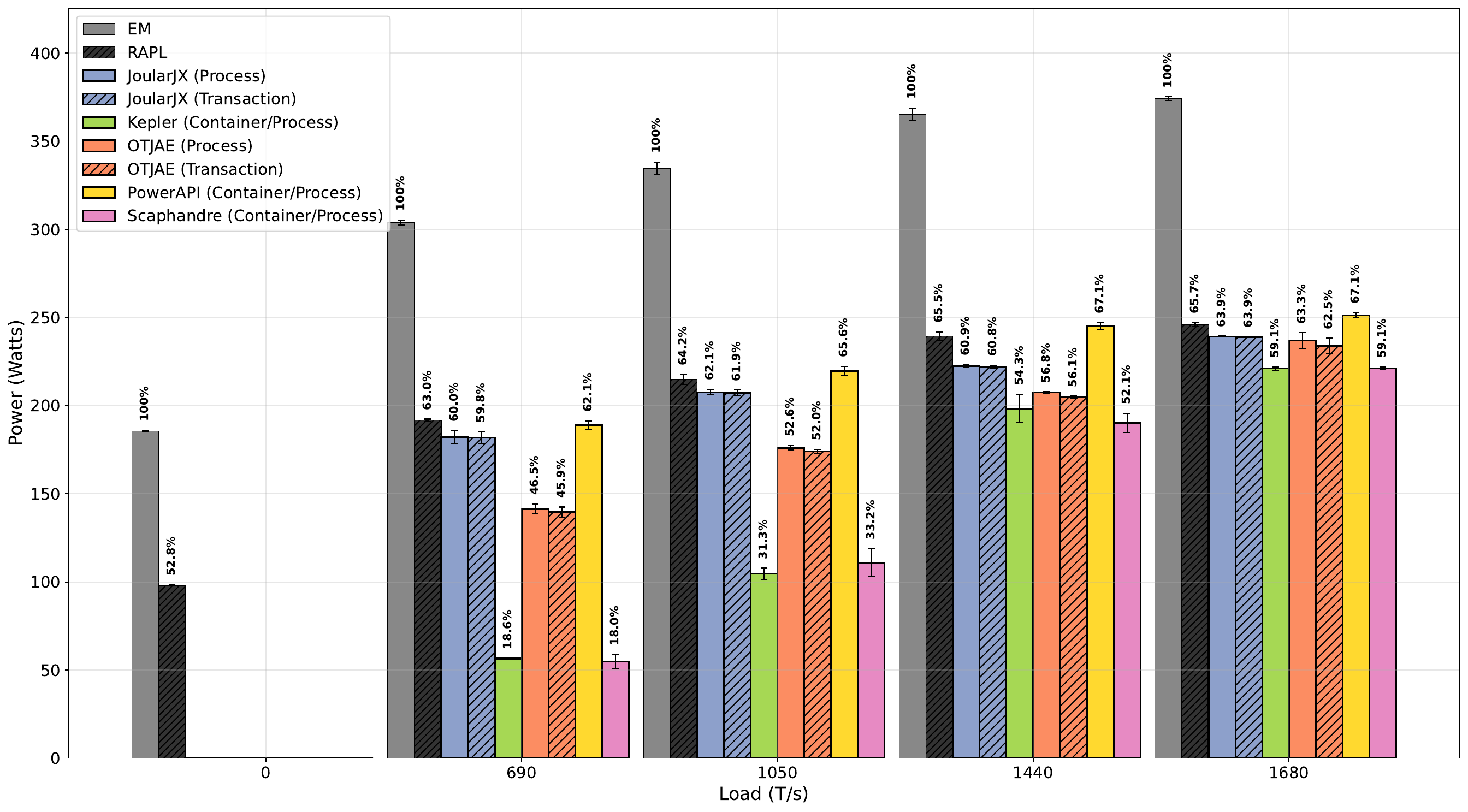}
    \caption{Percentage of the overall power draw captured by the different measurement levels (Environment: Container, Runtime setup: RS1). Grouped bars show, for each load level, the mean power reported by the external energy meters (EM), by RAPL, and by each tool at the container/process and transaction levels, with the percentage above each bar giving its share of the EM value. The external energy meter (EM) values represent the ground truth; the RAPL measurements and all attribution tools capture only a fraction of the total power consumption}
    \label{fig:percentage_overall_power_draw}
\end{figure}

This section returns to the overarching RQ by relating the RQ1--RQ3 findings from Section~\ref{sec:experimentalresults} back to each tool's underlying attribution model presented in Section~\ref{sec:attributionmodels}.
It begins with RQ1: Fig.~\ref{fig:percentage_overall_power_draw} provides an overview of the mean power consumption captured by each tool and measurement method across different load levels in the Container environment in RS1.
The EM values serve as the ground truth, as they capture the full power draw of the system, including all hardware components and inefficiencies.
A key observation is that all tools, regardless of the load level, capture only a fraction of the total power consumption, with the highest accuracy reaching approximately 67\% of the externally measured power draw.

As discussed in the evaluation section, part of this discrepancy can be attributed to power loss during conversion in the PSUs.
However, this accounts for only a minor fraction of the observed difference.
The primary limitation stems from the fact that most tools evaluated in this study, namely Kepler, PowerAPI/SmartWatts, Scaphandre, and JoularJX, rely on Intel RAPL measurements, which are restricted to capturing power demands related to the CPU packages and DRAM, of which only the package domains are exposed on the system used here (see Section~\ref{subsec:measurement-tools}).
Since RAPL itself accounts for only about 53\% to 66\% of the total system power draw, this limitation inherently constrains the accuracy of these tools.

A particularly surprising finding is the poor performance of Kepler and Scaphandre at lower load levels.
As shown in Fig.~\ref{fig:percentage_overall_power_draw}, these tools capture only about 18 to 33\% of the overall power draw at low and medium CPU utilization, rendering their attributions unrepresentative for many real-world software systems.
This is concerning given that both tools are widely used in practice.
Low CPU utilization rates are common in industry data centers, where workloads often operate well below 50\% capacity~\citep{LBNL2024DataCenter}.
Thus, it is critical for practitioners to be aware of these limitations when relying on such tools for energy attribution in low-utilization environments.

In contrast, JoularJX and PowerAPI demonstrate results that are much closer to the RAPL measurements, achieving near-maximum accuracy for these tools at the process level.
The slight reduction in accuracy of JoularJX at the transaction level compared to the process level is expected, as transactions represent only a subset of the total process activity, which may also include background tasks such as garbage collection or logging.
This distinction underscores the importance of considering the broader process context when interpreting transaction-level results.

An unexpected but notable outcome is that OTJAE, the only tool in this study that relies solely on model-based energy calculations rather than direct RAPL measurements, achieves accuracy comparable to that of the RAPL-based tools.
This can be attributed to the fact that OTJAE's models were parameterized using measured minimum and maximum CPU power consumption values specific to the experimental setup.
By incorporating these empirically derived values, OTJAE's results align closely with those of the other tools, despite not relying on direct hardware measurements.
Notably, unlike the RAPL-based tools, which are confined to the CPU package domains on this system, OTJAE attributes power across CPU, memory, and disk demand.
That OTJAE nonetheless matches the accuracy of these CPU-focused tools suggests that CPU demand dominates its attributed power; this is consistent with the workload's resource profile (Appendix~\ref{app:workload-profile}), where CPU time scales far more strongly across HTTP methods than memory or disk demand.
This finding highlights the potential of model-based approaches, particularly in environments where direct hardware access is restricted, such as public cloud infrastructures.

In summary, this study highlights the challenges and limitations of current software energy attribution tools, particularly in low-utilization scenarios.
While RAPL-based tools like Kepler and Scaphandre are widely used, their accuracy is substantially compromised at lower CPU loads.
JoularJX and PowerAPI provide more reliable results at the process level but JoularJX still faces challenges at the transaction level.
OTJAE's model-based approach demonstrates promising accuracy, suggesting that such methods may offer a viable alternative in environments where direct hardware measurements are unavailable.

These findings, however, reflect only the Container environment in RS1 (RQ1).
Turning to RQ2, when extending the evaluation to the VM environment, accuracy degraded substantially for several tools, most notably Scaphandre and JoularJX, revealing fundamental limitations that are not apparent in the containerized setting.
In the VM environment, Scaphandre attributed only 1.77\% to 16.92\% of the RAPL-measured system power (P\textsubscript{S}) across all load levels, a drastic decline compared to its Container environment performance.
This stems from misaligned update frequencies between the host and guest Scaphandre instances: the host instance updates VM energy attribution data every 5 seconds via the QEMU exporter, while the guest instance polls every 2 seconds by default.
Consequently, the guest reads stale data multiple times, since both the host's update frequency and the guest's on-demand two-second staleness check are hardcoded and cannot be changed.
These stale reads can only be avoided by users by configuring the guest's Prometheus polling interval to more than 5 seconds, which was done by increasing it to six seconds (see Section~\ref{subsec:container-level-results}) to guarantee that only fresh data is read.
This removes the stale reads, but a similarly large discrepancy remained, which is explained by a second, independent defect in the QEMU exporter itself, identified through analysis of the Scaphandre source code: because it mimics the RAPL powercap file structure, the guest-side Scaphandre instance expects the written values to represent monotonically increasing energy, from which it then derives power by differencing two consecutive readings.
The QEMU exporter, however, computes an instantaneous power value for a 1-second interval and writes this value unmodified into the energy field every five seconds, rather than reporting at least the power integrated over the full five-second measurement interval as energy would require.
This mismatch between the expected energy semantics and the actually reported instantaneous power value further underestimates the attributed power in the VM environment, and has been reported to the Scaphandre developers\footnote{\url{https://github.com/hubblo-org/scaphandre/issues/428}}.

Similarly, JoularJX suffered from severe underestimation in the VM environment at both the process and the transaction level.
At the process level, JoularJX's accuracy relative to P\textsubscript{S} dropped from 34.02\% at the lowest load level to just 0.84\% at the highest load level.
At the transaction level, attributed power at the highest load levels (480--560 T/s) dropped to 0.45W--4.64W, compared to 30.81W--133.54W in the Container environment.
This degradation arose from two primary issues: first, PowerJoular updates the VM process power attribution only once per second via CSV files, which is markedly less frequent than the underlying RAPL counters but must support JoularJX's 10ms stack trace collection; second, PowerJoular cannot properly handle multi-socket environments, as it assumes the Psys domain captures all system power from a single socket, which fails on the dual-socket HPE ProLiant server used in the experiments.
These findings demonstrate that despite tools claiming VM-level support, the practical deployment of VM-based energy attribution remains problematic, compounded by architecture-specific assumptions and hardcoded configuration values that limit adaptability across different hardware configurations.

JoularJX's CPU utilization source introduces a further, independent implementation limitation, this time surfaced by RQ3: in the RS2 load-distribution experiments (see Section~\ref{subsec:load-distribution-evaluation}), JoularJX derives CPU utilization from Java's JMX-based, host-wide CPU-load metrics, which are unaware of a container's cgroup/cpuset restrictions.
Under RS2's fixed per-container CPU-socket pinning, this causes JoularJX to attribute an almost equal power share to two co-located containers regardless of the actual enforced load imbalance between them, even though the same attribution correctly tracks the load split in RS3, which applies no such pinning, confirming that the problem lies in the CPU utilization source rather than the underlying energy measurement or attribution model.

Taken together, these RQ2 and RQ3 cases answer the second half of the overarching RQ and highlight a crucial distinction that is often overlooked in tool evaluations: a theoretically sound attribution model does not guarantee accurate results in practice.
JoularJX and Scaphandre exemplify this gap: JoularJX's attribution model is plausible in principle, yet in the VM environment its practical implementation via PowerJoular already breaks at the process level and therefore also at the transaction level due to the CSV polling rate and single-socket assumptions embedded in the implementation.
Scaphandre's attribution concept is similarly valid in principle, but hardcoded and irreconcilable polling frequencies between host and guest instances reduce attributed power to as little as 1.77\% of total consumption.
In all three cases, the failure mode is invisible from the model specification alone and only manifests in specific deployment configurations.
This suggests that tool evaluations should assess not only model correctness but also implementation robustness across diverse hardware and deployment environments.

Future work should focus on developing more comprehensive attribution models that account for the full spectrum of power consumption in modern computing systems, including non-CPU components and dynamic workload behaviors.
The current reliance on RAPL and NVML as primary energy sources inherently limits coverage to CPU, DRAM, and GPU domains, leaving considerable portions of system power, such as storage I/O, network interfaces, fans, and platform components, unattributed.
Interfaces such as IPMI or vendor-specific out-of-band management APIs could serve as additional energy sources to broaden compute coverage, though they introduce challenges around sampling frequency and privileged access.
Extending attribution models to incorporate these sources would be a meaningful step toward closing the gap between the fraction of power captured by today's tools and the true total system consumption observed at the external meter.

\section{Limitations}
\label{sec:limitations}

Although this study provides a thorough evaluation of software energy attribution models, the results should be interpreted with consideration of the following limitations.

The experiments were conducted on a single hardware configuration: an HPE ProLiant DL380 Gen10 server with Intel Xeon Gold 6138 processors.
This restricts the applicability of the findings to other architectures, such as AMD-, RISC-V- or ARM-based systems, which may exhibit different power consumption behaviors due to variations in power management mechanisms.
Future research should evaluate these tools across diverse hardware platforms to assess their robustness.

The study also relied on Intel RAPL for energy measurements, which is limited to the CPU package and DRAM domains; on the processors used here only the package domains are exposed, so the internal measurements cover the two CPU sockets alone.
Memory modules, network interfaces, storage devices, fans, and platform components are therefore not represented, even though they can contribute significantly to overall energy usage, as evidenced by the 34--47\% gap between RAPL and the external meter observed in the experiments.
Consequently, the scope of RAPL inherently limits the accuracy of the RAPL-based tools evaluated in this study.
Tools that incorporate additional sensors or model-based approaches, such as OTJAE, may offer more comprehensive attribution but require further validation.

Each tool was evaluated at a specific released version (e.g., Kepler v0.11.2, Scaphandre v1.0.2, JoularJX v3.0.1).
Given that tool behavior can change substantially between releases, as illustrated by Kepler's architectural rewrite at v0.10.0, the findings may not generalize to earlier or later versions.

The experiments used a Java-based REST service as the test application.
While this stresses multiple resources, it may not fully represent the behavior of other workloads.
For instance, I/O-bound applications such as databases or GPU-intensive workloads such as machine learning models were not considered.
Future research should include a broader range of application types to validate the generalization.

Additionally, the load tests simulated steady-state workloads with a uniform distribution of transactions.
However, real-world applications often exhibit dynamic and bursty workloads, which could affect the accuracy of attribution models.
Evaluating these tools under more variable and realistic load conditions would provide a more in-depth understanding of their performance.

Furthermore, the study lacked robust ground truth for transaction-level attributions, as these were validated indirectly by summing transaction-level measurements and comparing them to the process-level data.
Using a more rigorous validation method, such as isolating individual transactions in a controlled environment, would improve confidence in the results.

Finally, the experiments did not explicitly control for or measure the impact of dynamic frequency scaling (e.g., Intel Turbo Boost) on energy attribution~\citep{10746340}.
This factor can introduce variability in power consumption that may not be fully captured by the evaluated tools.

By acknowledging these limitations, this study aims to lay the groundwork for transparent future research and highlight the practical implications of the findings.

\section{Conclusion and future work}
\label{sec:conclusionandfuturework}

This work evaluated attribution models and tools for software energy consumption across virtual machine and containerized environments, covering the virtual machine, container, process, and transaction levels.
Using a containerized test application on a bare-metal host and in a virtual machine, the achievable accuracy at each of these levels was determined by comparison with the externally measured total power draw of the server as ground truth; transaction-level attributions were additionally assessed against the process-level attribution reported by the same tool in the same run, as a transaction is a subset of the activity of its process.
The findings reveal that the accuracy of many tools and models is inherently constrained by their reliance on Intel RAPL, which captures only the energy consumption attributable to the CPU sockets and, if available, DRAM.
Without virtualization, the evaluated tools achieved accuracies between $\sim$18\% and $\sim$67\% at container and process levels and between $\sim$46\% and $\sim$64\% at the transaction level.
In the virtual machine environment and under co-located, CPU-pinned containers, accuracy degraded substantially further for several of the tools relying on hardware measurements, due to implementation-level limitations such as hardcoded polling frequencies, missing multi-socket support, and CPU utilization sources unaware of per-container CPU restrictions.
A theoretically sound attribution model therefore does not guarantee accurate results in practice: implementation choices and the deployment environment can render a correct model effectively unusable.

In contrast, tools relying on model-based calculations, such as OTJAE, achieved comparable accuracy to those using direct measurements in containerized environments, and OTJAE was the most accurate tool in the virtual machine environment.
This is particularly significant for modern cloud-based infrastructures, where external or hardware-level measurements are often unavailable.
The results underscore the importance of model-based approaches in providing reliable energy attribution in environments where direct measurements are impractical.

For practitioners, this study highlights a critical consideration: even widely used tools may yield misleading results at low utilization rates, which are common in cloud and data center environments.
This finding emphasizes the need for careful tool selection and validation, particularly in scenarios where CPU utilization is consistently low.
A tool's claimed support for an environment is likewise no substitute for validating it in the specific deployment: as shown above, architecture-specific assumptions and hardcoded configurations limit adaptability across hardware setups, so the choice of tool should be verified against a known reference wherever one is available.

For researchers, this work identifies several avenues for future investigation.
First, evaluating these attribution models across different hardware environments, particularly with diverse processor types, would provide insights into their generalizability.
Second, exploring the impact of different application types, such as I/O-bound or GPU-intensive workloads, could reveal whether the observed accuracy patterns hold across varied software ecosystems.
Finally, there is a clear need for models that account for more than just the energy consumption of the processor, incorporating other critical components like GPUs, network interfaces, and storage devices.

In summary, this study advances the understanding of software energy attribution by quantifying the accuracy and limitations of existing tools.
While significant progress has been made, further research is needed to develop more comprehensive models that can account for the full spectrum of energy consumption in modern computing environments.
By addressing these challenges, the software engineering community can contribute to the design of more energy-efficient and sustainable software systems.

\begin{appendices}
\section{Workload resource profile}
\label{app:workload-profile}

This appendix quantifies the per-request resource demand generated by each HTTP method of the test application described in Section~\ref{subsec:test-application}.
Values are measured with the OpenTelemetry Java Agent Extension (OTJAE), one of the attribution tools evaluated in this study, introduced together with the other test setups in Section~\ref{subsec:test-setups}, which instruments every request to record its CPU, memory, disk, and network demand (see Section~\ref{subsec:measurement-tools} for details on this and the other measured metrics).
Values are pooled across all repetitions and load levels of the runtime setup that grants the application container uncontended access to the full server (RS1, Section~\ref{subsec:runtime-setups}), using the Container environment ($n=12$ load-level/repetition samples per method, covering more than 2.9 million requests per method in total).
CPU time, memory allocation, and network I/O increase monotonically with the HTTP method's array size (GET~$<$~POST~$<$~DELETE), confirming the intended workload gradient, whereas disk I/O is dominated by a fixed-size temporary-file write and therefore stays constant across methods.
Network I/O shows the largest relative variability across the three methods (55\%-69\% of the mean), because Linux's \textit{/proc} filesystem only exposes network I/O counters at the process level rather than per thread, so concurrently handled requests can be misattributed to one another.

\begin{table}[h]
    \centering
    \caption{Per-request resource profile of the test application by HTTP method, measured via OTJAE's resource-demand instrumentation (RS1 Container, pooled across all load levels and repetitions; mean$\pm$std)}
    \label{tab:workload_resource_profile}
        \begin{tabular}{ |c|c|c|c|c| }
            \hline
            HTTP method & CPU time & Memory & Disk I/O & Network I/O \\
            \hline
            GET & 16.53$\pm$1.91ms & 112.4$\pm$0.2KB & 4.4$\pm$0.0KB & 18.6$\pm$12.7KB \\
            \hline
            POST & 30.64$\pm$3.35ms & 116.4$\pm$0.2KB & 4.4$\pm$0.0KB & 32.1$\pm$19.5KB \\
            \hline
            DELETE & 70.99$\pm$7.37ms & 150.8$\pm$0.2KB & 4.4$\pm$0.0KB & 70.3$\pm$38.8KB \\
            \hline
        \end{tabular}
\end{table}

\end{appendices}

\backmatter

\hypersetup{bookmarksdepth=1}

\bmhead{Acknowledgements}
The author would like to thank Manuel Steinberg and Louis Mück for their support with the experiment automation and their valuable review comments on earlier drafts of this manuscript.

\phantomsection
\addcontentsline{toc}{section}{Statements and Declarations}
\section*{Statements and Declarations}

\bmhead{Competing Interests}
I am the Managing Director of RETIT GmbH, the company that develops the OpenTelemetry Java Agent Extension (OTJAE), which is one of the tools evaluated in this manuscript. I am also involved in the development of OTJAE. I have no other competing interests.

\bmhead{Funding}
No funding was received for conducting this study.

\bmhead{Data Availability}
The raw data and automation scripts utilized to perform the experiments and analyze the results are available in the replication package at \url{https://github.com/hm-green-it-lab/ase26}.

\bmhead{Author Contributions}
A.B. conceived and designed the study, conducted the tool survey, performed all experiments, analyzed and interpreted the results, and wrote the manuscript.

\phantomsection
\addcontentsline{toc}{section}{References}
\bibliography{references}

\end{document}